%% file: main.tex
\documentclass[journal]{IEEEtran}
\usepackage{longtable}
\usepackage{afterpage}
\usepackage{float}
\usepackage{balance}
\usepackage[table,xcdraw,prologue]{xcolor}
\usepackage{booktabs}
\usepackage{subfigure}
\usepackage{mathrsfs}
\usepackage{cite}
\usepackage[ruled,vlined]{algorithm2e}
\usepackage[utf8]{inputenc}
\usepackage{array}
\usepackage{multirow}
\usepackage{makecell}
\usepackage{amsmath,amssymb,amsfonts}
\usepackage{algorithmic}
\usepackage{graphicx}
\usepackage{tikz}
\usetikzlibrary{arrows.meta}
\usepackage{textcomp}
\usepackage{tabu}
\usepackage{rotating}
\usepackage{url}
\usepackage{float}
\usepackage{amsthm}
\usepackage{xtab}
\usepackage{times}
\usepackage{soul}
\usepackage{url}
\usepackage[hidelinks]{hyperref}
\usepackage{amsmath}
\usepackage{booktabs}
\usepackage[ruled,vlined]{algorithm2e}
\usepackage{algorithm2e}
\usepackage{multirow}
\usepackage{subfigure}
\usepackage{tabu}

\begin{document}
\title{Physics-Informed Learning for Radio Propagation Modeling: From Physical Priors to Integration Strategies}
\author{Xinyue~Jiang,
        Tong~Li,~\IEEEmembership{Senior Member,~IEEE,} 
        Ning~Yang,
        Zhu~Xiao,~\IEEEmembership{Senior Member,~IEEE,}\\        Jun~Zhang,~\IEEEmembership{Fellow,~IEEE,}        Zhaocheng~Wang,~\IEEEmembership{Fellow,~IEEE,}
        Zhu~Han,~\IEEEmembership{Fellow,~IEEE}

\IEEEcompsocitemizethanks
{
\IEEEcompsocthanksitem X.~Jiang, T.~Li are with the College of Computer Science and Electronic Engineering, Hunan University, Changsha 410082, China~(e-mail:~\{xyuejiang, tliay\}@hnu.edu.cn).
\IEEEcompsocthanksitem N.~Yang is with the Institute of Automation, Chinese Academy of Sciences,
Beijing 100190, China~(e-mail:~ning.yang@ia.ac.cn).
\IEEEcompsocthanksitem Z.~Xiao is with the College of Computer Science and Electronic Engineering, Hunan University, Changsha 410082, China, and also with Shenzhen Research Institute, Hunan University, Shenzhen 518055, China. ~(e-mail:~zhxiao@hnu.edu.cn).
\IEEEcompsocthanksitem J. Zhang is with the Department of Electronic and Computer Engineering, The Hong Kong University of Science and Technology, Hong Kong. ~(e-mail:~eejzhang@ust.hk).
\IEEEcompsocthanksitem Z.~Wang is with the Department of Electronic Engineering, Tsinghua University, Beijing 100084, China~(e-mail: zcwang@tsinghua.edu.cn).
\IEEEcompsocthanksitem  Z.~Han is with the Department of Electrical and Computer Engineering, University of Houston, Houston, TX 77004 USA~(E-mail: hanzhu22@gmail.com).
}
\thanks{Manuscript received XX xx, 2026; revised xx xx, 2026.}}

\maketitle

\begin{abstract}
Accurate and efficient radio propagation modeling supports network planning,
beamforming, and environment-aware operations in next-generation wireless
networks.
Data-driven methods offer flexible channel characterization but often
require extensive training data and struggle with physical consistency
and generalization.
Physics-informed learning incorporates propagation knowledge to address
these limitations, yet studies remain fragmented across tasks and
integration approaches.
This survey reviews recent advances in physics-informed radio propagation
modeling, focusing on how physical priors are represented and integrated
across the learning pipeline.
We categorize propagation knowledge and its representations, and examine
five integration mechanisms: data embedding, loss regularization,
architecture design, inference refinement, and optimization guidance.
We review representative radio propagation datasets, together with
the environmental
and channel information they provide.
Our task-oriented analysis covers large-scale radio map imputation and
prediction, as well as small-scale channel synthesis, estimation, and prediction,
emphasizing the physical priors used and their roles in learning.
We also discuss data and methodological challenges and then outline future
research directions.
This survey provides a unified perspective on how physical priors guide
the development of data-efficient, physically consistent, and generalizable
radio propagation models.
\end{abstract}


\IEEEpeerreviewmaketitle

\input{introduction}
\input{preliminaries}

\input{physics}

\input{datasets}
\input{largeScale}
\input{smallScale}
\input{challenges}

\section{Conclusion} 
\label{sec:Conclusion}

This survey has systematically reviewed how physical priors are
represented and integrated into learning for radio propagation modeling.
Our analysis identifies five integration mechanisms, namely data
embedding, loss regularization, architecture design, inference
refinement, and optimization guidance.
Across propagation scales, large-scale modeling primarily exploits
attenuation and blockage to characterize regional power distributions,
while small-scale modeling emphasizes multipath superposition,
phase evolution, and channel dynamics.
Their shared electromagnetic foundations provide a basis for unified
multiscale modeling.
This survey provides a unified perspective on how physical knowledge
can guide the development of data-efficient, physically consistent,
and generalizable radio propagation models.

\bibliographystyle{IEEEtran}
\bibliography{bibliography}

\end{document}

%% file: introduction.tex
\section{Introduction}

\IEEEPARstart{R}{adio} propagation modeling characterizes how electromagnetic signals interact
with physical environments and estimates the resulting channel parameters.
Its scope spans large-scale path loss and radio maps as well as small-scale
channel state information (CSI) and multipath components (MPCs).
Accurate propagation models support network planning, localization, and
precoding~\cite{vasudevan2024propagation}, as well as base station deployment
and antenna configuration~\cite{su2025jointly}, resource
allocation~\cite{huang2023safe}, and interference
recognition~\cite{xiao2025compound}.
Energy-efficiency and carbon-emission studies further motivate adaptive
network operation~\cite{ma2024sustainable,li2023carbon,li2023artificial}, including
traffic-aware energy management~\cite{ma2024mitigating}, base station sleep
control~\cite{huang2026l2s}, and joint optimization of energy efficiency
and throughput~\cite{liu2026joint,wang2026mecoffloading}.
Next-generation networks operating over wider frequency bands and using
larger antenna arrays place greater demands on propagation modeling in
complex, dynamic environments.
Accurate and efficient modeling is therefore essential for translating
physical radio conditions into communication-system decisions.

Radio propagation modeling has expanded from empirical
formulations~\cite{medeisis2000use} and deterministic simulation to
data-driven deep learning~\cite{vasudevan2024propagation}.
Deep learning models learn complex relationships between environmental information,
signal observations, and propagation responses, enabling fast inference
after training~\cite{vasudevan2024propagation,romero2022radio}.
However, these models often require extensive training data, which can 
be costly to collect or generate through high-fidelity simulation. 
Their performance can also degrade in unseen environments,
frequencies, or antenna configurations~\cite{zhu2024physicsgeneralizable,wang2026radiomaptutorial}.
Data fitting alone does not ensure physically consistent predictions.
These challenges motivate \textit{physics-informed learning}, which combines
observations with prior physical knowledge to guide learning and
inference~\cite{karniadakis2021physicsinformed,vonrueden2023informed}.
In radio propagation, although electromagnetic laws govern wave behavior,
exact modeling in complex environments requires detailed environmental
information and costly simulations.
Integrating known propagation priors with data-driven components allows
models to capture environment-specific effects that are difficult to
characterize analytically, thereby reducing data reliance while improving
physical consistency and
generalization~\cite{zhang2024physicsradiomap,termehchi2026scienceinformed}.

\begin{figure*}[tb]
\centering
\vspace{-3mm}
\includegraphics[width=0.8\textwidth]{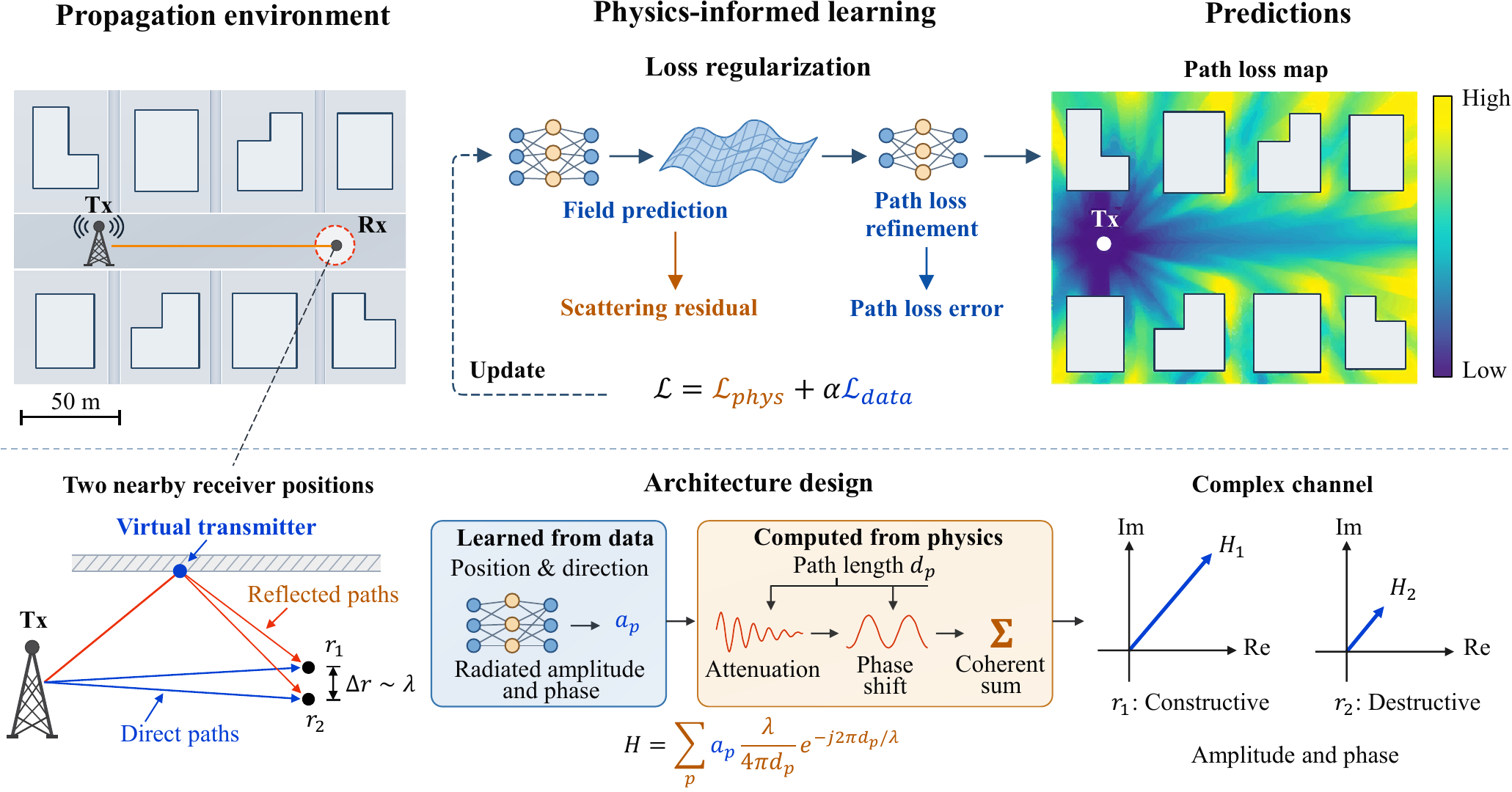}
\vspace{-3mm}
\caption{Illustration of physics-informed learning for radio propagation
modeling.}
\label{fig:pil_overview}
\vspace{-4mm}
\end{figure*}

Physical knowledge can guide learning through the training loss
or forward computation, as illustrated in Fig.~\ref{fig:pil_overview}.
For large-scale urban path loss mapping, the electric field at
each location results from the superposition of incident and
scattered waves.
Jiang et al.~\cite{jiang2024physics} incorporate this relationship
into the training loss through a volume integral equation to
constrain the predicted electric field.
Path loss observations further refine the resulting map.
At the small scale, slight receiver displacements can substantially
change the channel response through multipath interference.
NeWRF~\cite{lu2024newrf} explicitly accounts for distance-dependent
attenuation and phase shifts when coherently combining learned
signal contributions to predict channels at unmeasured locations.

Research on physics-informed radio propagation modeling has grown rapidly
across a wide range of propagation
tasks~\cite{zhu2024physicsgeneralizable,zhang2024physicsradiomap,termehchi2026scienceinformed, jiang2024physics}.
These tasks are governed by common propagation principles, but existing studies 
differ substantially in the
physical priors they exploit, how those priors are embedded into model
designs, and the data sources and evaluation protocols they adopt.
As a result, the literature remains fragmented, making it difficult to
compare methods on common ground or transfer modeling insights from one
setting to another.
A systematic survey is needed to organize these studies around
the physical knowledge used in radio propagation, explain how
that knowledge is represented and integrated into the learning
process, and relate different integration strategies to data
availability and task requirements.

\begin{table*}[!t]
\centering
\vspace{-4mm}
\caption{Scope and organizing principles of representative related surveys. }
\label{tab:survey_comparison}
\vspace{-2mm}
\footnotesize
\input{tables/relatedSurveys.tex}
\vspace{-2mm}
\end{table*}

Existing surveys on radio propagation either provide broad overviews of data-driven machine learning
techniques~\cite{vasudevan2024propagation} or focus on individual tasks, such as radio map construction and spectrum
cartography~\cite{romero2022radio,yang2026spectrumcartography}, channel
estimation~\cite{li2025channelestimationsurvey}, and channel
prediction~\cite{adeogun2025prediction}.
Complementary reviews examine generative AI for network digital twins,
covering architectures, enabling technologies, and
applications~\cite{li2025generative}.
Although recent surveys have begun examining
physics-informed learning in wireless communications, they either address
general physical-layer applications~\cite{termehchi2026scienceinformed}
or remain largely confined to a single propagation domain, most notably
radio map
estimation~\cite{zhang2024physicsradiomap,zhu2024physicsgeneralizable,wang2026radiomaptutorial}.
Consequently, a unified perspective that spans both large- and small-scale
propagation tasks while systematically linking physical priors to their
integration mechanisms remains lacking.
Table~\ref{tab:survey_comparison} highlights the scope and organizing
principles of this survey relative to representative existing reviews.

This survey systematically reviews how physical priors are represented and
integrated into learning-based large- and small-scale radio propagation
modeling.
Fundamental concepts of propagation channels and physics-informed learning
provide a common basis for interpreting the surveyed methods.
Our methodological analysis organizes propagation knowledge by type and
representation, explaining its role in data processing, architectures,
training objectives, optimization, and inference.
The dataset review examines measured, simulated, and cross-modal resources
based on the environmental and channel information they provide.
The task-oriented review covers large-scale radio map imputation and
prediction, as well as small-scale channel synthesis, estimation, and
prediction.
For each task, we analyze the adopted physical priors, their modeling
roles, and reported benefits, linking integration choices to task inputs
and outputs.

\begin{figure*}[tb]
\centering
\includegraphics[width=0.78\textwidth]{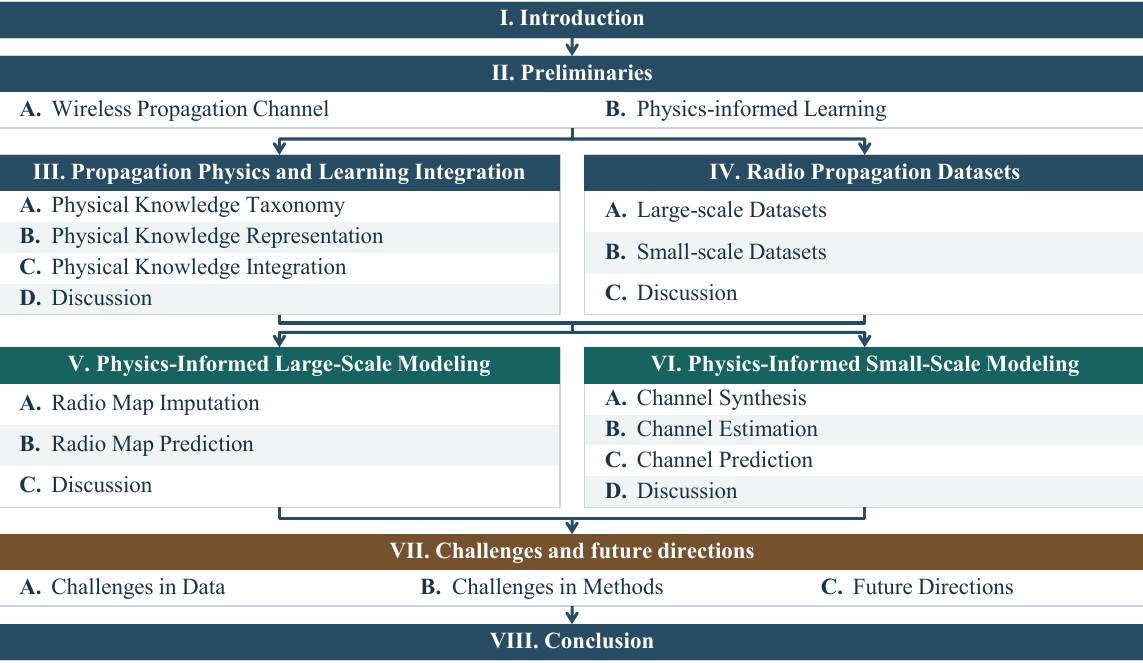}
\vspace{-3mm}
\caption{Organization of the survey.}
\label{fig:Structure}
\vspace{-4mm}
\end{figure*}

The main contributions are summarized as follows:

\begin{itemize}

\item \textbf{Connecting Physical Priors to Integration Strategies:}
    We categorize propagation knowledge into four classes: fundamental
    electromagnetic laws, propagation mechanisms, geometric and
    environmental knowledge, and structural and statistical knowledge.
    We also examine seven representations and five
    integration mechanisms: data embedding, loss regularization,
    architecture design, inference refinement, and optimization guidance,
    clarifying how priors are translated into representations and integrated into learning pipelines.

    \item \textbf{Reviewing Radio Propagation Datasets:}
    We categorize representative public datasets spanning
    large-scale, small-scale, mixture, and cross-modal categories across
    indoor/outdoor environments and 2D/3D geometries.
    We analyze their channel parameters, frequency bands, and available
    environmental modalities to provide a structured data foundation
    for physics-informed radio propagation modeling.

    \item \textbf{In-Depth Review Across Large- and Small-Scale Propagation Tasks:}
            We review physics-informed advances across large-scale radio map
    imputation and prediction and small-scale channel synthesis, estimation,
    and prediction, analyzing the physical priors used, their integration
    into learning models, and the resulting modeling benefits.

    \item \textbf{Identifying Challenges and Research Directions:}
    We analyze challenges in data availability, representation, and
    evaluation, physical knowledge extraction and integration, and
    computational efficiency, and outline directions in unified multiscale
    modeling, multimodal environment-aware modeling, generalizable
    modeling, real-time radio digital twins, physical AI, and data-driven
    propagation law discovery.
\end{itemize}

The organization of this survey is illustrated in Fig.~\ref{fig:Structure},
and the key acronyms are summarized in Table~\ref{tab:acronyms}.

\begin{table}[!t]
\centering
\vspace{-2mm}
\caption{List of acronyms.}
  \vspace{-2mm}
\label{tab:acronyms}
\footnotesize
\input{tables/acronyms.tex}
\vspace{-4mm}
\end{table}

%% file: tables/relatedSurveys.tex

\begingroup
\setlength{\tabcolsep}{4pt}
\renewcommand{\arraystretch}{1.2}
\begin{tabular}{@{}
>{\raggedright\arraybackslash}m{0.20\textwidth}
>{\raggedright\arraybackslash}m{0.22\textwidth}
>{\centering\arraybackslash}m{0.14\textwidth}
>{\raggedright\arraybackslash}m{\dimexpr0.44\textwidth-6\tabcolsep\relax}@{}}
\toprule[0.9pt]
\textbf{Survey} & 
\textbf{Primary Scope} & 
\textbf{Scale Coverage} & 
\textbf{Organization and treatment of physics} \\
\midrule[0.6pt]
Vasudevan and Yuksel (2024)~\cite{vasudevan2024propagation} &
ML for radio propagation &
Large-scale &
Organized by data preparation, regression/DL models, and coverage prediction; lacks explicit integration of propagation physics \\
\midrule[0.25pt]
Yang et al. (2026)~\cite{yang2026spectrumcartography} &
Spectrum cartography &
Large-scale &
Organized by map types, tasks, datasets, and methods; covers physics-enhanced learning only briefly \\
\midrule[0.25pt]
Li et al. (2025)~\cite{li2025channelestimationsurvey} &
AI-enabled channel estimation &
Small-scale &
Organized by classical and DL estimators across system settings; minimal treatment of underlying propagation physics \\
\midrule[0.25pt]
Termehchi et al. (2024)~\cite{termehchi2026scienceinformed} &
Science-informed DL for wireless systems &
General PHY tasks &
Organized by general data, architecture, loss, and optimization; covers broad wireless PHY without propagation-specific taxonomy \\
\midrule[0.25pt]
Zhang et al. (2024)~\cite{zhang2024physicsradiomap} &
Physics-inspired ML for radio map estimation &
Large-scale&
Organized by three routes (features, losses, and guided algorithms); limited to sparse radio map estimation \\
\midrule[0.25pt]
Wang et al. (2026)~\cite{wang2026radiomaptutorial} &
Learning-based radio map construction &
Large-scale &
Organized by data, generative paradigms, and physics-awareness; restricted to large-scale radio map construction \\
\midrule[0.25pt]
\textbf{Ours} &
\textbf{Physics-informed learning for radio propagation modeling} &
\textbf{Both Large- \& Small-scale} &
\textbf{Connects physical priors, knowledge representations, and learning integration mechanisms across radio propagation datasets and tasks} \\
\bottomrule[0.9pt]
\end{tabular}
\endgroup

%% file: tables/acronyms.tex
\begingroup
\setlength{\tabcolsep}{4pt}
\renewcommand{\arraystretch}{1.08}
\begin{tabular}{@{}ll@{}}
\toprule
\textbf{Acronym} & \textbf{Definition} \\
\midrule
2D & Two-dimensional \\
3D & Three-dimensional \\
3GPP & Third Generation Partnership Project \\
6G & Sixth-generation mobile communications \\
AI & Artificial intelligence \\
AoA & Angle of arrival \\
AoD & Angle of departure \\
APS & Angular power spectrum \\
BS & Base station \\
CFIE & Combined field integral equation \\
CIR & Channel impulse response \\
CKM & Channel knowledge map \\
COST & European Cooperation in Science and Technology \\
CSI & Channel state information \\
DL & Deep learning \\
EFIE & Electric field integral equation \\
FDTD & Finite-difference time-domain \\
FEM & Finite element method \\
FSPL & Free-space path loss \\
GPS & Global positioning system \\
GTD & Geometrical theory of diffraction \\
ISAC & Integrated sensing and communication \\
LDPL & Log-distance path-loss \\
LiDAR & Light detection and ranging \\
LoS & Line-of-sight \\
MFIE & Magnetic field integral equation \\
MIMO & Multiple-input multiple-output \\
ML & Machine learning \\
MLP & Multilayer perceptron \\
mmWave & Millimeter wave \\
MoM & Method of moments \\
MU-MIMO & Multiuser multiple-input multiple-output \\
NLoS & Non-line-of-sight \\
ODE & Ordinary differential equation \\
PDE & Partial differential equation \\
PEC & Perfect electric conductor \\
PINN & Physics-informed neural network \\
RF & Radio frequency \\
RFID & Radio-frequency identification \\
RGB & Red, green, and blue \\
RGBIR & Red, green, blue, and infrared \\
RSRP & Reference signal received power \\
RSS & Received signal strength \\
RSSI & Received signal strength indicator \\
RT & Ray tracing \\
Rx & Receiver \\
SPM & Standard propagation model \\
Tx & Transmitter \\
UAV & Unmanned aerial vehicle \\
UE & User equipment \\
UHF & Ultra-high frequency \\
UTD & Uniform theory of diffraction \\
VIE & Volume integral equation \\
ZoA & Zenith angle of arrival \\
ZoD & Zenith angle of departure \\
\bottomrule
\end{tabular}
\endgroup

%% file: preliminaries.tex
\section{Preliminaries}
\label{sec:preliminaries}
This section establishes the foundational concepts and mathematical
notation for physics-informed radio propagation modeling.
First, we formulate the wireless propagation channel and decompose its
variations into large-scale and small-scale regimes.
Then, we introduce the paradigm of physics-informed learning,
outlining its core principles and broad scope in integrating
physical priors with data-driven models.

\subsection{Wireless Propagation Channel}
\begin{figure*}[tb]
  \centering
  \includegraphics[width=0.85\linewidth]{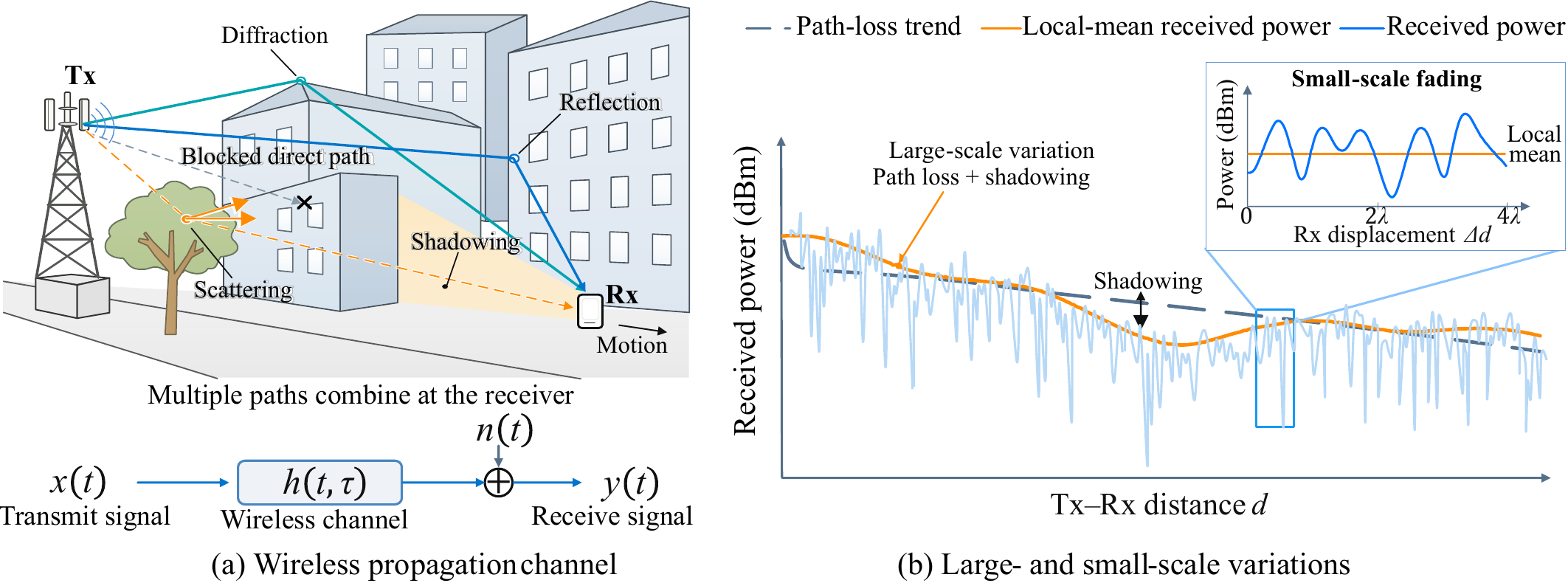}
  \vspace{-2mm}
  \caption{Illustration of wireless propagation mechanisms and multi-scale
  channel variations: (a) multipath propagation effects including reflection,
  diffraction, scattering, and shadowing; (b) decomposition of received
  signal power into large-scale variations (path loss and shadowing) and
  small-scale fading.}
  \label{fig:channel_model}
  \vspace{-2mm}
\end{figure*}

A wireless propagation channel characterizes how the propagation
environment affects a signal traveling from a transmitter to a receiver.
As illustrated in Fig.~\ref{fig:channel_model}(a), reflection, diffraction,
scattering, and blockage shape the propagation paths and alter signal
amplitudes, phases, and delays.
The received signal combines contributions from the available paths.
For a single transmit--receive antenna pair, the equivalent linear
complex-baseband input--output relation is~\cite{rappaport2024wireless}
\begin{equation}
\label{eq:channel_io}
y(t) = \int_{0}^{\infty} h(t,\tau) x(t-\tau)\,\mathrm{d}\tau + n(t),
\end{equation}
where $x(t)$ and $y(t)$ are the transmitted and received signals,
respectively, $h(t,\tau)$ is the channel impulse response, and $n(t)$
denotes additive noise.
Here, $t$ denotes the observation time and $\tau$ denotes propagation delay.

The multipath channel impulse response is expressed as
\begin{equation}
\label{eq:multipath_channel}
h(t,\tau) = \sum_{\ell=1}^{L} \alpha_\ell(t)
\delta\!\left(\tau - \tau_\ell(t)\right),
\end{equation}
where $L$ is the number of propagation paths, $\alpha_\ell(t)$ and
$\tau_\ell(t)$ are the complex gain and delay of the $\ell$-th path,
respectively, and $\delta(\cdot)$ is the Dirac delta function.
Path gains capture attenuation and phase shifts, while delays reflect
propagation distances; both depend on environmental geometry, materials,
and transceiver configurations.
Motion introduces temporal variations and Doppler shifts, while
multi-antenna representations also capture departure and arrival angles.

Channel variations are commonly described at large and small scales,
as illustrated in Fig.~\ref{fig:channel_model}(b)~\cite{rappaport2024wireless}.
Large-scale variations capture the distance-dependent path-loss trend
and shadowing caused by environmental obstruction, which together
characterize the local-mean received power.
Small-scale fading arises from constructive and destructive multipath
interference, producing rapid fluctuations around this local mean over
spatial displacements comparable to the wavelength $\lambda$.
Taking the Fourier transform of $h(t,\tau)$ with respect to $\tau$,
the time-varying channel frequency response $H(t,f)$ can be decomposed
into these two scales as
\begin{equation}
\label{eq:channel_scales}
H(t,f) = \sqrt{\beta}\,g(t,f), \qquad
\mathbb{E}_{\mathrm{local}}\!\left[|g(t,f)|^2\right] = 1,
\end{equation}
where $\beta$ denotes the local-mean channel power gain incorporating
path loss and shadowing, $g(t,f)$ is the normalized small-scale complex
fading gain, and $\mathbb{E}_{\mathrm{local}}[\cdot]$ denotes local
expectation over a spatial region or time interval where $\beta$ is
approximately constant.

\subsection{Physics-Informed Learning}
\begin{figure*}[tb]
  \centering
  \vspace{-2mm}
  \includegraphics[width=0.85\linewidth]{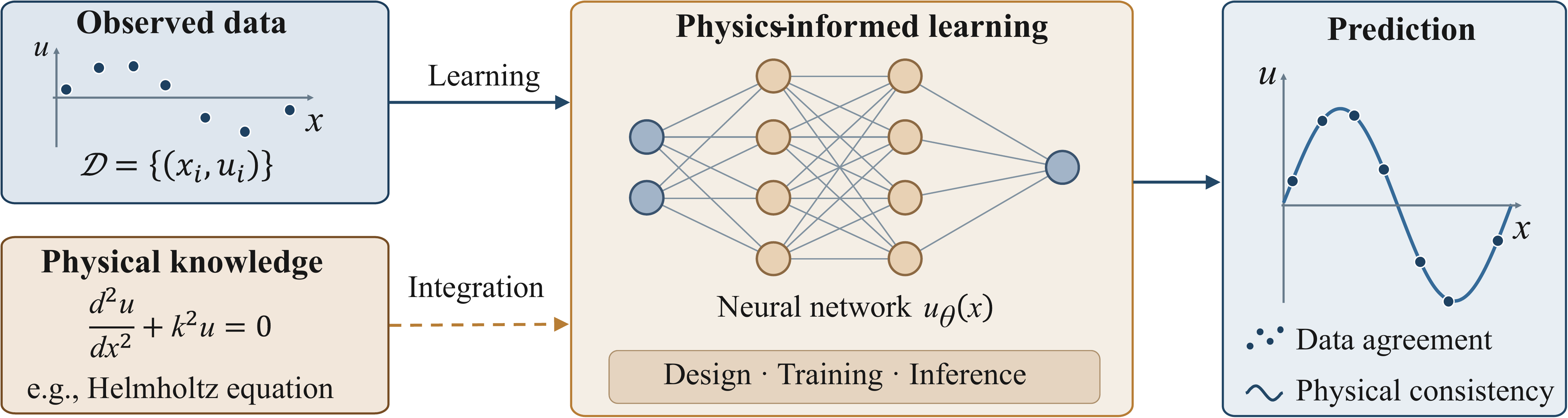}
   \vspace{-2mm}
  \caption{Illustration of physics-informed learning,
  combining observed data and prior physical knowledge to promote
  data agreement and physical consistency.}
  \label{fig:pinn}
  \vspace{-2mm}
\end{figure*}

Conventional data-driven machine learning approximates an unknown mapping
$f_{\theta}: \mathbf{x} \mapsto \mathbf{y}$ solely from training data set $\mathcal{D}$.
Although effective with abundant, representative data, such models often
exhibit poor out-of-distribution generalization, high sample complexity,
and physically inconsistent predictions.
Physics-informed learning incorporates physical knowledge to promote
consistency with both observations and physical principles.

Although early physics-informed neural networks (PINNs) primarily enforced
physical constraints by embedding governing differential equation residuals
into the training loss, the broader paradigm of physics-informed learning
extends well beyond loss regularization~\cite{karniadakis2021physicsinformed}.
As illustrated in Fig.~\ref{fig:pinn}, observed data and prior physical
knowledge jointly guide model learning toward predictions that achieve
both data agreement and physical consistency.
By restricting the hypothesis space to physically plausible solutions,
this paradigm improves data efficiency, robustness, and interpretability.

Radio propagation modeling is naturally suited to physics-informed
learning because wave propagation is governed by well-established
electromagnetic laws and environmental interactions, yet exact analytical
or full-wave solutions are often intractable in complex environments.
Combining analytical propagation priors with data-driven learning thus
enables accurate and generalizable modeling across diverse scenarios.
In Section~\ref{sec:physics}, we formalize the specific physical knowledge involved in
wireless propagation and establish a systematic taxonomy of how these
priors are integrated into AI models.

%% file: physics.tex
\section{Propagation Physics and Learning Integration}
\label{sec:physics}
In this section, we establish a structured framework connecting wireless
propagation physics with AI models across three progressive stages.
First, we classify propagation knowledge into four categories and examine
their mechanisms and roles in channel modeling.
Second, we formulate this knowledge into seven representations.
Third, we categorize integration strategies across five levels of the AI
pipeline, illustrating how physical principles guide data processing,
training objectives, model architectures, inference, and optimization.

\vspace{-4mm}
\subsection{Physical Knowledge Taxonomy}
We organize propagation-related physical knowledge into four categories:
fundamental electromagnetic laws, radio propagation mechanisms,
geometric and environmental knowledge, and structural and statistical channel
knowledge.
Table~\ref{tab:physical_knowledge} summarizes their definitions and
representative examples.

\begin{table*}[tb]
\centering
\vspace{-2mm}
\caption{Types of physical knowledge for radio propagation modeling.}
\vspace{-2mm}
\label{tab:physical_knowledge}
\footnotesize
\input{tables/physicalKnow.tex}
\vspace{-3mm}
\end{table*}

\subsubsection{Fundamental Electromagnetic Laws}

Fundamental electromagnetic laws define the universal physical principles
that radio propagation must obey.
They relate electromagnetic fields, sources, and material responses through
field equations, conservation and symmetry laws, and boundary conditions.
These constraints guide model design toward physically admissible field
solutions.

\textbf{Field equations} relate electromagnetic fields to sources and
medium properties.
Maxwell's equations provide the fundamental differential description:
\begin{equation}\label{eq:maxwell}
\begin{aligned}
\nabla \cdot \mathbf{D} &= \rho, & \nabla \times \mathbf{E} &= -\frac{\partial \mathbf{B}}{\partial t}, \\
\nabla \cdot \mathbf{B} &= 0, & \nabla \times \mathbf{H} &= \mathbf{J} + \frac{\partial \mathbf{D}}{\partial t},
\end{aligned}
\end{equation}
where $\mathbf{E}$ and $\mathbf{H}$ are the electric and magnetic field
intensities, $\mathbf{D}$ and $\mathbf{B}$ are the flux
densities, and $\rho$ and $\mathbf{J}$ are the free charge and current
densities.
For scalar time-harmonic wave models, the Helmholtz equation
is~\cite{bayliss1983iterative, jia2025physics}:
\begin{equation}\label{eq:helmholtz}
\nabla^2 u(\mathbf{r}) + k^2(\mathbf{r}) u(\mathbf{r}) = -f(\mathbf{r}),
\end{equation}
where $u$, $k$, and $f$ denote the scalar field, wavenumber, and source
term, respectively.
Integral formulations describe field interactions through the Green's functions
and equivalent sources~\cite{shan2023physics, maokun2023solving, jiang2024physics}.
EFIE, MFIE, and CFIE express field relations involving surface currents on
conductors~\cite{shan2023physics, maokun2023solving}, while VIE describes
scattering in dielectric volumes~\cite{jiang2024physics}:
\begin{equation}\label{eq:vie}
\mathbf{E}(\mathbf{r}) = \mathbf{E}^{\mathrm{inc}}(\mathbf{r}) + k_b^2 \int_{\Omega} \mathbf{G}_b(\mathbf{r}, \mathbf{r}') \chi(\mathbf{r}') \mathbf{E}(\mathbf{r}') \, d\mathbf{r}',
\end{equation}
where $\mathbf{E}^{\mathrm{inc}}$ is the incident field, $k_b$ is the
background wavenumber, $\mathbf{G}_b$ is the dyadic Green's function,
and $\chi$ is the dielectric contrast within $\Omega$.

\textbf{Conservation and symmetry laws} constrain energy exchange and
relationships among field solutions.
Poynting's theorem describes electromagnetic energy balance and power flow,
while the field--power relation connects field amplitudes to carried or
received power.
Charge conservation requires
$\nabla \cdot \mathbf{J} + \partial \rho / \partial t = 0$.
The superposition principle permits the addition of field solutions in
linear media, while reciprocity relates responses under exchanged source
and observation configurations in reciprocal systems.
Translation and rotation symmetries preserve the form of electromagnetic
laws when the spatial reference frame is shifted or rotated.

\textbf{Boundary conditions} specify constraints on field solutions at
surfaces or domain boundaries.
A perfect electric conductor (PEC) boundary condition requires the
tangential electric field to vanish, whereas a Dirichlet boundary condition
prescribes the field value on the boundary~\cite{jia2025physics}:
\begin{equation}
\hat{\mathbf{n}} \times \mathbf{E} = \mathbf{0}
\quad (\mathrm{PEC}), \qquad
u(\mathbf{r}) = u_b(\mathbf{r})
\quad (\mathbf{r} \in \partial\Omega),
\end{equation}
where $\hat{\mathbf{n}}$ is the surface normal and $u_b$ is the prescribed
boundary value.
These constraints complement the field equations and help determine
physically admissible solutions.

\subsubsection{Radio Propagation Mechanisms}
Radio propagation mechanisms describe how radio waves propagate through
and interact with the environment.
They explain path formation and changes in amplitude, phase, delay,
direction, and polarization through local interaction rules and path-level
relations~\cite{born1999principles, chen2024diffraction, li2024radiogat}.
Conditioned on geometry, materials, and frequency, these relations connect
individual propagation paths to the composite channel response.

\textbf{Wave--environment interactions} describe how interfaces and
obstacles redirect and attenuate radio waves.
Snell's law determines refraction directions, while reflection/transmission
coefficients, including Fresnel coefficients, characterize amplitude and
phase changes at interfaces.
These coefficients depend on incidence angle, polarization, and material
properties.
Material penetration loss quantifies the reduction in transmitted power
as waves pass through walls and other lossy materials.
The Huygens--Fresnel principle represents wavefront evolution through
secondary wave sources whose superposition determines the propagated
field~\cite{born1999principles}.
GTD and UTD model edge diffraction~\cite{GTD,1451581,pallaprolu2025embracing},
with UTD providing a uniform treatment near shadow and reflection boundaries.
Knife-edge models approximate obstruction-induced diffraction
loss~\cite{chen2024diffraction,ferreira2016improvement}.

\textbf{Path and link behavior} connects propagation paths to link-level
channel quantities.
FSPL describes distance- and frequency-dependent attenuation in free
space~\cite{Friis}.
Path length and wave velocity determine propagation delay, while carrier
frequency sets the associated phase accumulation.
Relative motion produces Doppler shifts, and multipath combination
accounts for the amplitudes and phases of arriving components, producing
constructive or destructive interference.
Frequency-dependent phase differences between paths also explain
frequency-selective fading.

\subsubsection{Geometric and Environmental Knowledge}

Geometric and environmental knowledge specifies the scene-specific
conditions needed to apply propagation laws.
It captures geometry, deployment, material properties~\cite{RadioMapSeer, zhu2024physicsgeneralizable, wang2026iradiodiff},
and scene dynamics~\cite{RadioMapMotion, UrbanMIMOMap, UrbanRadio3D}.
These descriptors come from maps, surveys, material measurements, and
camera or LiDAR observations~\cite{SpectrumNet, IndoorRadioMap, M3SC, gharsallah2025multimodal, wang2026point}.
They specify boundary geometry, material settings, and feasible
paths~\cite{jia2025physics, jiang2024physics, zhao20253d, bai2025multi}.

\textbf{Geometry} describes building layouts, indoor floor plans, terrains,
object shapes, surface orientations, and
vegetation~\cite{rao20242d, RadioMapSeer, SpectrumNet }.
These descriptors identify obstacles, reflecting surfaces, and diffraction
edges that constrain propagation paths~\cite{chen2024diffraction}.

\textbf{Deployment and visibility} specify Tx/Rx positions, heights,
antenna orientations, and node and object
trajectories~\cite{jiang2026pihg,li2024radiogat,chen2026physically}.
Relative geometry determines path lengths, interaction angles, and
LoS/NLoS visibility~\cite{jiang2026pihg,li2024radiogat}.
Object motion changes blockage and scattering conditions.

\textbf{Materials} characterize the electromagnetic properties of surfaces
and propagation media~\cite{wang2026iradiodiff}.
Permittivity, conductivity, and permeability govern wave propagation and
attenuation, while surface roughness affects reflection and scattering.
Material labels, such as glass, metal, and concrete, support the assignment
of electromagnetic properties when direct measurements are
unavailable~\cite{wang2026iradiodiff, zhu2024physicsgeneralizable, yang2026bridging}.

\subsubsection{Structural and Statistical Knowledge}

Structural and statistical knowledge describes channel structures and
statistical properties arising from radio
propagation~\cite{3GPP_TR_38901, rappaport2024wireless, saleh1987statistical}.
Measurements, physical reasoning, and engineering models yield compact
descriptions of propagation effects across space, time, and
frequency~\cite{medeisis2000use, singh2012comparison, pmlr-v267-bock25a}.
These priors guide learning toward dominant channel components and
statistical behavior.
Their applicability depends on the scenario and observation
scale~\cite{wagle2026unlocking, lin2024physics, chakraborty2021domain}.

\textbf{Channel structure} describes how channel energy and dependencies
are organized.
Channel sparsity in angular, delay, Doppler, and polar (angle--distance)
domains provides compact representations, including angular--delay
dictionaries~\cite{pmlr-v267-bock25a}.
Low-rank structure captures dominant channel modes, while multipath
clustering groups paths with related arrival
characteristics~\cite{wagle2026unlocking}.
Spatial, temporal, and frequency correlations describe dependencies across
locations, time instants, and frequencies.
Uplink/downlink angular--delay reciprocity reflects shared propagation
geometry~\cite{lin2024physics}.
Local stationarity treats channel statistics as approximately stable
within limited regions or time intervals~\cite{3GPP_TR_38901, rappaport2024wireless}.

\textbf{Channel statistics} describe variability in channel amplitudes and
multipath dispersion.
Rayleigh and Rician distributions model small-scale fading without and
with a dominant component, respectively, while log-normal distributions
model shadowing.
Delay and angular spread distributions characterize dispersion in arrival
time and direction~\cite{rappaport2024wireless, 3GPP_TR_38901}.

\textbf{Empirical and stochastic models} summarize propagation regularities
for prediction and simulation.
LDPL, SPM, Okumura--Hata~\cite{medeisis2000use}, and COST-231 Hata
models~\cite{singh2012comparison} provide empirical path-loss predictions.
The Saleh--Valenzuela model describes clustered multipath arrivals and
power decay~\cite{saleh1987statistical}, while 3GPP models specify
scenario-dependent channel parameters and multipath
characteristics~\cite{3GPP_TR_38901}.

\subsubsection{Discussion}
The four categories in Table~\ref{tab:physical_knowledge} differ in
physical rigor, scene dependence, and computational tractability.
Fundamental electromagnetic laws and radio propagation mechanisms
constrain field evolution, energy conservation, and path interactions,
supporting physical consistency and generalization.
Geometric and environmental knowledge specifies the layouts, boundaries,
and material properties needed to apply these constraints to a particular
scene.
Structural and statistical knowledge provides compact priors when exact
field solutions are costly or environmental information is incomplete.
These knowledge types complement one another: geometry and material
properties define the interaction conditions for reflection and diffraction,
while angular--delay sparsity and spatial correlation guide predictions
in sparsely measured regions or environments with unresolved scatterers.
Combining physical constraints, environmental context, and statistical
priors helps AI models balance physical fidelity, data efficiency,
and inference speed across propagation scenarios.

\subsection{Physical knowledge representation}
Bridging abstract physical principles
with computational modeling pipelines
requires expressing domain knowledge
in well-defined mathematical or structural forms.
In this subsection, we categorize physical knowledge
representations in radio propagation modeling
into seven distinct types, spanning analytical equations,
numerical realizations, and structured scene descriptors.
Table~\ref{tab:physical_knowledge_representation}
summarizes seven forms of physical knowledge representation
used in radio propagation modeling,
with representative equations and illustrations.

\begin{table*}[tb]
\centering
  \vspace{-2mm}
\caption{Physical knowledge representations for radio propagation modeling.}
  \vspace{-2mm}
\label{tab:physical_knowledge_representation}
\footnotesize
\input{tables/KnowRepre.tex}
  \vspace{-2mm}
\end{table*}

\subsubsection{Algebraic Equations}
Algebraic equations express propagation knowledge as explicit equalities
or inequalities among physical quantities.
As summarized in Table~\ref{tab:physical_knowledge_representation},
FSPL, the Friis transmission equation~\cite{Friis}, and field-to-power
relations connect quantities such as distance, frequency, antenna gain,
field strength, and received power.
These expressions provide computationally efficient physical baselines
and can be used to construct input features or constrain model predictions.

\subsubsection{Differential Equations}
Differential equations describe local relations governing the continuous
spatial and temporal evolution of electromagnetic fields or channel states
through partial or ordinary derivatives.
They specify field coupling and rates of change subject to initial
and boundary conditions.
Maxwell's equations in Eq.~\eqref{eq:maxwell} describe electromagnetic
field coupling, while the Helmholtz equation in Eq.~\eqref{eq:helmholtz}
describes scalar time-harmonic wave propagation~\cite{bayliss1983iterative}.
Xiao et al.~\cite{xiao2023data} formulate spatial channel inference
as an initial-value problem for a neural ordinary differential equation
(ODE). Starting from the static CSI at the nearest sampled location,
they integrate the spatial channel gradient along the line segment
to the target location.

\subsubsection{Integral Equations}
Integral equations express nonlocal field relationships through distributed
equivalent sources or material contrasts weighted by Green's functions.
In the VIE in Eq.~\eqref{eq:vie}, the total field is the incident field
plus scattered contributions integrated over an inhomogeneous dielectric
domain~\cite{jiang2024physics}.
With an appropriate Green's function, radiation conditions are built into
the formulation, and discretization can be confined to scattering structures.
These formulations embed wave scattering and spatial superposition into
AI models for path-loss prediction and channel
estimation~\cite{jiang2024physics, umer2026neural}.

\subsubsection{Empirical Statistical Model}
Empirical statistical models use measurement-calibrated relationships
and probability distributions to describe signal attenuation and channel
variability.
LDPL with log-normal shadowing, summarized in
Table~\ref{tab:physical_knowledge_representation}, captures distance-dependent
attenuation and shadowing~\cite{rappaport2024wireless}.
For small-scale channels, Rayleigh and Rician fading distributions and
stochastic channel profiles summarize multipath variability through compact
parametric descriptions~\cite{3GPP_TR_38901, saleh1987statistical}.
These models provide physical baselines for residual learning and
regularize predicted channel statistics.

\subsubsection{Simulation Results}
Simulation results are numerical realizations of physical or statistical
propagation models for specific scene configurations.
As illustrated in Table~\ref{tab:physical_knowledge_representation},
ray tracing produces propagation paths~\cite{3DCKM}, while full-wave solvers
such as FDTD, FEM, and MoM produce sampled electromagnetic
fields~\cite{sullivan2013electromagnetic, hiptmair2002finite, chen2018computational}.
These outputs capture scenario-specific wave interactions as radio maps,
multipath delay-angle profiles, and synthetic channel matrices.
These outputs provide pre-training data, multi-fidelity priors, and
teacher supervision for learning from sparse measurements.

\subsubsection{Geometric Representations}
Geometric representations encode obstacle occupancy, structural boundaries,
terrain elevations, and transceiver layouts.
Common formats include 2D binary building or floor-plan maps,
3D LiDAR point clouds, and surface meshes of building facets and indoor
partitions, depending on sensor availability and modeling fidelity.
Complex 3D environments can also be reduced to 2D abstractions
to lower computational cost.
For example, a virtual obstacle model captures aggregate blockage
and scattering attenuation through an equivalent direct path intersecting
an effective obstacle.
These spatial inputs condition neural networks on local blockage
and reflection geometry.

\begin{figure*}[t]
\centering
  \vspace{-2mm}
\includegraphics[width=0.95\textwidth]{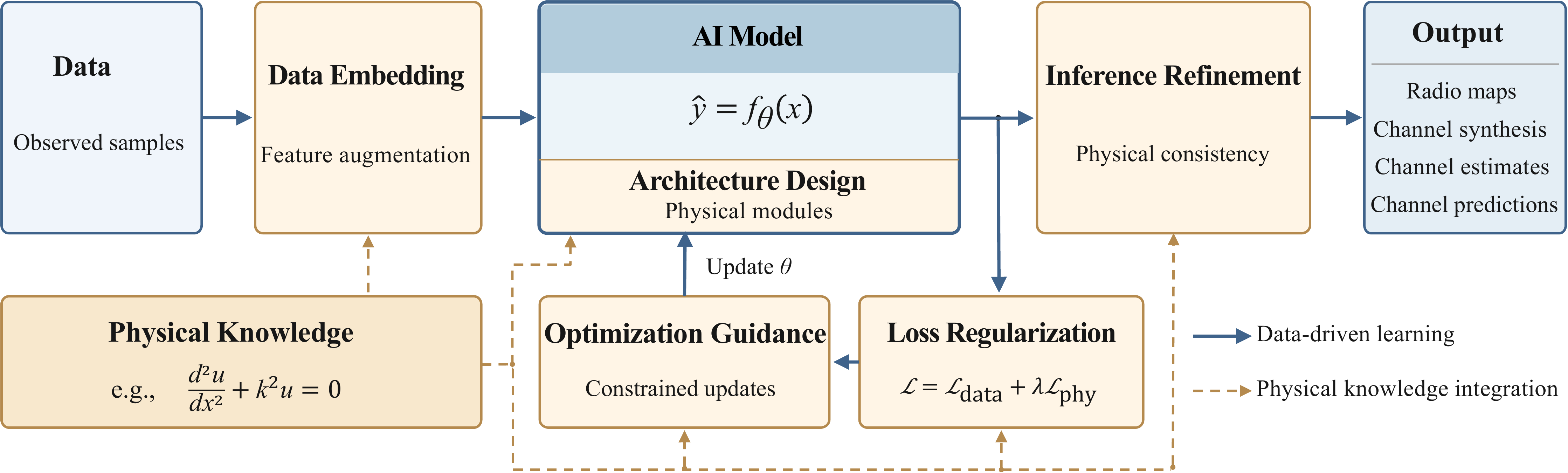}
\vspace{-2mm}
\caption{Physics-Informed AI for radio propagation modeling.}
\label{fig:Integraion}
\vspace{-4mm}
\end{figure*}

\subsubsection{Knowledge Graphs}
Knowledge graphs represent physical entities, environmental elements,
and domain concepts as nodes connected by typed relations.
Table~\ref{tab:physical_knowledge_representation} illustrates two
complementary forms.
Propagation environment graphs encode spatial topology, with transmitters,
walls, building edges, and receivers linked by LoS, reflection,
or diffraction relations.
Physical dependency graphs describe how interaction coefficients depend
on material permittivity, incidence angle, and polarization.
These relations support structured message passing in graph neural networks
and symbolic reasoning for propagation modeling across scene topologies.

\subsection{Physical Knowledge Integration}
In this subsection, we introduce how physical knowledge is
integrated into AI models for radio propagation modeling.
Incorporating physical domain knowledge into AI models requires
translating abstract propagation laws and environmental
descriptors into operational mechanisms within the learning
workflow.
During data preparation, physical knowledge guides the construction
of input features, conditioning signals, training targets, and
augmented samples.
During model training, governing equations and propagation
constraints are formulated as differentiable penalty terms within
the loss function, while structural priors and analytical
operators can be embedded directly into network topologies,
inference procedures, and parameter optimization rules.
Based on our review of existing literature and as illustrated in
Fig.~\ref{fig:Integraion}, we categorize physics-informed AI
approaches into five operational levels, namely data-level
embedding, loss-level regularization, architecture-level mapping,
inference-level reasoning, and optimization-level guidance,
alongside multi-level combinations that fuse complementary
mechanisms.

\begin{table*}[tb]
\centering
\vspace{-2mm}
\caption{Physical knowledge types and integration methods in representative studies.}
  \vspace{-2mm}
\label{tab:physical_knowledge_integration}
\footnotesize
\input{tables/phyKnowInter.tex}
\vspace{-4mm}
\end{table*}

\subsubsection{Data Embedding}
Data embedding uses physical knowledge to construct model inputs,
training targets, or additional training samples.
In residual learning, for example, subtracting a propagation baseline
from a measurement defines the training target~\cite{zheng2023cell}.
Adding the baseline to the predicted residual within the model's
forward pass is an architectural operation~\cite{feng2025physics}.

\textbf{Physics-Derived Features and Conditional Inputs.}
This mechanism converts physical knowledge $\mathcal{K}$ into numerical
features $\mathbf{z}_{\mathcal{K}}$ used as model inputs or conditioning variables:
\begin{equation}
\mathcal{K} \longrightarrow \mathbf{z}_{\mathcal{K}} \longrightarrow \text{Model Input}.
\end{equation}
LoS visibility maps
\cite{zhao20253d, li2026physical, shi2026transformer, ratnam2020fadenet}
and radio depth maps~\cite{li2024radiogat} encode blockage inferred from
transceiver geometry and building layouts.
LDPL- or FSPL-based maps supply coarse attenuation priors for radio map
learning~\cite{suto2021image, jiang2025unirm}.
Material reflection/transmission coefficients and access-point locations
provide physical conditions for indoor radio map
generation~\cite{wang2026iradiodiff, lu2025sip2net}.
Geometry-aware relative features encode spatial symmetries for
self-supervised pretraining and zero-shot estimation~\cite{yang2026fm}.
At the channel level, simulated RSS maps provide propagation-aware
inputs~\cite{javid2025physics}, while channel statistics and side information
condition diffusion-based estimation~\cite{zhou2025generative}.

\textbf{Physics-Guided Data Augmentation.}
Physical invariants and conservation laws can also be leveraged
to expand training datasets and improve cross-scenario
generalization without incurring additional measurement or
ray-tracing costs.
By exploiting fundamental propagation symmetries,
such as spatial translation, rotation, and electromagnetic
reciprocity, new physically valid input-output pairs are
synthesized from existing samples to enrich training diversity
and prevent overfitting to specific geometric orientations
\cite{jin2025sandwich, 11680013, hehn2025differentiable}.

\subsubsection{Loss Regularization}
Physical knowledge can be integrated into the training process
through loss functions derived from task-specific propagation
relations or regularization terms grounded in fundamental
physical principles.
Incorporating physical constraints into the optimization
objective reshapes the loss landscape and encourages
gradient-based training to converge toward physically plausible
solutions.
In general, loss regularizations augment standard empirical
supervision with a weighted physical penalty term:
\begin{equation}
\mathcal{L} = \mathcal{L}_{\mathrm{data}} + \lambda_{\mathrm{phy}}\mathcal{L}_{\mathrm{phy}},
\end{equation}
where $\mathcal{L}_{\mathrm{data}}$ measures the discrepancy
between model predictions and observed or simulated ground truth,
$\mathcal{L}_{\mathrm{phy}}$ quantifies violations of physical
laws, and $\lambda_{\mathrm{phy}}$ controls the trade-off between
data fidelity and physical consistency.
Depending on the underlying domain knowledge,
$\mathcal{L}_{\mathrm{phy}}$ arises from three main categories of
constraints.

\textbf{Governing Equation and Boundary Constraints.}
Governing equations describe field evolution, while boundary conditions
constrain fields at interfaces and domain boundaries.
The loss can penalize differential-equation residuals
\cite{zou2026pimv, jia2025physics}, integral and related propagation-model
residuals~\cite{jiang2024physics, limmer2023physics, du2025physics, li2026phy2},
and violations of interface or radiation conditions~\cite{jia2025physics}.
These penalties encourage physically consistent predictions at unmeasured
locations.
For the time-harmonic scalar Helmholtz equation in Eq.~\eqref{eq:helmholtz},
a representative loss combines interior equation residuals and boundary
penalties~\cite{jia2025physics}:
\begin{equation}
\mathcal{L}_{\mathrm{phy}} = \left\|\nabla^2 \hat{u}(\mathbf{r}) + k^2(\mathbf{r})\hat{u}(\mathbf{r}) + f(\mathbf{r})\right\|_2^2 + \beta_{\mathrm{BC}}\mathcal{L}_{\mathrm{BC}},
\end{equation}
where $\hat{u}(\mathbf{r})$ is the predicted field, $k(\mathbf{r})$ is the
spatially varying wavenumber, $f(\mathbf{r})$ is the source term, and
$\beta_{\mathrm{BC}}$ weights the boundary penalty $\mathcal{L}_{\mathrm{BC}}$.
For multi-source coverage modeling, LDPL and multi-transmitter power
superposition yield a governing differential equation.
Its residual is added to the data loss to encourage propagation-consistent
predictions~\cite{shahid2025reveal}.

\textbf{Propagation Relation and Observation Consistency Constraints.}
These constraints align predicted channel quantities with analytical
propagation laws and physical measurement processes.
Propagation consistency requires the received power computed from predicted
CSI to agree with path-loss models or RSS maps~\cite{javid2025physics, liu2025pinn}.
Observation consistency requires estimated channels to reproduce received
measurements through the pilot transmission or sensing operator.
Related spatial consistency constraints use channel-chart regularization
and gradient supervision~\cite{stephan2025channel, wang2026rethinking}.
Decomposing propagation into a dominant macroscopic component and a
multipath residual also supports directional consistency constraints
for few-shot diffusion learning under limited data~\cite{wang2026radiodiff}.

\textbf{Structural and Statistical Prior Constraints.}
Well-characterized channel regularities and probabilistic
distributions provide compact regularizers for ill-posed channel
estimation and radio map reconstruction.
Representative penalties enforce angular-delay sparsity,
spatial-frequency correlation structures, and canonical fading or
shadowing statistics
\cite{wagle2026unlocking, fan2026physical, wu2025generalizable}.
In addition, embedding physical geometric relationships among
angle of arrival, time of arrival, and power-angle-delay profiles
into learned channel embeddings regularizes latent
representations and enables radio map construction without
requiring explicit receiver position labels
\cite{xing2026physical}.

\subsubsection{Architecture Design}
Physical knowledge can be embedded directly into a model's structure
to guide its forward computation according to propagation
principles~\cite{jiang2026pihg, chen2026radiodun}.
Propagation relations, physical computations, and structural priors
inform network connections, deterministic modules, latent representations,
and state updates~\cite{wang2025physics, pmlr-v267-bock25a, sang2026continuous}.
These designs constrain the hypothesis space and support physical
consistency and generalization with limited training data.
We distinguish four design approaches according to how physical
knowledge is translated into network components.

\textbf{Propagation-Aware Connectivity.}
Spatial proximity, geometric visibility, and multipath
interaction rules can be mapped directly onto graph adjacency
matrices, heterogeneous node and edge types, or physics-guided
attention biases
\cite{jiang2026pihg, li2024radiogat, liu2025pinn, takagi2026channel}.
By structuring message passing and feature aggregation along
physically valid propagation paths rather than uniform Euclidean
grids, graph neural networks and attention architectures capture
non-Euclidean blockage and reflection dependencies across complex
environments.

\textbf{Physics-Based Computational Modules.}
Known propagation operations, including FSPL, array responses,
knife-edge diffraction, and coherent multipath summation, can be retained
as fixed differentiable modules, while trainable subnetworks estimate
unknown environmental parameters or residual components
\cite{wang2025physics, chen2024diffraction, chen2025learning, wen2026bridging, umer2026neural}.
A representative formulation is:
\begin{equation}
\widehat{\mathbf{y}} = \mathcal{S}_{\mathcal{K}}\big(g_\theta(\mathbf{x})\big),
\end{equation}
where $g_\theta$ maps input $\mathbf{x}$ to latent physical quantities,
and $\mathcal{S}_{\mathcal{K}}$ is a fixed propagation operator producing
$\widehat{\mathbf{y}}$.
For example, PIDRTN couples a U-Net estimator with a parameter-free
nonlinear propagation module to separate learned scene effects from
prescribed propagation computations~\cite{wang2025physics}.
Related recurrent models use physics-guided GRU branches or neural
ODEs between LSTM updates to combine learned and physical
dynamics~\cite{wang2026physics, xiao2022mobile}.

\textbf{Physical Parameters as Latent Variables.}
Physics-informed architectures can parameterize
intermediate latent variables or outputs as physically meaningful
propagation parameters, such as path delays, arrival angles,
and sparse steering dictionary coefficients
\cite{pmlr-v267-bock25a, lin2024physics, zhang2026rf}.
B\"{o}ck et al.~\cite{pmlr-v267-bock25a} combine a physical angular-delay
dictionary with sparse Bayesian latent variables at the architecture level to
learn channel distributions from compressed observations.

\textbf{Physics-Guided State Updates.}
Algorithm unrolling maps successive solver iterations to network
layers~\cite{chen2026radiodun, wang2025dulrtc, shan2023physics}.
Neural ODEs integrate channel derivatives over
distance~\cite{xiao2023data} or time.
ODE-Former~\cite{xiao2025ode} evolves implicit path components
between observation times and fuses them to predict CSI.
Sang et al.~\cite{sang2026continuous} place pilots at Chebyshev
nodes and use neural ODEs to extend attention to continuous time.

\subsubsection{Inference Refinement}
Inference refinement uses physical propagation models, observation
operators, and domain rules to improve predictions at test time while
keeping network parameters fixed.
Physical knowledge guides intermediate estimates during iterative
inference or corrects final outputs, promoting consistency with
propagation behavior and available measurements.
These two strategies are described below.

\textbf{Physics-Guided Iterative Inference.}
During multi-step generative or iterative reconstruction,
physical observation likelihoods can continuously steer the
inference trajectory toward measurement-consistent solutions.
In diffusion-based channel estimation and radio map recovery,
a pretrained generative model supplies the learned channel prior
while each reverse denoising step incorporates the pilot
observation likelihood or propagation knowledge,
ensuring that intermediate and final estimates remain faithful to
observed signals
\cite{zhou2025generative, yang2026generative, yang2026radiotrace, guo2026rmprior}.
In generative ray path sampling, Eertmans et al.~\cite{eertmans2026transform}
use a visibility mask to restrict each step to objects visible from the
current interaction point.

\textbf{Physics-Based Output Refinement.}
At the final prediction stage, analytical propagation formulas,
superposition laws, or spatial covariance models can refine raw
network outputs to eliminate unphysical artifacts.
For instance, learned source-wise spatial loss fields can be
combined via physical power superposition during inference to
reconstruct composite multi-emitter maps \cite{shrestha2022deep},
while analytical reflection and diffraction corrections or
Gaussian process conditioning refine unobserved multipath
responses \cite{cao2026photon, sun2026channel}.

\subsubsection{Optimization Guidance}
Optimization guidance incorporates physical 
knowledge into the optimization of model or physical parameters 
by modifying parameter update rules, restricting feasible parameter 
spaces, or designing physics-based optimization schedules. 
For example, Chen et al.~\cite{chen2026physically} leverage 
structured shape priors to restrict geometric optimization to 
a low-dimensional parameter space during differentiable RT 
calibration. They further adopt a coarse-to-fine optimization 
strategy that progressively transitions from a phase-agnostic 
surrogate to the exact FFT-based transform, mitigating local 
non-convexity arising from wave phase variations.

\subsubsection{Multi-Level Physics Integration}
Multi-level integration combines complementary physical priors across
the learning workflow.
Physics-derived inputs can be paired with physical losses to encode
propagation conditions and regularize model fitting
\cite{seretis2022toward}.
Propagation-aware architectures can be combined with sparsity
regularization to preserve channel structure
\cite{fan2026physical,wagle2026unlocking}.
Physical propagation modules can also be coupled with constrained
parameter search and physics-based optimization schedules for calibration
\cite{chen2026physically}.
Priors embedded during training can be complemented by inference
refinement based on current observations and propagation conditions
\cite{stephan2025channel}.

\subsection{Discussion}
Physical knowledge types, representations, and integration mechanisms
form a many-to-many relationship: the type specifies what is known,
the representation makes it computable, and the mechanism determines
how it influences the model.
Fundamental laws expressed as differential or integral equations support
residual losses or solver-based architectures, provided that the output
variables and material and boundary models are consistent with the
formulation~\cite{jiang2024physics,shan2023physics}.
Algebraic propagation relations supply input features or deterministic
operators, while geometric representations and knowledge graphs encode
scene conditions or propagation connectivity
\cite{chen2024diffraction,li2024radiogat}.
Structural and statistical knowledge provides compact empirical models
and regularizers when environmental descriptions are incomplete, while
simulation results supply training samples within the simulator's
modeling assumptions.
The same empirical LDPL model, for example, can supply an input trend map
for learning shadowing corrections~\cite{suto2021image} or a gradient
reference that regularizes spatial attenuation patterns
\cite{yang2025physics}.
Model design should therefore match constraint strength to the prior's
reliability and validity range: reliable, tractable relations
can be fixed in forward operators, while approximate priors can remain
adjustable through weighted penalties or residual learning.
Available scene information and observations determine which physical
quantities can be evaluated or calibrated, while differentiability and
computational cost affect how they enter training and forward computation.
At inference, physical operators and current observations can refine
estimates while trained network parameters remain fixed; physical
restrictions on parameter search or update procedures guide model or
scene-parameter optimization.
Table~\ref{tab:physical_knowledge_integration} summarizes representative
combinations of knowledge types and integration mechanisms.

%% file: tables/physicalKnow.tex
\begingroup
\setlength{\tabcolsep}{3pt}
\renewcommand{\arraystretch}{0.95}
\linespread{0.95}\selectfont
\setlength{\parindent}{0pt}
\setlength{\parskip}{0pt}
\newlength{\pkgroupwidth}
\newlength{\pkexamplewidth}
\setlength{\pkgroupwidth}{0.210\textwidth}
\setlength{\pkexamplewidth}{\dimexpr0.575\textwidth-4\tabcolsep\relax}
\newcommand{\pkitem}[1]{\par\begingroup
  \hangindent=0.9em\hangafter=1
  \noindent\makebox[0.9em][l]{\textbullet}#1\strut\par\endgroup}
\newcommand{\pkrepresentatives}[1]{%
  \raisebox{\depth}{%
  \setlength{\aboverulesep}{0.5pt}%
  \setlength{\belowrulesep}{0.5pt}%
  \begin{tabular}[c]{@{}
    >{\raggedright\arraybackslash}m{\pkgroupwidth}
    >{\raggedright\arraybackslash}m{\pkexamplewidth}@{}}
  #1
  \end{tabular}}}
\begin{tabular}{@{}
>{\raggedright\arraybackslash}m{0.215\textwidth}
>{\raggedright\arraybackslash}m{\pkgroupwidth}
>{\raggedright\arraybackslash}m{\pkexamplewidth}@{}}
\toprule[0.9pt]
\noalign{\vskip-0.6pt}
\textbf{Physical knowledge type} &
\multicolumn{2}{>{\centering\arraybackslash}m{\dimexpr\pkgroupwidth+\pkexamplewidth+2\tabcolsep\relax}@{}}{%
\makebox[\linewidth][c]{\hspace*{-64pt}\textbf{Representative knowledge}\hspace*{64pt}}} \\
\noalign{\vskip0.6pt}
\midrule[0.6pt]
\textbf{Fundamental Electromagnetic Laws} &
\multicolumn{2}{>{\raggedright\arraybackslash}m{\dimexpr\pkgroupwidth+\pkexamplewidth+2\tabcolsep\relax}@{}}{%
\pkrepresentatives{%
Field equations &
\pkitem{Maxwell's equations}
\pkitem{Helmholtz equations~\cite{bayliss1983iterative}}
\pkitem{Maxwell-derived integral formulations (VIE, EFIE, MFIE, and CFIE)~\cite{jiang2024physics,shan2023physics,maokun2023solving}} \\
\midrule[0.25pt]
Conservation and symmetry laws &
\pkitem{Poynting's theorem}
\pkitem{Field--power relation}
\pkitem{Charge conservation}
\pkitem{Superposition principle}
\pkitem{Reciprocity}
\pkitem{Translation and rotation symmetries} \\
\midrule[0.25pt]
Boundary conditions &
\pkitem{Perfect electric conductor (PEC) boundary condition}
\pkitem{Dirichlet boundary condition~\cite{jia2025physics}}
}} \\
\midrule[0.4pt]

\textbf{Radio Propagation Mechanisms} &
\multicolumn{2}{>{\raggedright\arraybackslash}m{\dimexpr\pkgroupwidth+\pkexamplewidth+2\tabcolsep\relax}@{}}{%
\pkrepresentatives{%
Wave--environment interactions &
\pkitem{Snell's law and Fresnel coefficients}
\pkitem{Reflection/transmission coefficients}
\pkitem{Material penetration loss}
\pkitem{Huygens--Fresnel principle~\cite{born1999principles}}
\pkitem{GTD/UTD~\cite{GTD, 1451581,pallaprolu2025embracing}}
\pkitem{knife-edge models~\cite{chen2024diffraction,ferreira2016improvement}}
\\
\midrule[0.25pt]
Path and link behavior &
\pkitem{FSPL~\cite{Friis}}
\pkitem{Path-length--delay and phase relations}
\pkitem{Doppler shifts}
\pkitem{Multipath combination}
}} \\

\midrule[0.4pt]
\textbf{Geometric and Environmental Knowledge} &
\multicolumn{2}{>{\raggedright\arraybackslash}m{\dimexpr\pkgroupwidth+\pkexamplewidth+2\tabcolsep\relax}@{}}{%
\pkrepresentatives{%
Geometry &
\pkitem{Building layouts, floor plans, and terrains}
\pkitem{Object shapes, surface orientations, and vegetation} \\
\midrule[0.25pt]
Deployment and visibility &
\pkitem{Tx/Rx positions, heights, and antenna orientations}
\pkitem{Node and object trajectories}
\pkitem{LoS/NLoS}\\
\midrule[0.25pt]
Materials &
\pkitem{Permittivity, conductivity, and permeability}
\pkitem{Material labels~\cite{wang2026iradiodiff}}
\pkitem{Surface roughness} 
}} \\

\midrule[0.4pt]
\textbf{Structural and Statistical Knowledge} &
\multicolumn{2}{>{\raggedright\arraybackslash}m{\dimexpr\pkgroupwidth+\pkexamplewidth+2\tabcolsep\relax}@{}}{%
\pkrepresentatives{%
Channel structure &
\pkitem{Channel sparsity (angular, delay, Doppler, and polar domains)~\cite{pmlr-v267-bock25a}}
\pkitem{Low-rank structure}
\pkitem{Multipath clustering~\cite{wagle2026unlocking}}
\pkitem{Spatial, temporal, and frequency correlation}
\pkitem{Uplink/downlink angular--delay reciprocity~\cite{lin2024physics}}
\pkitem{Local stationarity} \\
\midrule[0.25pt]
Channel statistics &
\pkitem{Rayleigh/Rician fading}
\pkitem{Log-normal shadowing}
\pkitem{Delay and angular spread distributions} \\
\midrule[0.25pt]
Empirical and stochastic models &
\pkitem{LDPL}
\pkitem{SPM}
\pkitem{Okumura--Hata~\cite{medeisis2000use}, COST-231 Hata~\cite{singh2012comparison}}
\pkitem{Saleh--Valenzuela~\cite{saleh1987statistical}, 3GPP model~\cite{3GPP_TR_38901}}
}} \\

\bottomrule[0.9pt]
\end{tabular}
\endgroup

%% file: tables/KnowRepre.tex
\begingroup
\setlength{\tabcolsep}{4pt}
\setlength{\extrarowheight}{2pt}
\setlength{\aboverulesep}{1.5pt}
\setlength{\belowrulesep}{3pt}
\setlength{\jot}{2pt}
\renewcommand{\arraystretch}{1.10}
\begin{tabular}{@{}
>{\raggedright\arraybackslash}m{0.220\textwidth}
>{\raggedright\arraybackslash}m{\dimexpr0.780\textwidth-2\tabcolsep\relax}@{}}
\toprule[0.9pt]
\textbf{Knowledge representation} &
\textbf{Representative forms and illustrations} \\
\midrule[0.6pt]
\textbf{Algebraic Equations} &
\textbullet\enspace Field-to-power relation:
\(\displaystyle P_r=\frac{|\mathbf E|^2A_e}{2\eta_0}\).\par
\textbullet\enspace Friis equation~\cite{Friis}:
\(\displaystyle P_r=P_tG_tG_r
\left(\frac{\lambda_0}{4\pi d}\right)^2\).\par
\textbullet\enspace FSPL equation:
\(\displaystyle \mathrm{FSPL}_{\mathrm{dB}}(d,f)
=20\log_{10}\!\left(\frac{4\pi df}{c}\right)\).\\

\midrule[0.35pt]
\textbf{Differential Equations} &
\textbullet\enspace Maxwell's equations:
\(\nabla\!\cdot\!\mathbf D=\rho,\quad
\nabla\!\cdot\!\mathbf B=0,\quad
\nabla\!\times\!\mathbf E=-\partial_t\mathbf B,\quad
\nabla\!\times\!\mathbf H=\mathbf J+\partial_t\mathbf D\).\par
\textbullet\enspace Helmholtz equation~\cite{bayliss1983iterative}:
\(\nabla^2\mathbf E+k^2\mathbf E=\mathbf 0\). \\
\midrule[0.35pt]
\textbf{Integral Equations} &
\textbullet\enspace VIE~\cite{jiang2024physics}:
\(\displaystyle
E(\mathbf r)=E^{\mathrm{inc}}(\mathbf r)
+k_b^2\!\int_{\Omega}
G_b(\mathbf r,\mathbf r')\chi(\mathbf r')E(\mathbf r')
\,\mathrm d\mathbf r'\).\\

\midrule[0.35pt]
\textbf{Empirical Statistical Models} &
\textbullet\enspace LDPL~\cite{rappaport2024wireless}:
\(\displaystyle
\mathrm{PL}_{\mathrm{dB}}(d)
 =\mathrm{PL}_{\mathrm{dB}}(d_0)
   +10n\log_{10}\!\left(\frac{d}{d_0}\right)+X_\sigma\). \\
\midrule[0.35pt]
\textbf{Geometric Representations} &
\begin{minipage}[b]{\linewidth}
\begin{minipage}[t]{0.32\linewidth}
\textbullet\enspace Binary building maps:\par\smallskip
\centering
\includegraphics[width=2.8cm,height=1.9cm,keepaspectratio]{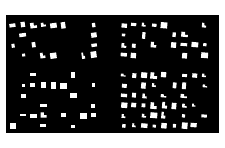}
\end{minipage}\hfill
\begin{minipage}[t]{0.32\linewidth}
\textbullet\enspace 3D point clouds:\par\smallskip
\centering
\includegraphics[width=2.8cm,height=1.9cm,keepaspectratio]{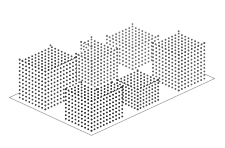}
\end{minipage}\hfill
\begin{minipage}[t]{0.32\linewidth}
\textbullet\enspace Surface meshes:\par\smallskip
\centering
\includegraphics[width=2.8cm,height=1.9cm,keepaspectratio]{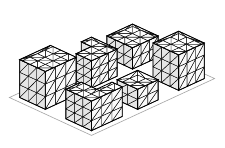}
\end{minipage}\par\vspace{0pt}
\end{minipage} \\
\midrule[0.35pt]
\textbf{Knowledge Graphs} &
\begin{minipage}[b]{\linewidth}
\begin{minipage}[t]{0.49\linewidth}
\textbullet\enspace Propagation environment graph:\par\smallskip
\centering
\input{figures/knowledge_representation/environment_graph.tex}\par\vspace{0pt}
\end{minipage}\hfill
\begin{minipage}[t]{0.49\linewidth}
\textbullet\enspace Physical dependency graph:\par\smallskip
\centering
\input{figures/knowledge_representation/propagation_physics_graph.tex}\par\vspace{0pt}
\end{minipage}\par\vspace{0pt}
\end{minipage}
\\
\midrule[0.35pt]
\textbf{Simulation Results} &
\begin{minipage}[b]{\linewidth}
\begin{minipage}[t]{0.32\linewidth}
\textbullet\enspace Ray tracing:\par\smallskip
\centering
\makebox[\linewidth][c]{%
\hspace*{3mm}%
\includegraphics[width=3.0cm]{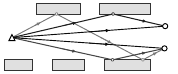}%
\hspace*{-3mm}}
\end{minipage}\hfill
\begin{minipage}[t]{0.49\linewidth}
\textbullet\enspace Field simulation (FDTD/FEM/MoM)~\cite{sullivan2013electromagnetic,hiptmair2002finite,chen2018computational}:\par\smallskip
\centering
\makebox[\linewidth][c]{%
\hspace*{3mm}%
\includegraphics[width=2.7cm]{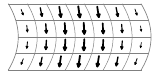}%
\hspace*{-3mm}}
\end{minipage}\par\vspace{0pt}
\end{minipage} \tabularnewline[3pt]
\bottomrule[0.9pt]
\end{tabular}
\endgroup

%% file: figures/knowledge_representation/environment_graph.tex
\begin{tikzpicture}[
  x=0.85cm,y=0.72cm,
  font=\fontsize{8}{9}\selectfont,
  >={Stealth[length=1.15mm,width=0.75mm]},
  baseline=(current bounding box.center),
  krEntity/.style={draw=black,circle,minimum size=3mm,
    inner sep=0pt,line width=0.4pt},
  krRelation/.style={->,draw=black!75,line width=0.4pt},
  krEdgeLabel/.style={font=\fontsize{7.5}{8.5}\selectfont,
    fill=none,inner sep=0.7pt},
  krName/.style={inner sep=1pt,align=center}]
  \node[krEntity,fill=black!75,minimum size=3.6mm] (krTx) at (0.2,0) {};
  \node[krEntity,fill=black!35] (krWall) at (2.2,0.85) {};
  \node[krEntity,fill=black!35] (krEdge) at (2.2,-0.85) {};
  \node[krEntity,fill=black!10] (krRxOne) at (4.8,0.85) {};
  \node[krEntity,fill=black!10] (krRxTwo) at (4.8,-0.85) {};

  \node[krName,anchor=east] at (-0.05,0) {Tx};
  \node[krName,anchor=south] at (2.2,1.03) {Wall};
  \node[krName,anchor=south west] at (2.35,-0.67) {Building edge};
  \node[krName,anchor=west] at (5.00,0.85) {Rx$_1$};
  \node[krName,anchor=west] at (5.00,-0.85) {Rx$_2$};

  \draw[krRelation] (krTx) --
    node[krEdgeLabel,sloped,above=1pt] {illuminates} (krWall);
  \draw[krRelation] (krWall) --
    node[krEdgeLabel,above=1pt] {reflects toward} (krRxOne);
  \draw[krRelation] (krTx) --
    node[krEdgeLabel,sloped,below=1pt] {illuminates} (krEdge);
  \draw[krRelation] (krEdge) --
    node[krEdgeLabel,below=1pt] {diffracts toward} (krRxTwo);
  \draw[krRelation] (krTx) --
    node[krEdgeLabel,sloped,below=1pt,pos=0.60] {LoS link} (krRxOne);
\end{tikzpicture}

%% file: figures/knowledge_representation/propagation_physics_graph.tex
\begin{tikzpicture}[
  x=0.90cm,y=0.72cm,
  font=\fontsize{8}{9}\selectfont,
  >={Stealth[length=1.15mm,width=0.75mm]},
  baseline=(current bounding box.center),
  kpEntity/.style={draw=black,circle,minimum size=3mm,
    inner sep=0pt,line width=0.4pt},
  kpRelation/.style={->,draw=black!75,line width=0.4pt},
  kpEdgeLabel/.style={font=\fontsize{7.5}{8.5}\selectfont,
    fill=none,inner sep=0.7pt},
  kpName/.style={inner sep=1pt,align=center}]
  \node[kpEntity,fill=black!75,minimum size=3.6mm] (kpReflection) at (2.5,0) {};
  \node[kpEntity,fill=black!35] (kpPermittivity) at (0.75,0.8) {};
  \node[kpEntity,fill=black!10] (kpMaterial) at (0.75,-0.8) {};
  \node[kpEntity,fill=black!35] (kpAngle) at (4.25,0.8) {};
  \node[kpEntity,fill=black!35] (kpPolarization) at (4.25,-0.8) {};

  \node[kpName,anchor=north east] at (2.55,-0.23) {Reflection\\coefficient};
  \node[kpName,anchor=south] at (0.75,0.98) {Permittivity};
  \node[kpName,anchor=north] at (0.75,-0.98) {Material};
  \node[kpName,anchor=south] at (4.25,0.98) {Incidence angle};
  \node[kpName,anchor=north] at (4.25,-0.98) {Polarization};

  \draw[kpRelation] (kpMaterial) --
    node[kpEdgeLabel,left=1pt,align=center] {has\\property} (kpPermittivity);
  \draw[kpRelation] (kpReflection) --
    node[kpEdgeLabel,sloped,above=1pt] {depends on} (kpPermittivity);
  \draw[kpRelation] (kpReflection) --
    node[kpEdgeLabel,sloped,above=1pt] {depends on} (kpAngle);
  \draw[kpRelation] (kpReflection) --
    node[kpEdgeLabel,sloped,below=1pt] {depends on} (kpPolarization);
\end{tikzpicture}

%% file: tables/phyKnowInter.tex
\begingroup
\newcommand{\pkicite}[1]{{\scriptsize\cite{#1}}}
\setlength{\tabcolsep}{4pt}
\setlength{\arrayrulewidth}{0.5pt}
\setlength{\extrarowheight}{3pt}
\renewcommand{\arraystretch}{1.25}
\begin{tabular}{@{}
>{\raggedright\arraybackslash}m{0.20\textwidth}|
*{5}{>{\centering\arraybackslash}m{\dimexpr(0.80\textwidth-12\tabcolsep-6\arrayrulewidth)/6\relax}|}
>{\centering\arraybackslash}m{\dimexpr(0.80\textwidth-12\tabcolsep-6\arrayrulewidth)/6\relax}@{}}
\hline
\multirow{2}{=}[-6pt]{\textbf{Physical knowledge type}} &
\multicolumn{6}{c@{}}{\textbf{Physical knowledge integration methods}} \\
\cline{2-7}
& \makecell[c]{\textbf{Data}\\\textbf{Embedding}}
& \makecell[c]{\textbf{Loss}\\\textbf{Regularization}}
& \makecell[c]{\textbf{Architecture}\\\textbf{Design}}
& \makecell[c]{\textbf{Inference}\\\textbf{Refinement}}
& \makecell[c]{\textbf{Optimization}\\\textbf{Guidance}}
& \makecell[c]{\textbf{Multi-Level}\\\textbf{Physics}\\\textbf{Integration}} \\
\hline
\textbf{Fundamental Electromagnetic Laws} &
\pkicite{jia2025physics,wang2025radiodiff,wang2025multi,hehn2025differentiable,
javid2025physics,eertmans2026transform} &
\pkicite{jiang2024physics,jia2025physics,jiang2026pihg,du2025physics,li2026phy2,
murgai2025physics,javid2025physics} &
\pkicite{shan2023physics,bu2026stochastic,zhu2025electromagnetic} &
 &
 &
\pkicite{jia2025physics,javid2025physics} \\
\hline
\textbf{Radio Propagation Mechanisms} &
\pkicite{zhang2026rf,zheng2023cell,ferreira2016improvement,suto2021image,
zappone2019model,yu2023distributed,thrane2020model,jiang2025unirm,
ratnam2020fadenet,calist2025ray,feng2025physics,wang2026iradiodiff,
thrane2020deep,petrosyan2025u,li2025deeprt,lu2025sip2net,yi2026stfd,
takagi2026channel,saqib2026physics,cho2023scalable,sang2024dual,
murgai2025physics} &
\pkicite{limmer2023physics,yang2025physics,zhang2023rme,
liu2025pinn,wang2025dulrtc,yi2026stfd,takagi2026channel,hameed2026deep,
kumar2025attenuation,deng2026off} &
\pkicite{chen2024diffraction,wang2025physics,xiao2023data,yu2023distributed,
thrane2020model,chen2026radiodun,feng2025physics,thrane2020deep,
chen2025learning,qiu2026physnet,sun2026channel,takagi2026channel,
wen2026bridging,qi2026physics,saqib2026physics,xiao2022mobile,xiao2025ode,
cao2026photon,xiao2022c,wang2025physicsleo,an2025radiotwin,lu2024newrf,
cho2023scalable,Shen_2026_CVPR,sang2024dual,hameed2026deep,
peng2026electromagnetic,kong2026poster,tekbiyik2026pikan,
bian2025generalizable,orekondy2023winert,chen2025radio,yang2026generalizable,
song2025terahertz,bu2026stochastic,yang2025deepTVT,deng2026off,umer2026neural} &
\pkicite{xiao2023data,shrestha2022deep,yang2026radiotrace,guo2026rmprior,
cao2026photon} &
\pkicite{chen2026physically} &
\pkicite{xiao2023data,yu2023distributed,thrane2020model,
feng2025physics,thrane2020deep,yi2026stfd,takagi2026channel,saqib2026physics,
cao2026photon,cho2023scalable,sang2024dual,hameed2026deep,deng2026off} \\
\hline
\textbf{Geometric and Environmental Knowledge} &
\pkicite{zhang2026rf,thrane2020deep,RMDirectionalBerlin,hehn2023transformer,
ahmadi2025unet,seretis2022toward,park2025learning,arun2026citympc,
eertmans2026transform,lee2025generating} &
\pkicite{wen2026bridging,seretis2022toward} &
\pkicite{li2024radiogat,jiang2026pihg,zhang2026rf,liu2025pinn,chen2025learning,
yang2026fm,wen2026bridging,qi2026physics,xiao2022c,an2025radiotwin,
Shen_2026_CVPR,peng2026electromagnetic,chen2025radio,yang2026generalizable,
hehn2025differentiable,arun2026citympc} &
\pkicite{yang2026radiotrace,eertmans2026transform} &
\pkicite{chen2026physically} &
\pkicite{zhang2026rf,wen2026bridging,seretis2022toward,eertmans2026transform,
arun2026citympc} \\
\hline
\textbf{Structural and Statistical Knowledge} &
\pkicite{lin2024physics,he2025sensing,liu2025wifo,
abouamer2025prediction,lee2025generating,wan2026physics} &
\pkicite{shahid2025reveal,chen2026radiodun,yi2026stfd,stephan2025channel,
wu2025generalizable,wagle2026unlocking,fan2026physical,yang2025deep6G,
yuan2026pp,wang2026rethinking} &
\pkicite{pmlr-v267-bock25a,lin2024physics,wang2025dulrtc,he2025sensing,
wagle2026unlocking,fan2026physical,chakraborty2021domain,yang2025deep6G,
zheng2025channel,yuan2026pp,truong2026pilot,zhang2026duet,
duan2026physics,yang2025deepJSAC,zheng2025wideband,yang2025deepTVT,wu2026side,
zhang2026doa,deng2026off,wang2026rethinking} &
\pkicite{zhou2025generative,yang2026generative,sun2026channel,
yuan2020machine,stephan2025channel} &
 &
\pkicite{lin2024physics,he2025sensing,stephan2025channel,
wagle2026unlocking,fan2026physical,yang2025deep6G,yuan2026pp,
wang2026rethinking} \\
\hline
\end{tabular}
\par\vspace{2pt}
\noindent\parbox{\textwidth}{\scriptsize
\textit{Note:} Multi-level entries combine two or more integration methods
for the corresponding knowledge type.}
\vspace{-2mm}
\endgroup

%% file: datasets.tex
\section{Radio Propagation Datasets}
\label{sec:data}

Public datasets from measurements, ray-tracing simulations, and multimodal
sensing support radio propagation model training and evaluation.
Alongside channel observations, scene geometry, material properties,
and transceiver configurations provide physical information for
physics-informed learning.
Table~\ref{tab:em_datasets} summarizes four categories:
\textit{large-scale} datasets describing power or path loss distributions,
\textit{small-scale} datasets containing multipath parameters and CSI,
\textit{mixture} datasets combining coverage maps with angular or delay
profiles, and \textit{cross-modal} datasets pairing channel observations
with visual, LiDAR, or radar measurements.
We review indoor and outdoor datasets, highlighting spatial dimensionality,
frequency coverage, physical information, and modeling applications.

\begin{table*}[tb]
\centering
\vspace{-3mm}
\caption{Representative datasets for radio propagation modeling.}
\vspace{-3mm}
\label{tab:em_datasets}
\footnotesize
\input{tables/datasets.tex}
\vspace{-4mm}
\end{table*}

\subsection{Large-scale Datasets}
Large-scale datasets describe macroscopic signal attenuation across space,
providing path loss, RSS, RSSI, RSRP, or directional beam gain.
They support radio map construction, coverage optimization, and
sparse-measurement imputation.
We organize these datasets into outdoor and indoor categories.

\subsubsection{Outdoor Large-scale Datasets}
Outdoor large-scale datasets capture radio propagation across diverse outdoor environments and wide
geographic areas, evolving from static 2D planar grids to dynamic and volumetric 3D representations.

\paragraph{2D Outdoor Datasets}
\textbf{RadioMapSeer} \cite{RadioMapSeer} serves as the foundational benchmark for 2D urban
path loss prediction, providing 701 city maps with 80 transmitter
locations per map at a 1~m spatial resolution.
\textbf{PMNet} \cite{PMNet} supports cross-city path loss prediction
using 2.5~GHz radio maps generated via Wireless InSite across urban
layouts with varying building densities, including the USC campus
and downtown Boston.
\textbf{BART-Lab} \cite{Bart-lab} provides RSSI maps by simulating five
discrete carrier frequencies over identical urban
geometries via Feko and WinProp, providing paired building layouts, supporting cross-frequency
radio map reconstruction.
Extending static urban maps to dynamic environments, \textbf{RadioMapMotion} \cite{RadioMapMotion}
combines building layouts
and moving vehicle distributions with time-varying 3.5~GHz path loss
maps for spatio-temporal radio environment forecasting.
For cellular network coverage analysis, \textbf{DeepREM} \cite{DeepREM} provides 2D urban RSRP and
base-station coverage maps paired with building layouts and terrain information, serving as a
benchmark for sparse measurement interpolation.
In addition, \textbf{BeamCKM} \cite{BeamCKM} bridges large-scale coverage mapping and multi-antenna
beamforming at 3~GHz by releasing codebook-conditioned beam gain maps alongside urban building
layouts and transmitter locations.
Beyond purely RF-geometric inputs, \textbf{RMDirectionalBerlin} \cite{RMDirectionalBerlin}
incorporates cross-modal environmental cues at 3.7~GHz by pairing directional transmitter patterns
and 2D ground-level path loss maps with normalized digital surface models and RGBIR aerial imagery.

\paragraph{3D Outdoor Datasets}
3D outdoor datasets capture signal variations across multiple elevation
layers for low-altitude UAV and multi-story urban communications.
\textbf{SpectrumNet}~\cite{SpectrumNet} provides multiband 3D RSSI maps
simulated at five carrier frequencies, incorporating 3D building layouts
and terrain elevations across urban and suburban environments.
\textbf{Radio3DMix}~\cite{Radio3DMix} combines parametric propagation
modeling with UAV measurement calibration to generate 2.4~GHz RSSI maps
across 20 height layers, paired with building height maps and
transmitter coordinates.
Among mixture datasets, \textbf{UrbanRadio3D}~\cite{UrbanRadio3D}
provides 5.9~GHz path loss maps across 20 elevation layers alongside
3D building layouts and transmitter locations, whereas
\textbf{3DCKM}~\cite{3DCKM} offers multiband 3D path loss maps for
low-altitude corridors, incorporating terrain elevations and building
material properties.

\subsubsection{Indoor Large-scale Datasets}
Indoor propagation is governed by dense wall partitions, furniture layouts, multi-wall transmission
losses, and complex corridor diffraction, requiring fine-grained spatial resolution and material
awareness.

\paragraph{2D Indoor Datasets}
\textbf{IndoorRadioMap}~\cite{IndoorRadioMap} provides 2D path loss
maps for 25 multi-room floor plans at 0.25~m spatial resolution
across four sub-6~GHz frequency bands.
It incorporates directional antenna patterns and encodes wall
permittivity and attenuation to support physics-informed modeling
of transmission and reflection.

\paragraph{3D Indoor Datasets}
\textbf{3DiRM3200} \cite{3DiRM3200} extends indoor path loss benchmarking to 3D at
5.9~GHz, comprising 3,200 volumetric radio maps paired with 3D building floor plans, interior
furniture layouts, and transmitter locations.
These maps capture vertical signal variations induced by room
geometry and indoor obstacles, supporting the evaluation of
height-aware propagation models.

\subsection{Small-scale Datasets}

Small-scale datasets capture multipath propagation and channel variations
across space, time, and frequency.
They provide complex CSI, CIRs, APS, and path-level attributes such as
delay, AoA, and AoD~\cite{WAIR-D, Map2APS, DeepMIMO}.
These descriptors support training and evaluation of physics-informed
models for channel estimation, mobility-aware prediction, and
differentiable ray-tracing synthesis.
We review representative small-scale, mixture, and cross-modal datasets
across outdoor and indoor environments, covering 2D grids and 3D volumes.

\subsubsection{Outdoor Small-scale Datasets}
Outdoor small-scale datasets capture complex urban multipath interactions, vehicular dynamics, and
multi-modal environmental context across diverse frequency bands.

\paragraph{2D Outdoor Datasets}
\textbf{WAIR-D}~\cite{WAIR-D} provides ray-traced multipath parameters,
including path gains, delays, and AoA/AoD pairs, across 10,000 urban
layouts and five carrier frequencies, with receivers at a fixed
height of 1.5~m, enabling configurable
frequency-domain channel generation.
\textbf{UrbanMIMOMap} \cite{UrbanMIMOMap} addresses dynamic vehicular urban propagation at 3.5~GHz
by pairing static building layouts and dynamic vehicle distributions with MIMO CSI matrices and
precoding-aware benchmarks.
\textbf{Map2APS} \cite{Map2APS} focuses on geometry-conditioned spatial-angular modeling across 51
urban environments, releasing 2D building layouts, transmitter and receiver coordinates, and azimuth
power spectra to support direct angular profile prediction from environmental geometry.
In the mixture category, \textbf{CKMImageNet} \cite{CKMImageNet} releases 28~GHz outdoor ray-traced
raster maps that combine planar channel gain with dominant AoA, AoD, and delay parameters.
Furthermore, several cross-modal outdoor benchmarks collect small-scale channel data along 2D
ground-level trajectories while providing 3D sensory observations of the surrounding scene.
Specifically, \textbf{ViWi} \cite{ViWi} pairs 60~GHz wireless channel responses and user locations
with co-located RGB images and depth maps along urban street grids, whereas \textbf{M$^3$SC}
\cite{M3SC} integrates 5.9 and 28~GHz CIRs with RGB imagery, depth maps, LiDAR point clouds, and
automotive radar data for mixed multi-modal sensing and communication studies.

\begin{figure*}[tb]
  \centering
  \vspace{-2mm}
  \includegraphics[width=0.88\linewidth]{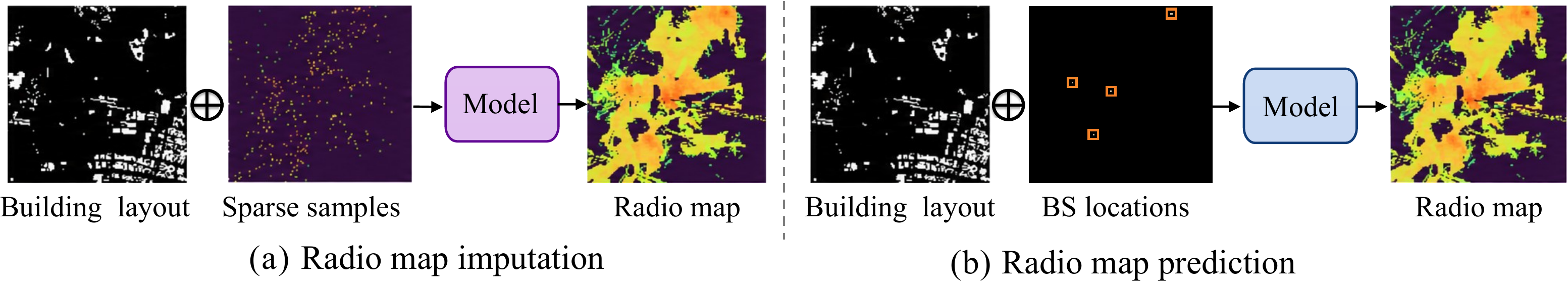}
  \vspace{-2mm}
  \caption{Difference between radio map prediction and imputation tasks.}
  \label{fig:radio map}
  \vspace{-2mm}
\end{figure*}

\paragraph{3D Outdoor Datasets}
Dedicated 3D outdoor small-scale datasets remain scarce due to the
computational and storage costs of volumetric multipath ray tracing.
Mixture datasets partially address this gap by pairing 3D path loss
maps with fine-grained multipath parameters.
\textbf{UrbanRadio3D} \cite{UrbanRadio3D} releases voxel-level propagation delay and
arrival direction distributions at 5.9~GHz, enabling 3D spatial-temporal channel characterization.
Similarly, \textbf{3DCKM} \cite{3DCKM} provides multiband multipath
delays and angular parameters across
low-altitude 3D spaces, supporting physics-informed directional and
delay-domain modeling.
In addition, \textbf{SynthSoM} \cite{SynthSoM} provides a synthetic 3D cross-modal benchmark across
sub-6~GHz and millimeter-wave bands that aligns 3D MIMO CSI and path loss with RGB images, depth
maps, LiDAR point clouds, and radar point clouds.
Across both outdoor and indoor settings, \textbf{DeepMIMO} \cite{DeepMIMO} serves as a widely
adopted parametric generation framework that synthesizes customizable MIMO-OFDM CSI and multipath
parameters from ray-traced 3D scene geometries at 3.5, 28, and 60~GHz, while \textbf{DeepSense~6G}
\cite{DeepSense6G} offers real-world outdoor and indoor multi-modal measurements pairing sub-6~GHz
and millimeter-wave beam power with visual, LiDAR, radar, and GPS data.

\subsubsection{Indoor Small-scale Datasets}
Indoor small-scale propagation is characterized by dense multi-wall reflections, rich scattering,
and strong sensitivity to transceiver orientation and local object geometry.

\paragraph{2D Indoor Datasets}
Dedicated 2D indoor small-scale datasets with standardized planar grid sampling are notably limited
in existing public releases.
This scarcity arises primarily because indoor propagation is governed by floor-to-ceiling
reflections, furniture heights, and arbitrary 3D transceiver poses, making purely 2D planar
approximations insufficient for capturing indoor multipath phase and angular structure.
Consequently, existing indoor small-scale benchmarks predominantly adopt 3D spatial sampling or
uncalibrated track-based measurements rather than fixed 2D grids.

\paragraph{3D Indoor Datasets}
\textbf{NeRF$^2$} \cite{Nerf2} provides a 3D indoor measurement benchmark
for continuous electromagnetic field modeling, pairing 915~MHz RFID
spatial spectra with 3D environmental point clouds and tag locations.
These measurements support spatial spectrum synthesis with neural
radiance fields and Gaussian splatting.
For multi-user MIMO channel acquisition, \textbf{Argos} \cite{Argos} offers real-world measured
static and mobile MU-MIMO CSI across UHF, 2.4~GHz, and 5~GHz bands in both indoor and outdoor
testbeds, accompanied by deployment layouts without a fixed uniform spatial grid.
In addition, indoor ray-traced scenarios within \textbf{DeepMIMO} \cite{DeepMIMO} and indoor drone
or room subsets within \textbf{DeepSense~6G} \cite{DeepSense6G} further supplement 3D indoor
small-scale channel and cross-modal benchmarking.

\subsection{Discussion}

The datasets in Table~\ref{tab:em_datasets} favor large-scale power maps
over small-scale CSI, outdoor over indoor environments, and 2D grids
over 3D volumes.
Dense measurements are constrained by equipment costs, fieldwork,
spectrum regulations, and privacy or security concerns.
Most datasets rely on ray tracing, while Argos~\cite{Argos},
NeRF$^2$~\cite{Nerf2}, and DeepSense~6G~\cite{DeepSense6G}
provide measured data, and Radio3DMix~\cite{Radio3DMix} incorporates
measurement calibration.

Large-scale datasets capture shadowing and distance-dependent attenuation
for radio map construction, sparse-measurement imputation, and coverage
optimization.
Small-scale and mixture datasets support limited-pilot channel
estimation~\cite{chen2025channel,javid2025physics,chen2024channel},
mobility-aware channel prediction~\cite{sang2024dual,jiang2022accurate},
APS inference~\cite{zhang2023physics,wang2025gnn,xue2026point},
and differentiable ray-tracing synthesis~\cite{hehn2025differentiable,chen2026physically}.
Cross-modal datasets add aligned visual, LiDAR, and radar observations
for environment-aware modeling.
Channel observations and associated geometry, material properties,
and transceiver configurations provide physical priors and support
propagation-consistent learning.
Reducing the sim-to-real gap associated with idealized material models
and expanding 3D indoor and small-scale measurement datasets remain
priorities for generalizable physics-informed radio propagation modeling.

%% file: tables/datasets.tex
\begingroup
\setlength{\tabcolsep}{1.5pt}
\renewcommand{\arraystretch}{1.20}
\renewcommand{\multirowsetup}{\centering}
\begin{tabular}{@{}
    >{\centering\arraybackslash}m{0.090\textwidth}
    >{\centering\arraybackslash}m{0.070\textwidth}
    >{\centering\arraybackslash}m{0.040\textwidth}
    >{\raggedright\arraybackslash}m{0.145\textwidth}
    >{\centering\arraybackslash}m{0.040\textwidth}
    >{\raggedright\arraybackslash}m{0.105\textwidth}
    >{\raggedright\arraybackslash}m{\dimexpr0.510\textwidth-12\tabcolsep\relax}@{}}
\toprule[0.9pt]
\textbf{Category} & \textbf{Scen.} & \textbf{Dim.} & \textbf{Dataset} & \textbf{Src.} & \textbf{Freq. (GHz)} & \textbf{Information} \\
\midrule[0.6pt]

\multirow{10}{=}[-20.60pt]{\textbf{Large-scale}} & \multirow{8}{=}[-10.93pt]{Outdoor} & \multirow{6}{=}[-3.90pt]{\centering 2D} & \mbox{RadioMapSeer~\cite{RadioMapSeer}} & Sim. & 5.9 &
Building layouts, Tx locations, path loss \\

 &  &  & \mbox{PMNet~\cite{PMNet}} & Sim. & 2.5 &
Building layouts, Tx/Rx locations, path loss \\

 &  &  & \mbox{BART-Lab~\cite{Bart-lab}} & Sim. & 1.75, 2.75, 3.75, 4.75, 5.75 &
Building layouts, Tx locations, RSSI \\

 &  &  & \mbox{RadioMapMotion~\cite{RadioMapMotion}} & Sim. & 3.5 &
Building layouts, vehicle layouts, Tx locations, time-varying path loss \\

 &  &  & \mbox{DeepREM~\cite{DeepREM}} & Sim. & -- &
Building layouts, terrain, RSRP, BS coverage \\

 &  &  & \mbox{BeamCKM~\cite{BeamCKM}} & Sim. & 3 &
Building layouts, Tx locations, beam gain \\

\cmidrule[0.25pt](l){3-7}

 &  & \multirow{2}{=}[0.48pt]{\centering 3D} & \mbox{SpectrumNet~\cite{SpectrumNet}} & Sim. & 0.15, 1.5, 1.7, 3.5, 22 &
Building layouts, RSSI, terrain \\

 &  &  & \mbox{Radio3DMix~\cite{Radio3DMix}} & Sim. & 2.4 &
Building heights, Tx locations, RSSI \\

\cmidrule[0.4pt](l){2-7}

 & \multirow{2}{=}[-2.02pt]{Indoor} & 2D & \mbox{IndoorRadioMap~\cite{IndoorRadioMap}} & Sim. & 0.868, 1.8, 2.4, 3.5 &
Building layouts, materials, Tx patterns, path loss \\

\cmidrule[0.25pt](l){3-7}

 &  & 3D & \mbox{3DiRM3200~\cite{3DiRM3200}} & Sim. & 5.9 &
Building layouts, furniture layouts, Tx locations, path loss \\

\midrule[0.6pt]
\multirow{6}{=}[-2.12pt]{\textbf{Small-scale}} & \multirow{5}{=}[0.57pt]{Outdoor} & \multirow{4}{=}[1.41pt]{\centering 2D} & \mbox{WAIR-D~\cite{WAIR-D}} & Sim. & 2.6, 6, 28, 60, 100 &
Building layouts, Tx/Rx locations, channel responses, delay, AoA/AoD \\

 &  &  & \mbox{UrbanMIMOMap~\cite{UrbanMIMOMap}} & Sim. & 3.5 &
Building layouts, vehicle layouts, Tx/Rx locations, MIMO CSI \\

 &  &  & \mbox{Map2APS~\cite{Map2APS}} & Sim. & -- &
Building layouts, Tx/Rx locations, azimuth power spectra \\

 &  &  & \mbox{DeepMIMO~\cite{DeepMIMO}} & Sim. & 3.5, 28, 60 &
Scene geometry, Tx/Rx locations, CSI, multipath parameters \\

 &  & -- & \mbox{Argos~\cite{Argos}} & Meas. & UHF, 2.4, 5 &
Deployment layouts, static/mobile MU-MIMO CSI \\

\cmidrule[0.4pt](l){2-7}

 & Indoor & 3D & \mbox{NeRF$^2$~\cite{Nerf2}} & Meas. & 0.915 &
Point clouds, tag locations, RF spatial spectra \\

\midrule[0.6pt]
\multirow{3}{=}[-6.55pt]{\textbf{Mixture}} & \multirow{3}{=}[-6.47pt]{Outdoor} & 2D & \mbox{CKMImageNet~\cite{CKMImageNet}} & Sim. & 28 &
Environment maps, Tx/Rx locations, channel gain, AoA/AoD, delay \\

\cmidrule[0.25pt](l){3-7}

 &  & \multirow{2}{=}[-4.07pt]{\centering 3D} & \mbox{UrbanRadio3D~\cite{UrbanRadio3D}} & Sim. & 5.9 &
Building layouts, Tx locations, path loss, delay, arrival direction \\

 &  &  & \mbox{3DCKM~\cite{3DCKM}} & Sim. & 0.9, 2.6, 3.5, 5, 41 &
Building layouts, terrain, materials, path loss, delay, AoA/AoD, ZoA/ZoD \\

\midrule[0.6pt]
\multirow{5}{=}[-3.12pt]{\textbf{Cross-modal}} & \multirow{5}{=}[-3.05pt]{Outdoor} & \multirow{4}{=}[-0.40pt]{\centering 2D} & \mbox{RMDirectionalBerlin}\newline\cite{RMDirectionalBerlin} & Sim. & 3.7 &
Building/vegetation heights, Tx patterns, path loss, RGBIR aerial images \\

 &  &  & \mbox{M$^3$SC~\cite{M3SC}} & Sim. & 5.9, 28 &
CIR, RGB images, depth maps, LiDAR point clouds, radar point clouds \\

 &  &  & \mbox{ViWi~\cite{ViWi}} & Sim. & 60 &
User locations, channel responses, RGB images, depth maps \\

 &  &  & \mbox{DeepSense~6G~\cite{DeepSense6G}} & Meas. & Sub-6, mmWave &
Beam power, RGB images, LiDAR point clouds, radar data, GPS \\

\cmidrule[0.25pt](l){3-7}

 &  & 3D & \mbox{SynthSoM~\cite{SynthSoM}} & Sim. & Sub-6, mmWave &
Path loss, CSI, RGB images, depth maps, LiDAR/radar point clouds \\

\bottomrule[0.9pt]
\end{tabular}
\par\vspace{3pt}
\begin{minipage}{\textwidth}
\footnotesize
\textit{Notes:} Scen.: scenario; Dim.: spatial sampling dimension; Src.: Source; Freq.: carrier frequency.
\end{minipage}
\endgroup

%% file: largeScale.tex
\input{tables/radiomapImputReview}

\section{Physics-Informed Large-Scale Modeling}
\label{sec:application}
\label{sec:large_scale}
In the following two sections, we review recent advances in physics-informed radio
propagation modeling across large-scale tasks, including radio map
imputation and prediction, and small-scale tasks, including channel
synthesis, estimation, and prediction.
Rather than surveying generic neural backbones, we focus on how physical
knowledge is embedded into propagation tasks and what
roles it plays in enhancing estimation accuracy, sample efficiency, and
cross-scenario generalization.
By examining representative studies across outdoor, indoor, 2D, 3D, and
dynamic channel scenarios, we highlight how physical knowledge is tailored
to address distinct propagation characteristics and task-specific modeling
bottlenecks.

Large-scale propagation modeling predicts or reconstructs spatial
maps of RSS, path loss, and coverage indicators over a geographic region
\cite{zeng2024ckmtutorial, hu20233d, vasudevan2024propagation}.
These maps capture attenuation, shadowing, and blockage associated with
environmental geometry and transceiver configurations, supporting network
planning, interference management, and digital twin construction
\cite{ RadioMapSeer }.
Two main tasks differ in their input requirements.
Radio map imputation reconstructs complete maps from sparse measurements
and environmental context
\cite{polyzos2024bayesian, fang2026radioformer, AE, liu2025paying,
wang2025radiodiffflux}.
Radio map prediction uses environmental layouts and transmitter
configurations without radio measurements at inference
\cite{RadioDiff, jia2025radiomamba, jiang2026pihg, RMDirectionalBerlin}.
Fig.~\ref{fig:radio map} illustrates their inputs and modeling objectives.

\subsection{Radio Map Imputation}
Radio map imputation reconstructs a complete radio map over a region
from sparse measurements collected at known
locations~\cite{zhang2023rme,Bart-lab,huang2026diffrm}.
Given a building layout $\mathbf{B}$ and sparse radio observations
$\mathbf{R}_{\Omega}$, a physics-informed model estimates the complete
radio map $\widehat{\mathbf{R}}$ as
\begin{equation}
\label{eq:rm_imputation}
\widehat{\mathbf{R}} = f_{\theta}(\mathbf{B}, \mathbf{R}_{\Omega}; K),
\end{equation}
where $\mathbf{R}_{\Omega}$ includes the observations and their locations,
and $K$ denotes the physical knowledge embedded in the model.
We review these methods in outdoor and indoor scenarios.

\subsubsection{Outdoor}
\begin{figure}[tb]
  \centering
  \vspace{-3mm}
  \includegraphics[width=0.9\linewidth]{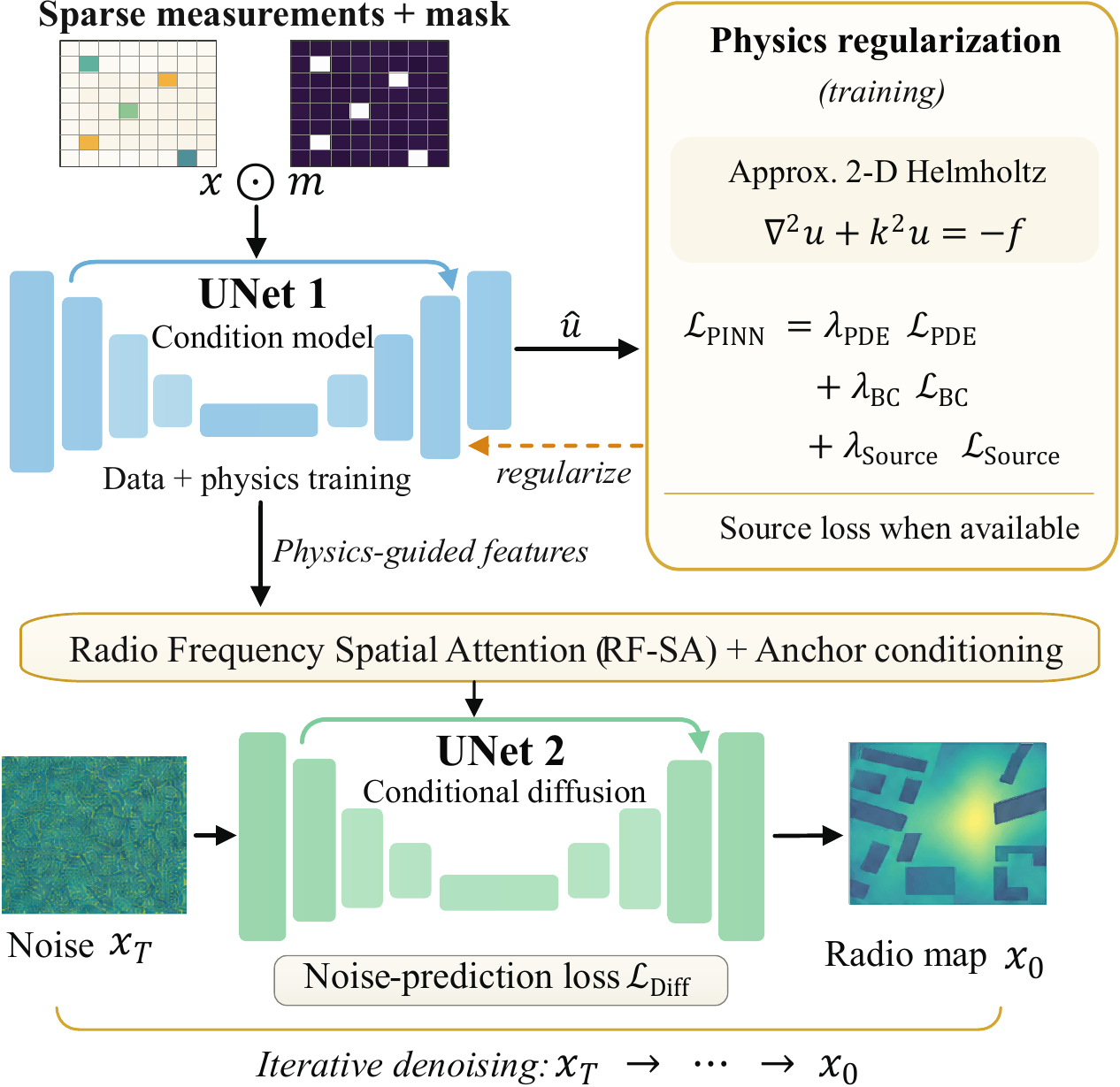}
 \vspace{-3mm}
\caption{Integrating the Helmholtz equation for radio map
reconstruction~\cite{jia2025physics}.}
  \label{fig:PhyRMDM}
  \vspace{-4mm}
\end{figure}

In outdoor 2D imputation, wave equations and macroscopic propagation laws
constrain reconstruction from sparse measurements.
Jia et al.~\cite{jia2025physics} introduce PhyRMDM, which uses an
approximate 2D Helmholtz equation for loss regularization.
As shown in Fig.~\ref{fig:PhyRMDM}, its conditioning UNet combines data
supervision with PDE residual, boundary, and optional source losses.
These features guide denoising in a second UNet through radio
frequency--spatial attention (RF-SA) and anchor conditioning.
Zou et al.~\cite{zou2026pimv} construct LoS and physical proximity graphs
with graph-domain Helmholtz constraints for reconstruction from noisy
sparse samples.
LDPL and empirical propagation features supply shadowing-correction
inputs~\cite{suto2021image, ferreira2016improvement} and gradient-alignment
references under federated sampling~\cite{yang2025physics}.
RadioDUN~\cite{chen2026radiodun} unfolds LDPL and shadowing factorization
into the architecture.

Blockage geometry is encoded through radio depth, which measures cumulative
building obstruction along direct propagation paths.
RadioGAT~\cite{li2024radiogat} uses this metric to construct propagation-aware
graph edges for cross-frequency reconstruction on BART-Lab.
Related frameworks use ray-obstruction maps as inputs and to guide
patch-filling order during inference~\cite{zhang2024physicsradiomap, Bart-lab}.
Yang et al.~\cite{yang2026fm} embed translation and rotation invariance
into equivariant message passing, improving reconstruction across
observation rates.

Outdoor 3D imputation additionally accounts for receiver altitude, building
heights, rooftop diffraction, and vertical antenna
patterns~\cite{ zhang2024novel, wang2026radcloudsplat}.
Sparse UAV measurements make physical priors important for vertical
extrapolation. UniRM~\cite{jiang2025unirm} embeds FSPL, receiver altitude,
and building height profiles as data-level features for multiband
reconstruction and cross-environment transfer.
Chen et al.~\cite{chen2025high} combine ray-traced RSRP and 3D coordinates
as Gaussian process inputs, learning measured-to-simulated residuals to
reconstruct 3D maps from only 2\% of UAV measurements.
Zhao et al.~\cite{zhao20253d} condition a diffusion model on altitude-specific
LoS maps and sparse RSS observations for multi-height reconstruction.

Overall, 3D outdoor imputation is more demanding than its 2D counterpart
because of height-dependent propagation and sparse volumetric measurements.
At a fixed receiver height, 2D methods use horizontal building layouts,
planar wave equations, and radio-depth features to constrain interpolation.
In 3D, rooftop diffraction and altitude-varying LoS blockage increase
modeling complexity and the computational cost of volumetric PDE constraints.
The reviewed 3D methods address these demands through data-level geometric
and attenuation priors, including building height profiles, altitude-specific
LoS maps, FSPL, and ray-tracing outputs.

\subsubsection{Indoor}
Compared with outdoor settings, indoor radio map imputation involves dense
partitions, heterogeneous wall and furniture materials, multi-bounce
multipath, and rapid attenuation across rooms.
Indoor floor plans also provide material and
boundary metadata, such as wall transmittance and reflection properties,
that support physics-informed representations.
Current physics-informed indoor imputation studies predominantly target 2D
floor-plan scenarios using data-level physical feature embedding.
On the IndoorRadioMap dataset, Petrosyan et al.~\cite{petrosyan2025u}
concatenate analytical FSPL maps and cumulative transmittance-loss maps with
sparse path-loss observations, achieving accurate indoor reconstruction even
at ultra-low sampling rates of 0.02\% and 0.5\%.
Extending this physical input design, Xing et al.~\cite{xing2025u} jointly
feed FSPL, wall obstruction counts, and accumulated transmittance maps
alongside sparse samples, substantially enhancing sparse reconstruction
across unseen indoor layouts.
Similarly, Lu and Taparugssanagorn~\cite{lu2026model} combine FSPL, wall penetration loss,
and LoS visibility maps with sparse RSSI observations and
sampling masks, demonstrating consistent reconstruction gains across both
simulated and measured indoor environments.
Extending observation-conditioned reconstruction to tunnels,
Wu et al.~\cite{wu2025generalizable} extrapolate RSS distributions
from an initial tunnel segment and regularize RSS differences
between adjacent cross-sections.
Table~\ref{tab:radiomap_imput_review} summarizes representative
physics-informed radio map imputation methods.

\input{tables/radiomapPreReview}

\subsection{Radio Map Prediction}
Radio map prediction estimates the spatial signal distribution from
environmental and transmitter information without radio measurements in
the target scene~\cite{huang2026diffrm}.
Coverage evaluation across candidate base station configurations supports
digital-twin-assisted network optimization~\cite{liu2024coverage,liu2024digital}.
Given a building layout $\mathbf{B}$ and transmitter parameters
$\mathbf{T}$, a physics-informed model estimates the radio map as
\begin{equation}
\label{eq:rm_prediction}
\widehat{\mathbf{R}} = g_{\theta}(\mathbf{B}, \mathbf{T}; K),
\end{equation}
where $\mathbf{T}$ includes the transmitter location, power, frequency, and
antenna configuration, and $K$ denotes the embedded physical knowledge.
We review these methods in outdoor and indoor scenarios.

\subsubsection{Outdoor}
\begin{figure}[tb]
  \centering
  \vspace{-2mm}
  \includegraphics[width=0.9\linewidth]{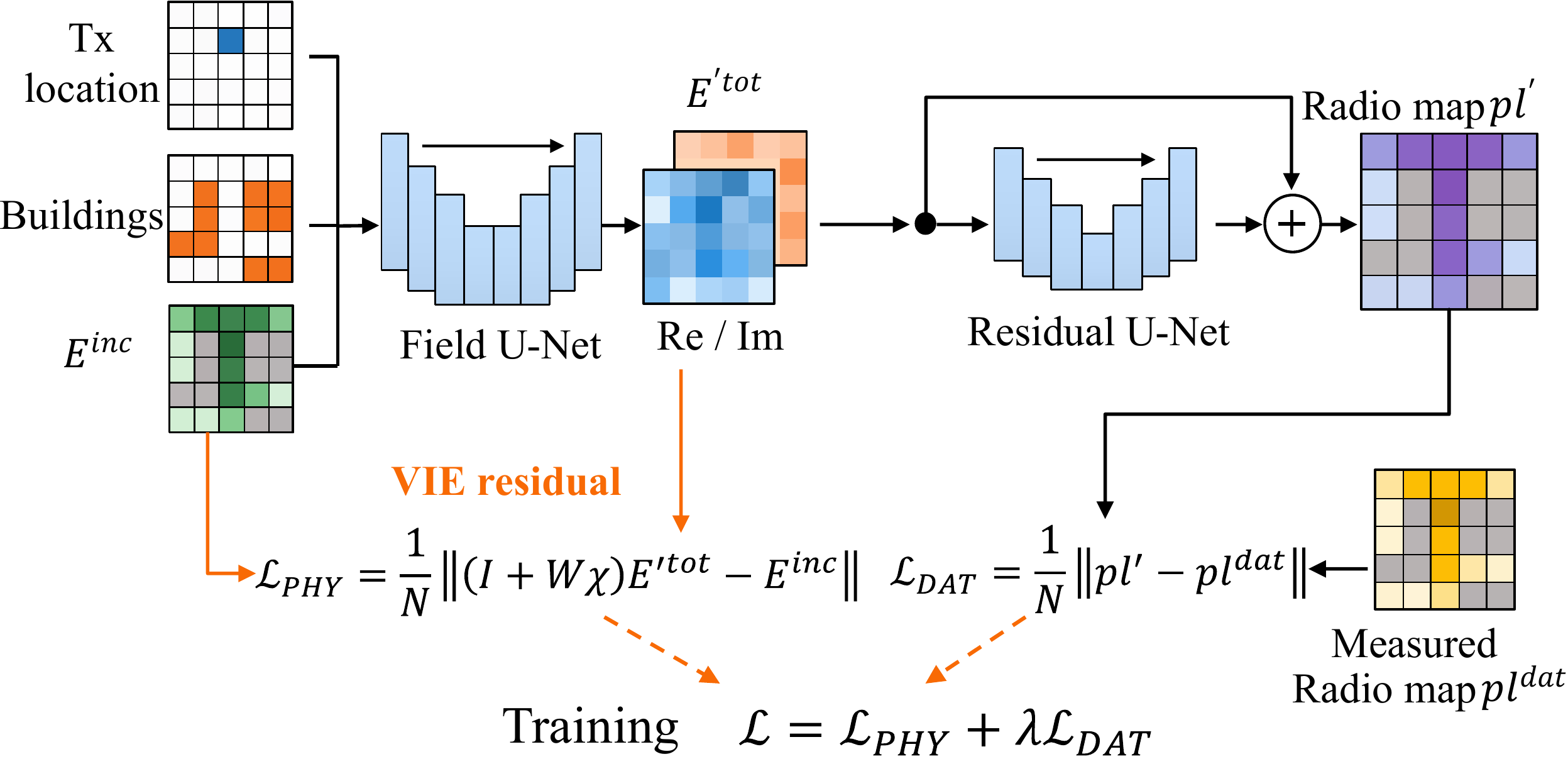}
  \vspace{-2mm}
  \caption{Physics-informed radio map prediction using a VIE residual loss~\cite{jiang2024physics}.}
  \label{fig:PEFNet}
  \vspace{-4mm}
\end{figure}

In outdoor 2D prediction, studies incorporate electromagnetic equations,
propagation mechanisms, and empirical attenuation models into inputs,
training losses, and network structures.
Jiang et al.~\cite{jiang2024physics} embed electromagnetic knowledge through a
VIE residual loss. As illustrated in Fig.~\ref{fig:PEFNet}, this loss constrains the predicted
complex electric field, while measured data supervise residual refinement
of the converted path-loss map.
The joint objective reduces prediction error over purely data-driven
baselines on RadioMapSeer and RSRPSet.
PIHG~\cite{jiang2026pihg} combines loss regularization and architecture
design in two stages: VIE residuals guide coarse radio map learning,
while a heterogeneous propagation environment graph refines predictions.
The graph reflects environmental roles and propagation similarities,
supporting refinement on SpectrumNet, RadioMapSeer, and UrbanRadio3D.
Peng et al.~\cite{peng2026electromagnetic} use Fresnel/UTD-guided
graph attention to predict path loss from environmental and
transceiver information, with delay spread as an additional
statistical output.
For physical wave decomposition, Li et al.~\cite{li2026physical}
use separate branches for LoS regression and NLoS conditional flow matching,
while Wang et al.~\cite{wang2026radiodiff} use a directional-consistency loss
between dominant main-path and multipath components on RadioMapSeer.
Empirical and statistical propagation models also provide baselines for
generalization to unseen environments.
Feng et al.~\cite{feng2025physics} integrate 3GPP propagation estimates
as physical prompts and additive output baselines for low-rank adapted
language models.
Zheng et al.~\cite{zheng2023cell} formulate residual learning targets
by subtracting SPM estimates from measured RSRP, while Shahid et
al.~\cite{shahid2025reveal} include LDPL and shadowing curvature residuals
in the training loss.

In outdoor 3D prediction, physics-informed designs explicitly model
elevation-dependent wave interactions and altitude-conditioned blockage.
W.~Chen and J.~Chen~\cite{chen2024diffraction} design separate network
branches for LoS propagation, edge
diffraction, and environmental scattering, improving 3D prediction accuracy
across varying transmitter altitudes on urban benchmarks.
Complementarily, Zhao et al.~\cite{zhao20253d} condition a diffusion model
on altitude-specific LoS maps, enabling zero-observation
3D radio map prediction across varying receiver heights.
For UAV links, PIKAN~\cite{tekbiyik2026pikan} predicts path loss
from link geometry and frequency by fixing Kolmogorov-Arnold network
functions to FSPL and ground-reflection forms.

\begin{figure*}[tb]
  \centering
  \vspace{-2mm}
  \includegraphics[width=0.8\linewidth]{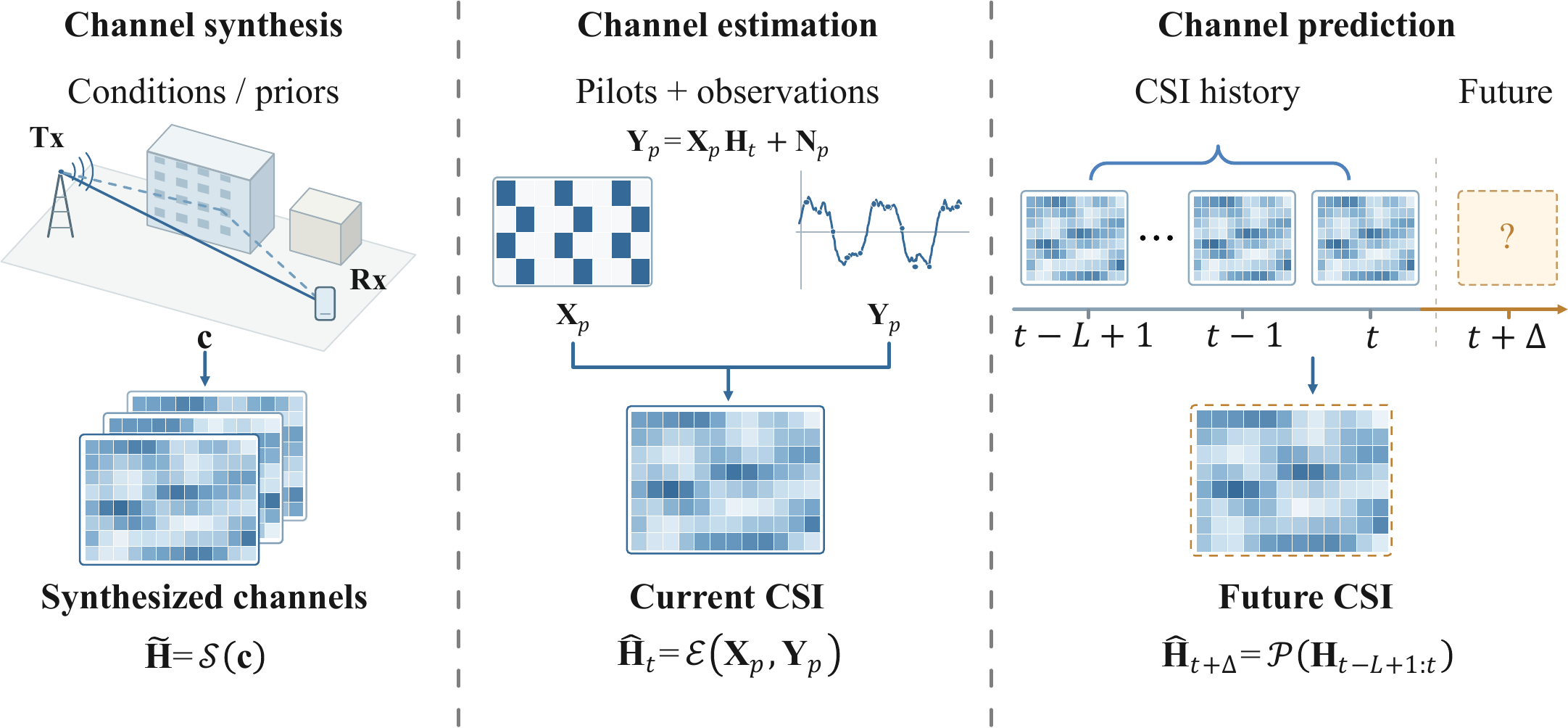}
  \vspace{-2mm}
  \caption{Illustration of channel synthesis, channel estimation, and temporal
  channel prediction.}
  \label{fig:channel}
  \vspace{-2mm}
\end{figure*}

\subsubsection{Indoor}
Indoor radio map prediction requires capturing fine-grained wall
penetration, reflection, and room-level diffraction boundaries driven by
heterogeneous building materials across both 2D floor plans and 3D volumetric
spaces.
In 2D indoor scenarios, data-level methods transform material properties and
geometric propagation boundaries into explicit input representations.
Specifically, SIP2Net \cite{lu2025sip2net} converts analytical
electromagnetic laws, including FSPL, material reflectance and transmittance
coefficients, and directional antenna patterns, into physics-informed
feature tensors concatenated with network inputs.
Similarly, iRadioDiff \cite{wang2026iradiodiff} encodes material
transmission coefficients alongside diffraction and LoS boundary maps as
physical conditions for a generative diffusion model on IndoorRadioMap,
preserving sharp local propagation boundaries across unseen antenna locations.
Limmer et al.~\cite{limmer2023physics} train a network by matching its
directional derivative to the local material attenuation per unit distance.
The difference between network outputs at the link endpoints gives the
integrated attenuation.

Extending prediction to 3D indoor environments requires resolving vertical
geometry alongside material interactions.
On the 3DiRM3200 dataset, R2Net \cite{3DiRM3200} encodes object and
transmitter heights into material-specific maps at the data level and
tailors architectural feature extraction to penetration and diffraction
mechanisms.
Furthermore, Wen et al.~\cite{wen2026bridging} bridge optical neural
rendering and wireless propagation by embedding bidirectional reflectance
distribution functions and FSPL into an explicit 3D Gaussian splatting
architecture regularized by geometric depth and normal losses.
Table~\ref{tab:radiomap_pred_review} summarizes physics-informed
radio map prediction methods.

\subsection{Discussion}
Physical knowledge helps radio map models capture attenuation, blockage,
and material interactions.
Imputation uses wave equations, spatial symmetries, and propagation-aware
graphs to constrain sparse interpolation, while prediction uses
attenuation laws, propagation decomposition, and material models to estimate
maps without target-scene radio measurements.
Priors include 2D outdoor layouts, 3D height-dependent blockage, and
indoor material penetration and reflection.
These priors inform inputs, architectures, losses, and
inference refinement, helping reduce measurement requirements and improve
physical consistency and generalization.

%% file: tables/radiomapImputReview.tex
\begingroup
\setlength{\tabcolsep}{2.5pt}
\setlength{\extrarowheight}{0pt}
\renewcommand{\arraystretch}{1.0}
\renewcommand{\multirowsetup}{\centering}
\setlength{\aboverulesep}{0.7pt}
\setlength{\belowrulesep}{0.7pt}
\newlength{\RMIwidth}
\setlength{\RMIwidth}{\dimexpr\textwidth-10\tabcolsep\relax}
\begin{table*}[tb]
\centering
\vspace{-3mm}
\caption{Summary of physics-informed radio map imputation.}
\vspace{-3mm}
\label{tab:radiomap_imput_review}
\fontsize{8}{9}\selectfont
\begin{tabular}{@{}
  >{\centering\arraybackslash}m{0.080\RMIwidth}
  >{\centering\arraybackslash}m{0.045\RMIwidth}
  >{\raggedright\arraybackslash}m{0.145\RMIwidth}
  >{\raggedright\arraybackslash}m{0.145\RMIwidth}
  >{\raggedright\arraybackslash}m{0.265\RMIwidth}
  >{\raggedright\arraybackslash}m{0.320\RMIwidth}@{}}
\toprule[0.9pt]
\textbf{Scenario} & \textbf{Ref.} & \textbf{Data} &
\textbf{Physical Knowledge} & \textbf{Learning Integration} &
\textbf{Modeling Role} \\
\midrule[0.6pt]
\multirow{7}{=}[-55pt]{Outdoor\\2D} &
\cite{jia2025physics} &
RadioMapSeer~\cite{RadioMapSeer} &
Helmholtz equations &
\textbf{Loss:} penalize Helmholtz residuals. &
Guide sparse reconstruction with approximate wave-equation consistency. \\
\cmidrule[0.25pt](l){2-6}
&
\cite{yang2025physics} &
RadioMapSeer~\cite{RadioMapSeer} &
LDPL &
\textbf{Loss:} align map-gradient patterns with an LDPL reference. &
Guide the shared model toward common spatial attenuation patterns. \\
\cmidrule[0.25pt](l){2-6}
&
\cite{zhang2024physicsradiomap} &
-- &
LDPL; LoS/NLoS &
\textbf{Data:} input radio-depth maps.\par
\textbf{Loss:} penalize propagation-model inconsistency.\par
\textbf{Inference:} guide patch-filling order using propagation rules. &
Guide map completion using attenuation trends and blockage structure. \\
\cmidrule[0.25pt](l){2-6}
&
\cite{li2024radiogat} &
BART-Lab~\cite{Bart-lab} &
LDPL; LoS/NLoS &
\textbf{Architecture:} pass messages along radio-depth graph edges. &
Guide information sharing between locations with similar propagation conditions. \\
\cmidrule[0.25pt](l){2-6}
&
\cite{suto2021image} &
Measured data &
LDPL &
\textbf{Data:} input an LDPL trend map. &
Provide an attenuation baseline for learning scene-specific shadowing corrections. \\
\cmidrule[0.25pt](l){2-6}
&
\cite{yang2026fm} &
Simulated data &
Translation and rotation symmetries &
\textbf{Architecture:} use equivariant message passing. &
Maintain prediction consistency under joint scene translations and rotations. \\
\cmidrule[0.25pt](l){2-6}
&
\cite{zou2026pimv} &
Simulated data &
Helmholtz equations; LoS/NLoS &
\textbf{Loss:} penalize graph-domain Helmholtz residuals.\par
\textbf{Architecture:} fuse LoS and proximity graphs. &
Constrain reconstruction with wave physics and visibility-aware dependencies. \\
\midrule[0.4pt]
\multirow{3}{=}[-12pt]{Outdoor\\3D} &
\cite{jiang2025unirm} &
SpectrumNet~\cite{SpectrumNet} &
FSPL &
\textbf{Data:} input FSPL maps for frequency prompting. &
Provide frequency-dependent attenuation cues for multiband reconstruction. \\
\cmidrule[0.25pt](l){2-6}
&
\cite{chen2025high} &
Measured data &
Geometrical optics; UTD &
\textbf{Data:} use ray-traced RSRP inputs and measured--simulated residual targets. &
Focus learning on measurement deviations from a simulation baseline. \\
\cmidrule[0.25pt](l){2-6}
&
\cite{zhao20253d} &
Simulated data &
LoS/NLoS &
\textbf{Data:} condition diffusion on altitude-specific LoS maps. &
Guide reconstruction across altitudes with height-dependent visibility. \\
\midrule[0.6pt]
\multirow{3}{=}[-21pt]{Indoor\\2D} &
\cite{petrosyan2025u} &
IndoorRadioMap~\cite{IndoorRadioMap} &
FSPL; material penetration loss &
\textbf{Data:} input FSPL and wall-loss maps. &
Provide distance attenuation and cumulative wall-loss cues. \\
\cmidrule[0.25pt](l){2-6}
&
\cite{xing2025u} &
IndoorRadioMap~\cite{IndoorRadioMap} &
FSPL; LoS/NLoS; material penetration loss &
\textbf{Data:} input FSPL, obstruction-count, and transmittance maps. &
Encode attenuation from distance, obstacle counts, and accumulated transmittance. \\
\cmidrule[0.25pt](l){2-6}
&
\cite{lu2026model} &
Simulated and measured data &
FSPL; LoS/NLoS; material penetration loss &
\textbf{Data:} input FSPL, wall-loss, and LoS maps. &
Combine distance attenuation, wall penetration, and visibility cues. \\
\midrule[0.4pt]
\makecell[c]{Indoor\\Tunnel} &
\cite{wu2025generalizable} &
Simulated and measured data &
Spatial correlation &
\textbf{Loss:} match adjacent-section RSS-difference distributions. &
Regularize RSS evolution along the tunnel axis. \\
\bottomrule[0.9pt]
\end{tabular}
\par\vspace{3pt}
\vspace{-4mm}
\end{table*}
\endgroup

%% file: tables/radiomapPreReview.tex
\begingroup
\setlength{\tabcolsep}{2.5pt}
\setlength{\extrarowheight}{0pt}
\renewcommand{\arraystretch}{1.0}
\renewcommand{\multirowsetup}{\centering}
\setlength{\aboverulesep}{0.7pt}
\setlength{\belowrulesep}{0.7pt}
\newlength{\RMPwidth}
\setlength{\RMPwidth}{\dimexpr\textwidth-10\tabcolsep\relax}
\begin{table*}[!t]
\centering
\vspace{-2mm}
\caption{Summary of physics-informed radio map prediction.}
\vspace{-2mm}
\label{tab:radiomap_pred_review}
\fontsize{8}{9}\selectfont
\begin{tabular}{@{}
  >{\centering\arraybackslash}m{0.080\RMPwidth}
  >{\centering\arraybackslash}m{0.045\RMPwidth}
  >{\raggedright\arraybackslash}m{0.145\RMPwidth}
  >{\raggedright\arraybackslash}m{0.145\RMPwidth}
  >{\raggedright\arraybackslash}m{0.265\RMPwidth}
  >{\raggedright\arraybackslash}m{0.320\RMPwidth}@{}}
\toprule[0.9pt]
\textbf{Scenario} & \textbf{Ref.} & \textbf{Data} &
\textbf{Physical Knowledge} & \textbf{Learning Integration} &
\textbf{Modeling Role} \\
\midrule[0.6pt]
\multirow{7}{=}[-39pt]{Outdoor\\2D} &
\cite{jiang2024physics} &
RadioMapSeer~\cite{RadioMapSeer}; RSRPSet~\cite{RSRPSet} &
VIE &
\textbf{Loss:} penalize VIE residuals. &
Guide field prediction through electromagnetic scattering consistency. \\
\cmidrule[0.25pt](l){2-6}
&
\cite{jiang2026pihg} &
SpectrumNet~\cite{SpectrumNet}; RadioMapSeer~\cite{RadioMapSeer};
UrbanRadio3D~\cite{UrbanRadio3D} &
VIE; FSPL &
\textbf{Loss:} penalize VIE residuals.\par
\textbf{Architecture:} pass messages on a propagation graph. &
Combine wave-physics guidance with environment-aware spatial dependencies. \\
\cmidrule[0.25pt](l){2-6}
&
\cite{peng2026electromagnetic} &
Simulated data &
Fresnel coefficients; UTD &
\textbf{Architecture:} bias graph attention with Fresnel/UTD priors. &
Link spatial path loss to reflection and diffraction. \\
\cmidrule[0.25pt](l){2-6}
&
\cite{zheng2023cell} &
RSRPSet\_urban~\cite{RSRPSetUrban} &
SPM &
\textbf{Data:} learn measured--SPM RSRP residuals. &
Provide a propagation baseline for learning scene-specific RSRP corrections. \\
\cmidrule[0.25pt](l){2-6}
&
\cite{wang2026radiodiff} &
RadioMapSeer~\cite{RadioMapSeer} &
Multipath combination &
\textbf{Loss:} regularize main-path--multipath feature-shift directions. &
Preserve dominant-path structure during adaptation to multipath-rich maps. \\
\cmidrule[0.25pt](l){2-6}
&
\cite{li2026physical} &
RadioMapSeer~\cite{RadioMapSeer} &
LoS/NLoS &
\textbf{Architecture:} separate LoS regression and NLoS flow matching. &
Model direct-path structure and NLoS variability in separate branches. \\
\cmidrule[0.25pt](l){2-6}
&
\cite{shahid2025reveal} &
Measured data &
LDPL &
\textbf{Loss:} penalize LDPL-derived RSSI-curvature residuals. &
Guide spatial RSSI variation using LDPL-derived shadowing constraints. \\
\midrule[0.4pt]
\multirow{2}{=}[-8.5pt]{Outdoor\\3D} &
\cite{chen2024diffraction} &
Simulated data &
LoS/NLoS; knife-edge models &
\textbf{Architecture:} separate LoS, diffraction, and scattering branches. &
Separate direct, diffracted, and scattered contributions to received power. \\
\cmidrule[0.25pt](l){2-6}
&
\cite{tekbiyik2026pikan} &
Measured data &
FSPL; multipath combination &
\textbf{Architecture:} fix KAN functions to FSPL and ground-reflection forms. &
Encode distance- and height-dependent attenuation. \\
\midrule[0.6pt]
\multirow{2}{=}[-14.5pt]{Indoor\\2D} &
\cite{limmer2023physics} &
Simulated data &
Material penetration loss &
\textbf{Loss:} match neural derivatives to material loss fields. &
Link predicted path loss to cumulative attenuation through scene materials. \\
\cmidrule[0.25pt](l){2-6}
&
\cite{wang2026iradiodiff} &
IndoorRadioMap \cite{IndoorRadioMap} &
Reflection/\allowbreak{}transmission coefficients; LoS/NLoS &
\textbf{Data:} input reflection/transmission and propagation-boundary maps. &
Encode material interactions and propagation boundaries in map generation. \\
\midrule[0.4pt]
\makecell[c]{Indoor\\3D} &
\cite{3DiRM3200} &
3DiRM3200~\cite{3DiRM3200} &
Material penetration loss &
\textbf{Data:} input material-specific height maps.\par
\textbf{Architecture:} use penetration-aware feature extraction. &
Couple vertical geometry with material penetration cues for indoor prediction. \\
\bottomrule[0.9pt]
\end{tabular}
\end{table*}
\endgroup

%% file: smallScale.tex
\section{Physics-Informed Small-Scale Modeling}
\label{sec:small_scale}
This section reviews physics-informed methods for small-scale propagation
modeling across channel synthesis, estimation, and prediction.
As illustrated in Fig.~\ref{fig:channel}, these three tasks differ
in their available inputs and target outputs.
Channel synthesis generates channel responses or distributions under
specified scene and propagation conditions.
Channel estimation recovers the current target channel from pilots or
partial observations of that channel.
Channel prediction infers unobserved channels across time, space, frequency,
or links from historical or related channel information.

\subsection{Channel Synthesis}
\input{tables/channModelReview}

Channel synthesis generates channel responses, multipath parameters, or
conditional distributions from scene information and propagation conditions,
optionally using observations for model
calibration~\cite{xiong2026generative,huang2026universal,qin2026measurement}.
By embedding electromagnetic propagation laws, geometric symmetries, and
multipath structures into neural surrogates, physics-informed channel synthesis
ensures that synthesized channels remain physically consistent and generalizable
across diverse environments.

\subsubsection{Ray-Interaction Channel Synthesis}
Neural models that incorporate wave transport and ray-surface interactions
accelerate multipath simulation while preserving phase coherence.
In outdoor environments, Wang et al.~\cite{wang2025physics} combine
U-Net-predicted propagation directions with a fixed wave-transport module
to synthesize regional CIRs faster than conventional RT.
WiNeRT~\cite{orekondy2023winert} unrolls MLP-based ray-surface interactions
and coherently aggregates path contributions for indoor multipath simulation.
Chen et al.~\cite{chen2025radio} and RadioTwin~\cite{an2025radiotwin}
embed geometry and material parameter networks in differentiable RT governed
by Fresnel relations and UTD for scene editing and cross-band prediction.
Qi et al.~\cite{qi2026physics} combine deterministic path finding with
neural path-gain rendering, while Bu et al.~\cite{bu2026stochastic}
use electromagnetic reciprocity and reversible ray transport to synthesize
RF signals from sparse measurements.
Chen et al.~\cite{chen2026physically} optimize scene geometry and material
properties through differentiable RT regularized by learned shape
representations.
Other ray-based surrogates use dual-polarization Fresnel branches and
geometrical optics consistency losses to improve ray accuracy at unseen
transceiver locations~\cite{bian2025generalizable, jin2025sandwich}.

\subsubsection{Radiance-Field Channel Rendering}
\begin{figure}[tb]
  \centering
  \vspace{-2mm}
  \includegraphics[width=0.9\linewidth]{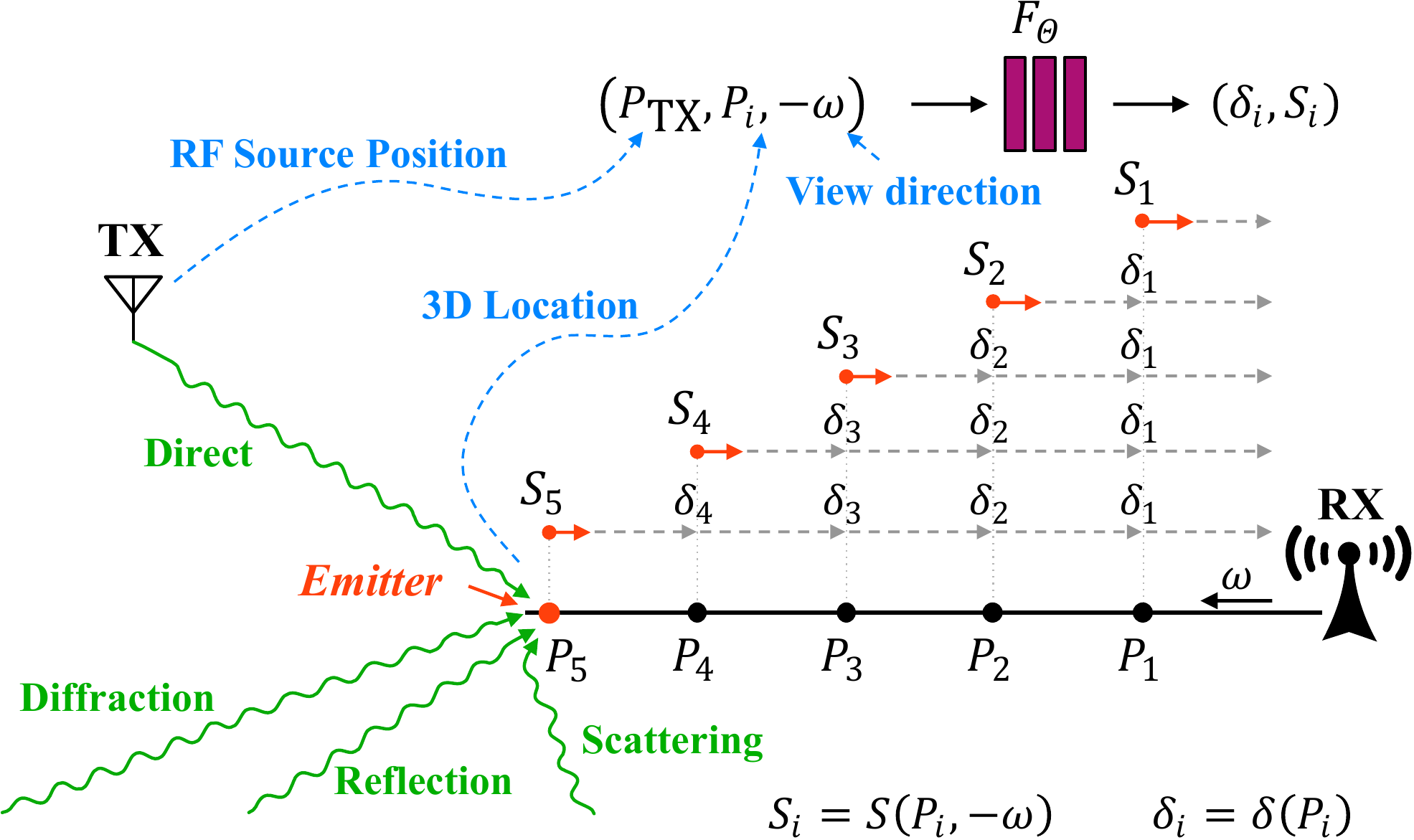}
  \vspace{-2mm}
  \caption{Ray-tracing modeling based on Huygens’ principle for 
  neural radiance field networks~\cite{Nerf2}.}
  \label{fig:nerf2}
  \vspace{-4mm}
\end{figure}

\begin{figure}[tb]
  \centering
  \vspace{-2mm}
  \includegraphics[width=0.82\linewidth]{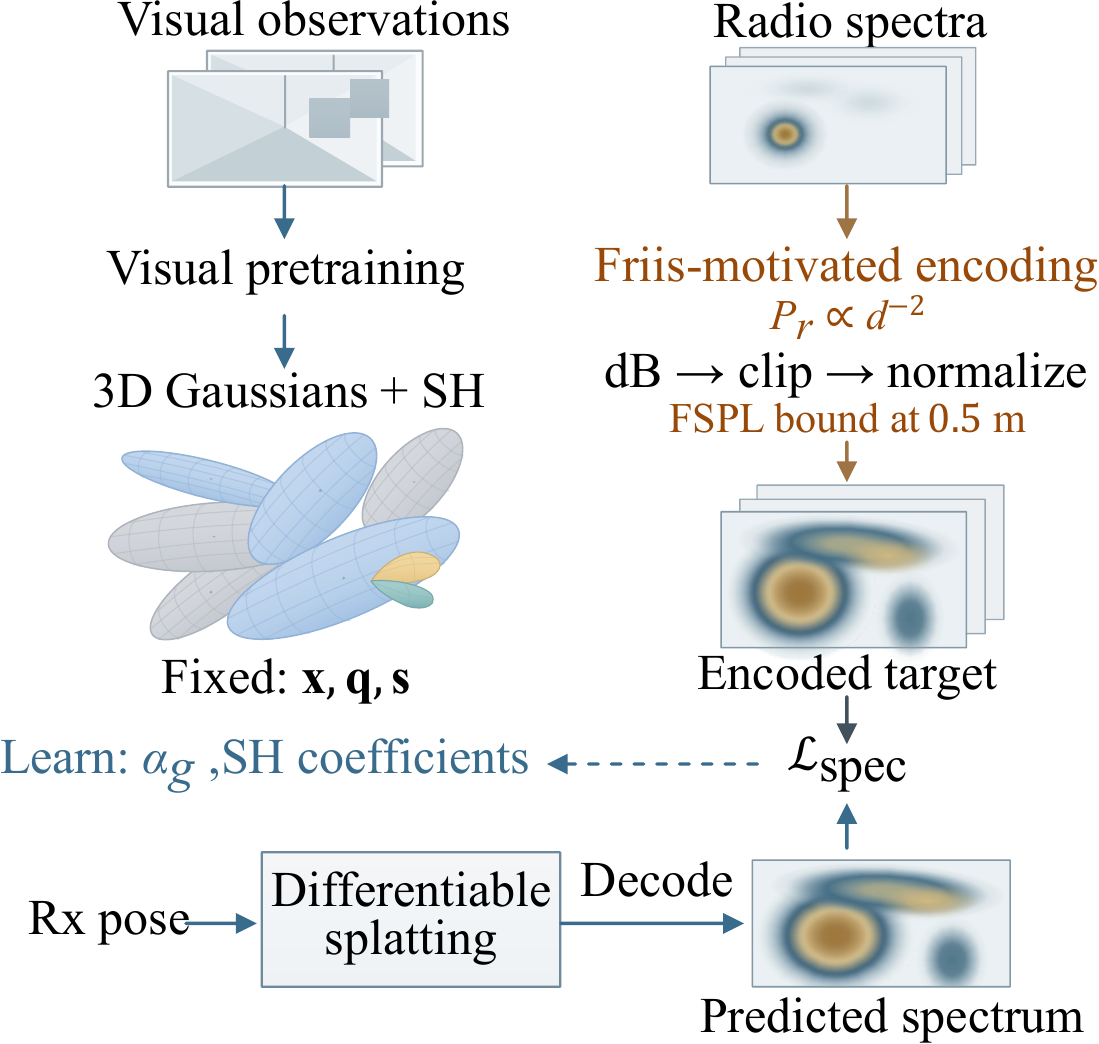}
  \vspace{-2mm}
  \caption{Reconstruction of the radio radiance field from multi-viewpoint radio
  spatial spectra~\cite{zhang2026rf}. SH denotes spherical harmonics.}
  \label{fig:rf3dgs}
  \vspace{-6mm}
\end{figure}

Radiance-field methods incorporate the Huygens-Fresnel principle and
free-space attenuation to render spatial spectra and CSI across receiver
positions.
NeRF$^2$~\cite{Nerf2} treats voxels as secondary emitters and embeds
MLP-based differentiable ray marching in its architecture.
In Fig.~\ref{fig:nerf2}, the network predicts attenuation and retransmitted
signals at five voxels $P_1$--$P_5$ along a receiver ray.
The receiver aggregates their attenuated contributions.
RF-3DGS~\cite{zhang2026rf} combines Friis-motivated spectrum encoding
with 3D Gaussian splatting and spherical harmonics for millisecond rendering.
In Fig.~\ref{fig:rf3dgs}, visual observations establish Gaussian positions,
rotations, and scales, which remain fixed during RF training.
Multi-viewpoint radio spectra guide differentiable rendering to optimize
opacity and directional spherical-harmonic coefficients.
Yang et al.~\cite{yang2026generalizable} use geometry-aware cross-attention
over neighboring spectra and FSPL-guided complex ray aggregation to
generalize to unseen floor plans.
Photon Splatting~\cite{cao2026photon} predicts directional wave signatures
of surface sources using neural operators and applies spherical splatting
during inference to transfer CIRs across transmitter positions and antenna
patterns.
Related Gaussian rendering frameworks incorporate path-length--delay
relations, coherent source superposition, and visual-wireless bidirectional
reflectance constraints for terahertz beamforming and cross-modal channel
synthesis~\cite{song2025terahertz, umer2026neural,
wen2026bridging}.

\subsubsection{Symmetry- and Geometry-Constrained Modeling}
Geometric invariance, blockage features, and analytical propagation
relations guide generalization across layouts and transceiver configurations.
Eertmans et al.~\cite{eertmans2026transform} express scene geometry in a
transceiver-aligned frame and mask infeasible ray paths during inference
to accelerate reflection-path search.
Hehn et al.~\cite{hehn2025differentiable} combine geometric algebra
equivariance in the architecture with reciprocal transceiver swapping
in the training data to improve geometric generalization and data efficiency.
Seretis and Sarris~\cite{seretis2022toward} use LoS and obstruction
features as inputs and reweight LoS and NLoS errors, while related predictors
incorporate ray-traced propagation matrices and power
distributions~\cite{li2025deeprt, abouamer2025prediction}.

\subsubsection{Sparsity-Guided Generative Synthesis}
Deep generative models use angular-delay sparsity and array-manifold
responses to preserve multipath structure in synthesized MIMO channels.
Fan et al.~\cite{fan2026physical} and Wagle et al.~\cite{wagle2026unlocking}
map generated path coefficients through physical array-steering dictionaries
and penalize nonsparse coefficients to improve channel synthesis and CSI
compression.
B\"{o}ck et al.~\cite{pmlr-v267-bock25a} integrate a physical angular--delay
dictionary with sparse Bayesian generative modeling through
Physics-Informed AmbientGAN, CSVAE, and CSGMM.
CityMPC~\cite{arun2026citympc} conditions multi-city multipath generation
on scene geometry and material maps, using separate AoD and AoA attention
heads for transceiver tokens.
Diffusion models conditioned on DFT beamspace representations and
transceiver geometry capture multipath clustering for beam alignment and
dominant-path prediction~\cite{lee2025generating, park2025learning}.

Physics-informed channel synthesis balances physical fidelity, computational
efficiency, and cross-scene transferability.
Differentiable ray-interaction and radiance-field surrogates embed wave
transport and scattering geometry to preserve phase and multipath accuracy,
while symmetry-constrained and sparsity-guided generative models support
cross-layout generalization and scalable MIMO synthesis.
Table~\ref{tab:chann_model_review} summarizes representative methods.

\subsection{Channel Estimation}
Channel estimation recovers the current target channel from received pilots,
partial CSI, or compressed feedback of that
channel~\cite{xiao2023multi,zargari2024deep,carro2024massive,zhou2026reducing,zhou2025generative,yang2026generative}.
Estimated CSI also supports sensing applications such as passive UAV
detection~\cite{bai2026passive}.
In massive antenna arrays, high-frequency bands, and high-mobility scenarios,
limited pilot overhead and severe noise render direct channel recovery an
underdetermined inverse problem.
Physics-informed channel estimation incorporates multipath sparsity,
electromagnetic correlation, and environmental side information to confine the
solution space within physical propagation bounds, thereby reducing reliance on
dense pilot observations.

\input{tables/channestReview}

\subsubsection{Multipath-Sparsity Channel Recovery}
Multipath sparsity across angular, delay, Doppler, and polar domains
constrains the channel recovery space.
For near-field ultra-massive arrays, Yang et al.~\cite{yang2025deep6G}
embed a spherical-wave polar-domain dictionary in unfolded group 
iterative shrinkage-thresholding algorithm (ISTA)
layers and apply row-sparsity regularization to reduce pilot overhead.
A related wideband estimator combines frequency-dependent spherical-wave
steering responses with shared scatterer support across subcarriers
to address near-field beam split~\cite{yang2025deepTVT}.
For high-mobility channels, Duan et al.~\cite{duan2026physics} encode
delay-Doppler leakage in directional proximal kernels, while Deng
and Hou~\cite{deng2026off}
combine locally linearized delay-Doppler propagation atoms with
observation-consistency penalties to resolve fractional off-grid shifts.
Other estimators recover CSI from sparse pilots using hybrid spherical-planar
wavefront sparsity~\cite{wu2026side}, causal delay support and Doppler phase
evolution~\cite{truong2026pilot}, or shared angular structure in sensing
and communication channels~\cite{zhang2026duet}.
Unrolling and diffusion models for ultra-massive MIMO and quantized
receivers also enforce pilot observation consistency in network updates
or inference~\cite{zheng2025channel,zheng2025wideband,zhou2025generative,yang2026generative}.

\subsubsection{Correlation-Guided Channel Estimation}
Spatial, temporal, and frequency correlations constrain channel estimation
under sparse pilots and low SNR.
Zhu et al.~\cite{zhu2025electromagnetic} use a Maxwell-derived spatial
correlation kernel in Gaussian process regression to estimate multi-antenna
channels from few samples.
In fluid antenna systems, the finite aperture limits the spatial
degrees of freedom across densely spaced ports.
Wang et al.~\cite{wang2026rethinking} exploit this correlation by
restricting a neural operator to the spatial Fourier modes supported
by the aperture.
Their loss penalizes differences between predicted and reference CSI
gradients in space and frequency.

PP-MoE~\cite{yuan2026pp} adaptively combines estimates from a delay-domain
transform network, a Jakes-informed recurrent network, a multiscale
attentional convolutional network (MSAC-Net), and a calibrated LMMSE
estimator. The expert losses encourage delay sparsity and smoothness
across symbols and subcarriers.
DoA-ISTA-Net~\cite{zhang2026doa} uses time-frequency correlation in
pilot-consistent unfolded layers, while
Chakraborty~and~Saha~\cite{chakraborty2021domain} use subcarrier correlation and SNR
guidance for noise-robust channel denoising.
Wan et al.~\cite{wan2026physics} extract temporal correlation from
low-rank Doppler modes and fading statistics to guide adaptive pilot
selection in high-mobility satellite links.

\subsubsection{Reciprocity- and Environment-Assisted Estimation}
\begin{figure}[tb]
  \centering
  \includegraphics[width=0.9\linewidth]{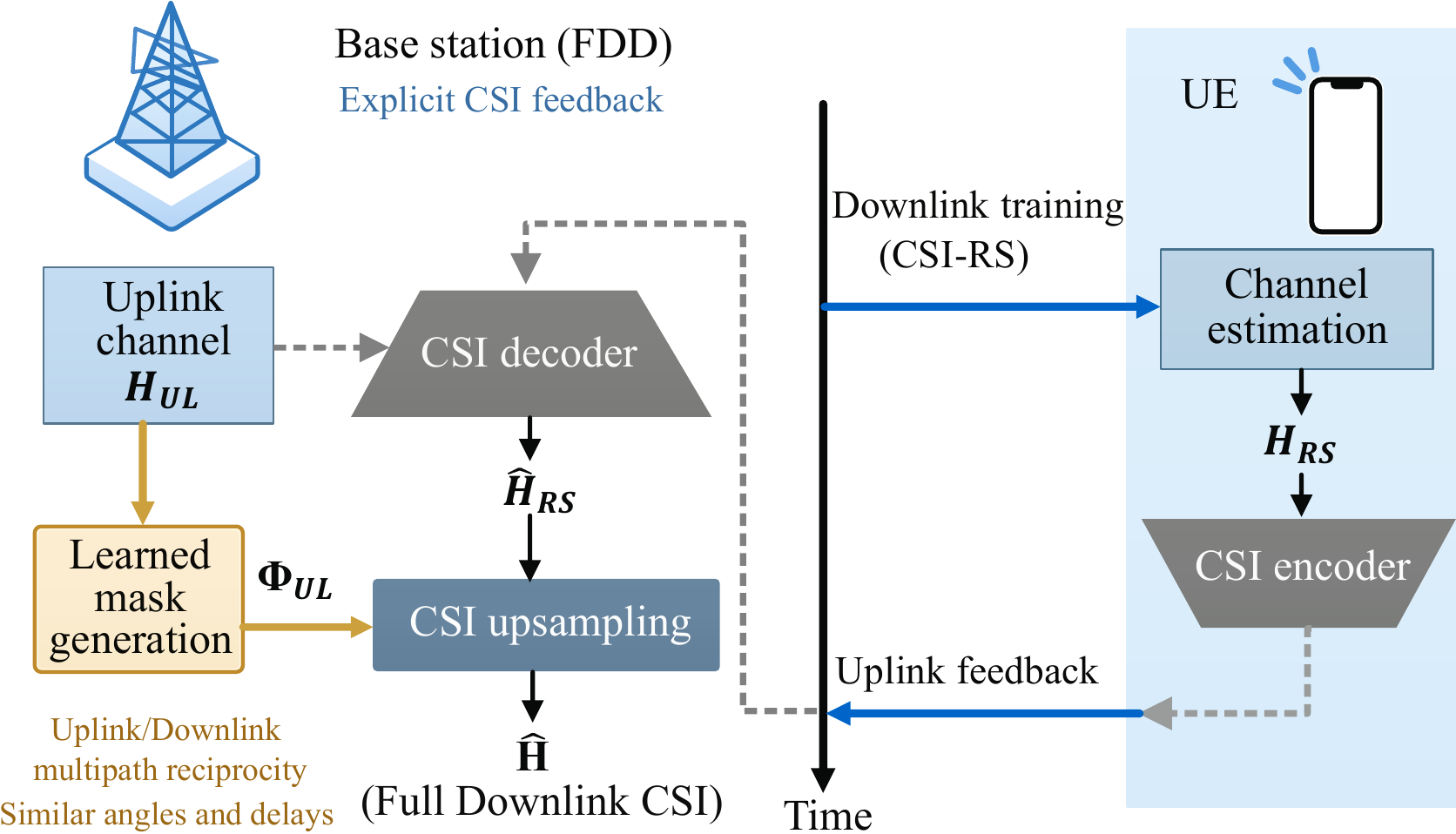}
  \caption{Block diagram of the uplink-assisted explicit CSI feedback framework
  that leverages uplink channel reciprocity to mitigate undersampling
  aliasing~\cite{lin2024physics}.}
  \label{fig:csi_feedback}
  \vspace{-4mm}
  \end{figure}

Channel reciprocity and environmental observations provide side information
for channel estimation with sparse pilots.
Lin et al.~\cite{lin2024physics} address downlink feedback undersampling
through base-station CSI upsampling as a post-processing step in
frequency-division duplex systems.
As shown in Fig.~\ref{fig:csi_feedback}, the framework uses the DFT
shifting theorem and uplink-downlink multipath reciprocity to derive
angular-delay masks from uplink CSI, suppressing aliasing during unfolded
downlink reconstruction.
Javid and Gonz\'{a}lez-Prelcic~\cite{javid2025physics} condition estimators on large-scale
RSS maps and penalize inconsistency between estimated channel gain and
received signal power, improving recovery with sparse pilots and low SNR.
Other estimators preserve radar-derived scatterer directions in
group-sparse unrolling~\cite{yang2025deepJSAC} or refine ray-traced
multipath parameters through gated residual
transformers~\cite{shi2026transformer} to incorporate site-specific
propagation information.

In summary, physics-informed channel estimation reduces pilot overhead
and improves noise robustness by constraining recovery to physically
plausible subspaces.
Sparsity- and correlation-guided methods capture near-field, Doppler,
and spatial channel structures from limited pilots, while reciprocity-
and environment-assisted methods supplement recovery with cross-link
and sensing information.
Table~\ref{tab:chann_est_review} summarizes physics-informed channel estimation
methods, highlighting their physical knowledge, integration mechanisms, and
modeling role.

\subsection{Channel Prediction}
Channel prediction infers unobserved channels at target times, locations,
frequency bands, or links from historical or related channel
information~\cite{liu2024hypernetwork,lin2025generative,shi2025channelmamba,li2025channel}.
Purely data-driven sequence models, including history-conditioned
transformers, reduce recursive error accumulation through parallel
attention~\cite{jiang2022accurate}, but remain sensitive to rapid carrier
phase rotation, Doppler nonstationarity, and propagation shifts across
locations or frequencies.
Physics-informed prediction incorporates continuous-time channel dynamics,
wave propagation laws, and shared scatterer geometry to promote physical
consistency across time, space, and frequency.

\subsubsection{Temporal Prediction via Channel Dynamics and Doppler}
Multipath dynamics and Doppler phase shifts guide multi-step CSI prediction.
Xiao et al.~\cite{xiao2022mobile} use neural ODEs to evolve hidden
states between CSI observations. ODE-Former~\cite{xiao2025ode}
models the temporal evolution of implicit path components and fuses
observations taken at irregular intervals.
Sang et al.~\cite{sang2024dual} encode cross-band Doppler proportionality
and channel periodicity through periodically modulated differential equations.
Their later work combines Chebyshev-node non-uniform pilots with
continuous-time differential attention to suppress Doppler aliasing
and predict channels at arbitrary times~\cite{sang2026continuous}.
Dual-branch networks encode motion kinematics and spatial inertia, while
spatially consistent channel charts support long-horizon
forecasting~\cite{wang2026physics,stephan2025channel}.
Adaptive autoregressive and structured state-space predictors incorporate
Doppler-conditioned temporal autocorrelation and orbital oscillation modes
for massive MIMO and low-Earth-orbit satellite
channels~\cite{yuan2020machine,hameed2026deep}.

\subsubsection{Spatial Prediction via Wave and Ray Physics}
\begin{figure}[tb]
  \centering
  \includegraphics[width=0.98\linewidth]{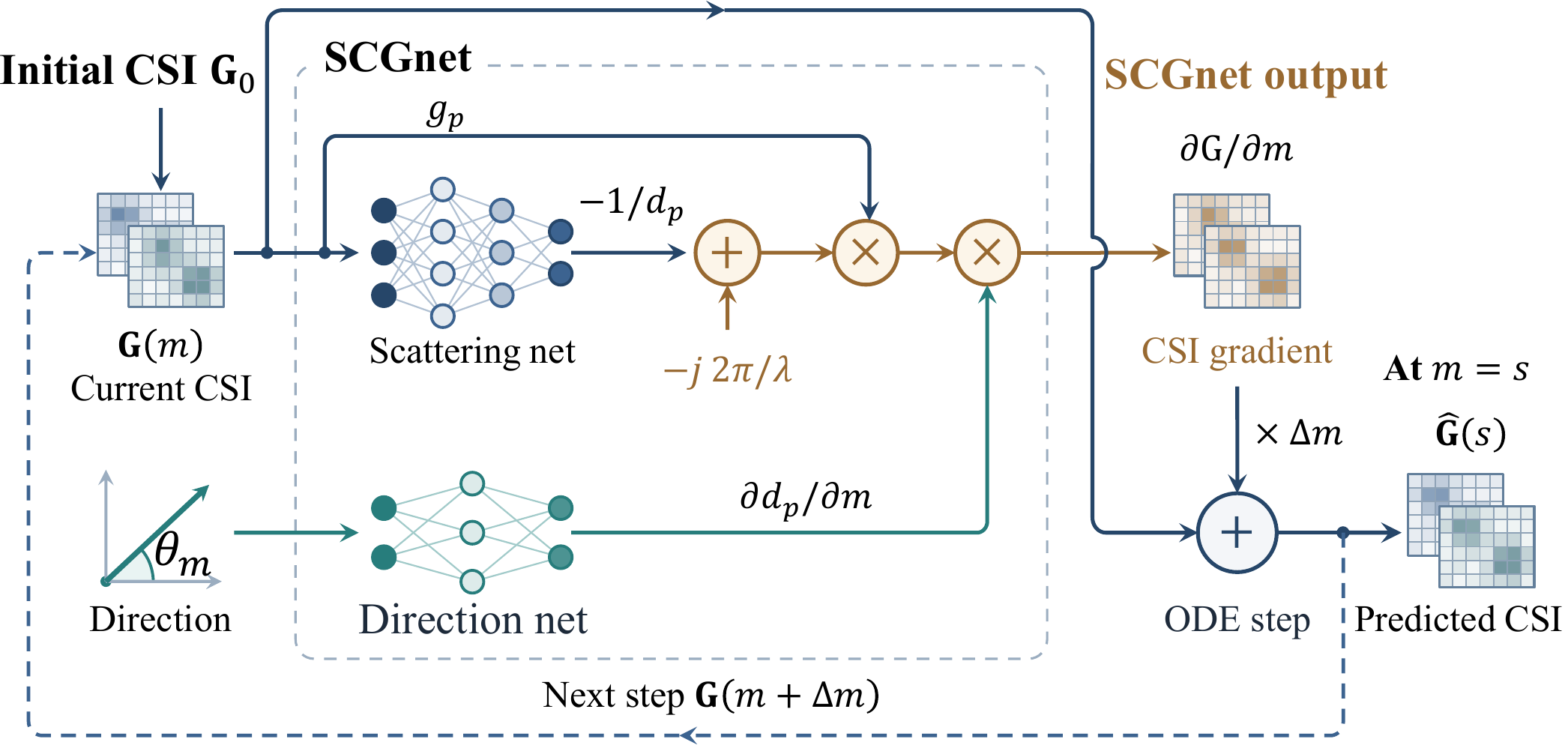}
  \caption{Spatial gradient integration for static CSI prediction~\cite{xiao2023data}.}
  \label{fig:channel_pred_ode}
  \vspace{-5mm}
\end{figure}

Spatial predictors use wave equations and ray geometry to infer CSI
at unsampled locations.
The spatial channel gradient network (SCGnet) of Xiao et
al.~\cite{xiao2023data} combines learned path-length terms $-1/d_p$
and $\partial d_p/\partial m$ with the path response $g_p$ and phase
term $-j2\pi/\lambda$ (Fig.~\ref{fig:channel_pred_ode}).
Starting from the nearest sampled CSI $\mathbf{G}_0$, the ODE solver
integrates the resulting directional derivative $\partial\mathbf{G}/\partial m$
over distance $s$ to infer the static CSI $\widehat{\mathbf{G}}(s)$
at the target position.

In urban microcells, Murgai ~\cite{murgai2025physics} conditions a neural
predictor on analytical path-loss features and penalize Helmholtz equation
residuals in the loss, enabling sub-millisecond channel impulse
response prediction.
Capturing coherent spatial amplitude and phase variations from sparse location
samples, C-GRBFnet~\cite{xiao2022c} parameterizes virtual propagation sources
with Gaussian radial basis amplitude units and sinusoidal phase units, whereas
NeWRF~\cite{lu2024newrf} renders complex multipath superposition using explicit
free-space attenuation and phase factors.
Extending spatial wave rendering to 3D environments, Shen et
al.~\cite{Shen_2026_CVPR} incorporate ray-object geometric algebra attention
with radio-frequency Gaussian splatting.

\input{tables/channePreReview}

\subsubsection{Cross-Link, Cross-Band, and Sensing-Assisted Prediction}
Shared scatterers, frequency-invariant path geometry, and multimodal
observations guide cross-link, cross-band, and sensing-assisted prediction.
Kong et al.~\cite{kong2026poster} unfold iterative path parameter
refinement with analytical frequency-dependent steering matrices,
separating shared arrival angles and delays from carrier-specific phase shifts.
Cho et al.~\cite{cho2023scalable} infer shared scatterer path parameters
through a multiview latent model and analytically synthesize target-link
CSI via multipath superposition.
In ISAC systems, He et al.~\cite{he2025sensing} fuse sensing and communication
CSI through cross-attention based on shared scatterer angular and Doppler
structures.
Wang~and~Akan~\cite{wang2025physicsleo} enforce diffraction and radar
cross-section consistency in transformers for mobile inter-satellite
channel prediction.
WiFo~\cite{liu2025wifo} captures space--time--frequency CSI correlations
through structured masked pretraining for temporal and cross-band
zero-shot prediction.

In summary, physics-informed channel prediction addresses phase distortion
and distribution shifts through propagation dynamics, wave physics, and
shared scatterer geometry.
Continuous-time and Doppler-guided models stabilize high-mobility temporal
forecasting, while wave-constrained representations and frequency-decoupled
path models support spatial, cross-link, and cross-band prediction with
low pilot overhead.
Table~\ref{tab:chann_pred_review} summarizes representative methods.

\subsection{Discussion}
Physics-informed radio propagation modeling reduces data dependence and
improves out-of-distribution generalization across large-scale coverage
prediction and small-scale channel synthesis, estimation, and prediction.
Both scales share electromagnetic foundations but emphasize different
constraints on macroscopic average power and microscopic multipath phase.
Large-scale modeling focuses on power conservation and spatial continuity,
integrating empirical path-loss models, knife-edge diffraction, Fresnel
zone clearance, Green's functions, and building visibility maps to capture
slow shadowing and coverage attenuation.
Small-scale modeling addresses phase-sensitive multipath superposition,
wavefront curvature, and rapid time-frequency variations through
angular-delay-Doppler sparsity, near-field spherical steering responses,
electromagnetic spatial correlation kernels, continuous Doppler dynamics,
and directional reciprocity to reconstruct and forecast instantaneous CSI.
Physical constraints matched to each scale balance wide-area geometric
generalization and wavelength-level phase fidelity, motivating unified
multiscale frameworks that couple environmental power fields with
multipath dynamics.

%% file: tables/channModelReview.tex
\begingroup
\setlength{\tabcolsep}{2.5pt}
\setlength{\extrarowheight}{0pt}
\renewcommand{\arraystretch}{1.0}
\setlength{\aboverulesep}{0.7pt}
\setlength{\belowrulesep}{0.7pt}
\newlength{\CMRwidth}
\setlength{\CMRwidth}{\dimexpr\textwidth-10\tabcolsep\relax}
\newcommand{\cmrrows}[1]{%
  \raisebox{\depth}{%
  \begin{tabular}[c]{@{}
    >{\centering\arraybackslash}m{0.040\CMRwidth}
    >{\raggedright\arraybackslash}m{0.125\CMRwidth}
    >{\raggedright\arraybackslash}m{0.185\CMRwidth}
    >{\raggedright\arraybackslash}m{0.270\CMRwidth}
    >{\raggedright\arraybackslash}m{0.280\CMRwidth}@{}}
  #1
  \end{tabular}}}
\begin{table*}[!t]
\centering
\caption{Summary of representative physics-informed channel synthesis methods.}
\vspace{-2mm}
\label{tab:chann_model_review}
\fontsize{8}{9}\selectfont
\begin{tabular}{@{}
  >{\raggedright\arraybackslash}m{0.100\CMRwidth}
  >{\centering\arraybackslash}m{0.040\CMRwidth}
  >{\raggedright\arraybackslash}m{0.125\CMRwidth}
  >{\raggedright\arraybackslash}m{0.185\CMRwidth}
  >{\raggedright\arraybackslash}m{0.270\CMRwidth}
  >{\raggedright\arraybackslash}m{0.280\CMRwidth}@{}}
\toprule[0.9pt]
\textbf{Synthesis category} & \textbf{Ref.} & \textbf{Data \& Scene} &
\textbf{Physical knowledge} & \textbf{Learning Integration} &
\textbf{Modeling Role} \\
\midrule[0.6pt]
\textbf{Ray-Interaction Channel Synthesis} &
\multicolumn{5}{>{\raggedright\arraybackslash}m{\dimexpr0.900\CMRwidth+8\tabcolsep\relax}@{}}{%
\cmrrows{%
\cite{wang2025physics} &
Sim. (Out.) &
Spatial correlation &
\textbf{Data:} interpolate CIRs.\par
\textbf{Architecture:} update CIR warping and intensity. &
Transfer local CIR structure across neighboring receiver positions. \\
\specialrule{0.2pt}{0.4pt}{0.4pt}
\cite{orekondy2023winert} &
Sim. (In.) &
FSPL; multipath combination &
\textbf{Architecture:} learn ray interactions and coherently sum paths. &
Preserve path attenuation and coherent multipath superposition. \\
\specialrule{0.2pt}{0.4pt}{0.4pt}
\cite{chen2025radio} &
Meas. (In.) &
Reflection/transmission coefficients; material penetration loss &
\textbf{Architecture:} couple object/material networks with RT. &
Link channel responses to material interactions along traced rays. \\
\specialrule{0.2pt}{0.4pt}{0.4pt}
\cite{an2025radiotwin} &
Meas. (In.) &
Fresnel coefficients; UTD &
\textbf{Architecture:} use learned materials in Fresnel/UTD interactions. &
Retain physical reflection, transmission, and diffraction relations. \\
\specialrule{0.2pt}{0.4pt}{0.4pt}
\cite{qi2026physics} &
Sim. \& Meas. (In.) &
Multipath combination &
\textbf{Architecture:} sum fixed-path responses with learned gains. &
Preserve the physical structure of multipath responses. \\
\specialrule{0.2pt}{0.4pt}{0.4pt}
\cite{bu2026stochastic} &
Meas.; Argos \cite{Argos} (In./Out.) &
Reciprocity; material penetration loss &
\textbf{Architecture:} use reversible ray transport with learned attenuation. &
Encode link reciprocity and attenuation along material paths. \\
\specialrule{0.2pt}{0.4pt}{0.4pt}
\cite{chen2026physically} &
Sim. \& Meas. (In./Out.) &
Fresnel coefficients; UTD &
\textbf{Optimization:} fit geometry and materials through differentiable RT. &
Tie scene-parameter fitting to physical ray interactions. \\
}} \\
\midrule[0.6pt]
\textbf{Radiance-Field Channel Rendering} &
\multicolumn{5}{>{\raggedright\arraybackslash}m{\dimexpr0.900\CMRwidth+8\tabcolsep\relax}@{}}{%
\cmrrows{%
\cite{Nerf2} &
NeRF$^2$~\cite{Nerf2}; Argos~\cite{Argos} (In.) &
Huygens--Fresnel principle &
\textbf{Architecture:} aggregate attenuated secondary RF sources. &
Represent RF propagation through attenuated secondary sources. \\
\specialrule{0.2pt}{0.4pt}{0.4pt}
\cite{zhang2026rf} &
Sim. \& Meas. (In.) &
FSPL &
\textbf{Architecture:} render CSI-encoded Gaussians.\par
\textbf{Data:} use Friis-motivated encoding. &
Embed free-space-loss cues in the spatial spectrum representation. \\
\specialrule{0.2pt}{0.4pt}{0.4pt}
\cite{yang2026generalizable} &
NeRF$^2$~\cite{Nerf2} (In.) &
FSPL; spatial correlation &
\textbf{Architecture:} use geometric attention and FSPL-guided ray aggregation. &
Combine neighboring spectra with geometry and attenuation guidance. \\
\specialrule{0.2pt}{0.4pt}{0.4pt}
\cite{umer2026neural} &
Sim. (In./Out.); DICHASUS (In.) &
Superposition principle &
\textbf{Architecture:} coherently sum Gaussian-source responses. &
Preserve phase relationships in synthesized complex channels. \\
\specialrule{0.2pt}{0.4pt}{0.4pt}
\cite{cao2026photon} &
Sim. (In./Out.) &
Path-length--delay relations; multipath combination &
\textbf{Architecture:} predict source signatures and splat CIRs. &
Preserve path-dependent delays when assembling multipath responses. \\
}} \\
\midrule[0.6pt]
\textbf{Symmetry- and Geometry-Constrained Modeling} &
\multicolumn{5}{>{\raggedright\arraybackslash}m{\dimexpr0.900\CMRwidth+8\tabcolsep\relax}@{}}{%
\cmrrows{%
\cite{eertmans2026transform} &
Sim. (Out.) &
Translation and rotation symmetries; LoS/NLoS &
\textbf{Data:} normalize Tx--Rx frames.\par
\textbf{Inference:} mask infeasible paths. &
Remove frame dependence and restrict search to feasible ray paths. \\
\specialrule{0.2pt}{0.4pt}{0.4pt}
\cite{seretis2022toward} &
Sim. (In.) &
LoS/NLoS &
\textbf{Data:} input LoS/obstruction features.\par
\textbf{Loss:} reweight LoS/NLoS errors. &
Distinguish visibility regimes and balance their fitting errors. \\
\specialrule{0.2pt}{0.4pt}{0.4pt}
\cite{hehn2025differentiable} &
Sim. \& Meas. (In.) &
Translation and rotation symmetries; reciprocity &
\textbf{Architecture:} use equivariant transformers.\par
\textbf{Data:} swap reciprocal Tx/Rx pairs. &
Preserve scene symmetries and encourage reciprocal link responses. \\
}} \\
\midrule[0.6pt]
\textbf{Sparsity-Guided Generative Synthesis} &
\multicolumn{5}{>{\raggedright\arraybackslash}m{\dimexpr0.900\CMRwidth+8\tabcolsep\relax}@{}}{%
\cmrrows{%
\cite{fan2026physical} &
DeepMIMO~\cite{DeepMIMO} (Out.) &
Angular and delay sparsity &
\textbf{Architecture:} synthesize with an array dictionary.\par
\textbf{Loss:} promote sparse coefficients. &
Preserve array-response structure through sparse angular synthesis. \\
\specialrule{0.2pt}{0.4pt}{0.4pt}
\cite{arun2026citympc} &
DeepMIMO~\cite{DeepMIMO} (Out.) &
Object shapes and surface orientations; Tx/Rx positions &
\textbf{Data:} input geometry/material maps.\par
\textbf{Architecture:} use Tx$\to$AoD and Rx$\to$AoA heads. &
Link generated path angles to scene geometry and Tx/Rx positions. \\
\specialrule{0.2pt}{0.4pt}{0.4pt}
\cite{lee2025generating} &
DeepMIMO~\cite{DeepMIMO}; Sim. (Out.) &
Spatial correlation &
\textbf{Data:} condition diffusion on beamspace channels and UE positions. &
Guide location-conditioned synthesis with spatial channel correlation. \\
\specialrule{0.2pt}{0.4pt}{0.4pt}
\cite{pmlr-v267-bock25a} &
DeepMIMO~\cite{DeepMIMO}; Sim. (In./Out.) &
Angular and delay sparsity &
\textbf{Architecture:} combine an angular--delay dictionary with sparse Bayesian latents. &
Represent channel distributions through sparse angular--delay components. \\
\specialrule{0.2pt}{0.4pt}{0.4pt}
\cite{wagle2026unlocking} &
DeepMIMO~\cite{DeepMIMO}; Sim. (In./Out.) &
Angular and delay sparsity &
\textbf{Architecture:} decode with an array dictionary.\par
\textbf{Loss:} promote sparse coefficients. &
Preserve array-response structure through sparse angular synthesis. \\
}} \\
\bottomrule[0.9pt]
\end{tabular}
\par\vspace{3pt}
\parbox{\textwidth}{\scriptsize\textit{Notes:} Sim.: simulated data; Meas.: measured data; In.: indoor; Out.: outdoor.}
\vspace{-6mm}
\end{table*}
\endgroup

%% file: tables/channestReview.tex
\begingroup
\setlength{\tabcolsep}{2.5pt}
\setlength{\extrarowheight}{0pt}
\renewcommand{\arraystretch}{1.0}
\setlength{\aboverulesep}{0.7pt}
\setlength{\belowrulesep}{0.7pt}
\newlength{\CERwidth}
\setlength{\CERwidth}{\dimexpr\textwidth-10\tabcolsep\relax}
\newcommand{\cerrows}[1]{%
  \raisebox{\depth}{%
  \begin{tabular}[c]{@{}
    >{\centering\arraybackslash}m{0.040\CERwidth}
    >{\raggedright\arraybackslash}m{0.125\CERwidth}
    >{\raggedright\arraybackslash}m{0.165\CERwidth}
    >{\raggedright\arraybackslash}m{0.290\CERwidth}
    >{\raggedright\arraybackslash}m{0.280\CERwidth}@{}}
  #1
  \end{tabular}}}
\begin{table*}[!t]
\centering
\vspace{-2mm}
\caption{Summary of representative physics-informed channel estimation methods.}
\vspace{-2mm}
\label{tab:chann_est_review}
\fontsize{8}{9}\selectfont
\begin{tabular}{@{}
  >{\raggedright\arraybackslash}m{0.100\CERwidth}
  >{\centering\arraybackslash}m{0.040\CERwidth}
  >{\raggedright\arraybackslash}m{0.125\CERwidth}
  >{\raggedright\arraybackslash}m{0.165\CERwidth}
  >{\raggedright\arraybackslash}m{0.290\CERwidth}
  >{\raggedright\arraybackslash}m{0.280\CERwidth}@{}}
\toprule[0.9pt]
\textbf{Estimation category} & \textbf{Ref.} & \textbf{Data \& Scene} &
\textbf{Physical knowledge} & \textbf{Learning Integration} &
\textbf{Modeling Role} \\
\midrule[0.6pt]
\textbf{Multipath-Sparsity Channel Recovery} &
\multicolumn{5}{>{\raggedright\arraybackslash}m{\dimexpr0.900\CERwidth+8\tabcolsep\relax}@{}}{%
\cerrows{%
\cite{yang2025deep6G} &
Sim. (--) &
Channel sparsity &
\textbf{Architecture:} unroll group ISTA with a learned dictionary.\par
\textbf{Loss:} promote row sparsity. &
Restrict channel inversion to sparse multipath representations. \\
\specialrule{0.2pt}{0.4pt}{0.4pt}
\cite{yang2025deepTVT} &
Sim. (--) &
Polar-domain sparsity &
\textbf{Architecture:} unfold LISTA with frequency-dependent polar dictionaries. &
Link subcarrier responses through shared polar-domain support. \\
\specialrule{0.2pt}{0.4pt}{0.4pt}
\cite{wu2026side} &
Sim. (--) &
Channel sparsity &
\textbf{Architecture:} adapt sparse shrinkage in pilot-consistent ISTA. &
Constrain channel recovery by sparse structure and pilot observations. \\
\specialrule{0.2pt}{0.4pt}{0.4pt}
\cite{duan2026physics} &
Sim. (--) &
Delay--Doppler sparsity &
\textbf{Architecture:} encode Doppler leakage in FISTA kernels. &
Account for Doppler leakage during sparse delay--Doppler recovery. \\
\specialrule{0.2pt}{0.4pt}{0.4pt}
\cite{deng2026off} &
Sim. (--) &
Delay--Doppler sparsity &
\textbf{Architecture:} use Jacobian atoms in group ISTA.\par
\textbf{Loss:} enforce observation consistency. &
Resolve fractional delay--Doppler offsets while fitting observations. \\
\specialrule{0.2pt}{0.4pt}{0.4pt}
\cite{truong2026pilot} &
Sim. (--) &
Delay sparsity; Doppler shifts &
\textbf{Architecture:} truncate delays and encode Doppler phase in attention. &
Restrict delay support and track temporal phase evolution. \\
\specialrule{0.2pt}{0.4pt}{0.4pt}
\cite{zhang2026duet} &
Sim. (--) &
Angular sparsity &
\textbf{Architecture:} use shared encoding and angle-aware attention. &
Share angular structure across sensing and communication channels. \\
}} \\
\midrule[0.6pt]
\textbf{Correlation-Guided Channel Estimation} &
\multicolumn{5}{>{\raggedright\arraybackslash}m{\dimexpr0.900\CERwidth+8\tabcolsep\relax}@{}}{%
\cerrows{%
\cite{zhu2025electromagnetic} &
Sim. (--) &
Maxwell's equations; spatial correlation &
\textbf{Architecture:} learn a Maxwell-derived GPR correlation kernel. &
Constrain spatial interpolation through electromagnetic correlation. \\
\specialrule{0.2pt}{0.4pt}{0.4pt}
\cite{baur2024variational} &
Sim. \& Meas. (Out.) &
Spatial correlation &
\textbf{Architecture:} enforce block-Toeplitz covariance in the VAE decoder. &
Denoise CSI using spatial correlations across antennas. \\
\specialrule{0.2pt}{0.4pt}{0.4pt}
\cite{weisser2026semi} &
Sim. \& Meas. (Out.) &
Spatial correlation &
\textbf{Architecture:} combine subspace projection with GMM or VAE priors in LMMSE estimation. &
Use payload symbols to refine pilot-based channel estimates. \\
\specialrule{0.2pt}{0.4pt}{0.4pt}
\cite{wang2026rethinking} &
Sim. (--) &
Low-rank structure; spatial/frequency correlation &
\textbf{Architecture:} select Fourier modes.\par
\textbf{Loss:} match predicted and reference CSI gradients in space and frequency. &
Restrict channel reconstruction to aperture-limited spatial modes. \\
\specialrule{0.2pt}{0.4pt}{0.4pt}
\cite{yuan2026pp} &
Sim. (--) &
Delay sparsity; temporal/frequency correlation &
\textbf{Architecture:} combine delay-domain, Jakes-informed, MSAC-Net, and calibrated LMMSE experts.\par
\textbf{Loss:} promote sparsity and smoothness. &
Regularize channel recovery with delay and correlation priors. \\
\specialrule{0.2pt}{0.4pt}{0.4pt}
\cite{zhang2026doa} &
DeepMIMO~\cite{DeepMIMO} &
Temporal/frequency correlation &
\textbf{Architecture:} use time/frequency Mamba in pilot-consistent ISTA. &
Couple pilot consistency with temporal and frequency correlations. \\
\specialrule{0.2pt}{0.4pt}{0.4pt}
\cite{CHEN2026} &
Sim. \& Meas. &
Spatial, temporal, and frequency correlation &
\textbf{Architecture:} interleave spatial, temporal, and frequency mixing. &
Recover full CSI from past CSI and sparse current pilots. \\
\specialrule{0.2pt}{0.4pt}{0.4pt}
\cite{chakraborty2021domain} &
-- &
Frequency correlation &
\textbf{Architecture:} use SNR-guided denoising and correlation-aware recovery. &
Recover noisy subcarriers using their frequency correlation. \\
\specialrule{0.2pt}{0.4pt}{0.4pt}
\cite{wan2026physics} &
Sim. (Out.) &
Low-rank structure; Doppler shifts &
\textbf{Data:} input Doppler-filtered CSI and residuals. &
Guide pseudo-pilot selection with low-rank Doppler structure. \\
}} \\
\midrule[0.6pt]
\textbf{Reciprocity- and Environment-Assisted Estimation} &
\multicolumn{5}{>{\raggedright\arraybackslash}m{\dimexpr0.900\CERwidth+8\tabcolsep\relax}@{}}{%
\cerrows{%
\cite{lin2024physics} &
Sim. (Out.) &
Uplink/downlink angular--delay reciprocity &
\textbf{Architecture:} unfold downlink de-aliasing with uplink-derived masks. &
Narrow downlink recovery using shared uplink angular--delay support. \\
\specialrule{0.2pt}{0.4pt}{0.4pt}
\cite{yang2025deepJSAC} &
Sim. (Out.) &
Angular sparsity &
\textbf{Architecture:} guide group ISTA with radar angular support. &
Narrow angular recovery to radar-indicated scatterer directions. \\
\specialrule{0.2pt}{0.4pt}{0.4pt}
\cite{shi2026transformer} &
Sim. (Out.) &
Multipath combination; LoS/NLoS &
\textbf{Data:} input RT paths and CSI.\par
\textbf{Architecture:} refine CSI with gated residuals. &
Anchor channel refinement to site-specific multipath structure. \\
\specialrule{0.2pt}{0.4pt}{0.4pt}
\cite{javid2025physics} &
Sim. (Out.) &
Field--power relation &
\textbf{Data:} input RSS maps.\par
\textbf{Loss:} match channel power to RSS. &
Constrain recovered channel power using large-scale RSS information. \\
}} \\
\bottomrule[0.9pt]
\end{tabular}
\vspace{-2mm}
\end{table*}
\endgroup

%% file: tables/channePreReview.tex
\begingroup
\setlength{\tabcolsep}{2.5pt}
\setlength{\extrarowheight}{0pt}
\renewcommand{\arraystretch}{1.0}
\setlength{\aboverulesep}{0.7pt}
\setlength{\belowrulesep}{0.7pt}
\newlength{\CPRwidth}
\setlength{\CPRwidth}{\dimexpr\textwidth-10\tabcolsep\relax}
\newcommand{\cprrows}[1]{%
  \raisebox{\depth}{%
  \begin{tabular}[c]{@{}
    >{\centering\arraybackslash}m{0.040\CPRwidth}
    >{\raggedright\arraybackslash}m{0.125\CPRwidth}
    >{\raggedright\arraybackslash}m{0.165\CPRwidth}
    >{\raggedright\arraybackslash}m{0.290\CPRwidth}
    >{\raggedright\arraybackslash}m{0.280\CPRwidth}@{}}
  #1
  \end{tabular}}}
\begin{table*}[!t]
\centering
\vspace{-2mm}
\caption{Summary of representative physics-informed channel prediction methods.}
\vspace{-2mm}
\label{tab:chann_pred_review}
\fontsize{8}{9}\selectfont
\begin{tabular}{@{}
  >{\raggedright\arraybackslash}m{0.100\CPRwidth}
  >{\centering\arraybackslash}m{0.040\CPRwidth}
  >{\raggedright\arraybackslash}m{0.125\CPRwidth}
  >{\raggedright\arraybackslash}m{0.165\CPRwidth}
  >{\raggedright\arraybackslash}m{0.290\CPRwidth}
  >{\raggedright\arraybackslash}m{0.280\CPRwidth}@{}}
\toprule[0.9pt]
\textbf{Prediction category} & \textbf{Ref.} & \textbf{Data \& Scene} &
\textbf{Physical knowledge} & \textbf{Learning Integration} &
\textbf{Modeling Role} \\
\midrule[0.6pt]
\textbf{Temporal Prediction via Channel Dynamics and Doppler} &
\multicolumn{5}{>{\raggedright\arraybackslash}m{\dimexpr0.900\CPRwidth+8\tabcolsep\relax}@{}}{%
\cprrows{%
\cite{yuan2020machine} &
Sim. (--) &
Temporal correlation; Doppler shifts &
\textbf{Inference:} select AR predictors via CNN. &
Adapt temporal extrapolation to Doppler-dependent channel dynamics. \\
\specialrule{0.2pt}{0.4pt}{0.4pt}
\cite{xiao2022mobile} &
Sim. (Out.) &
Path-length--delay and phase relations &
\textbf{Architecture:} evolve hidden states with neural ODEs. &
Structure continuous-time channel evolution between observations. \\
\specialrule{0.2pt}{0.4pt}{0.4pt}
\cite{xiao2025ode} &
Sim. \& Meas. (Out.) &
Multipath combination &
\textbf{Architecture:} evolve implicit components with ODEs. &
Represent channel dynamics through multipath-inspired components. \\
\specialrule{0.2pt}{0.4pt}{0.4pt}
\cite{sang2024dual} &
Sim. (Out.) &
Doppler shifts &
\textbf{Data:} input dual-band CSI.\par
\textbf{Architecture:} use periodic ODEs. &
Link dual-band evolution through Doppler scaling and periodicity. \\
\specialrule{0.2pt}{0.4pt}{0.4pt}
\cite{sang2026continuous} &
Sim. (Out.) &
Doppler shifts &
\textbf{Data:} use Chebyshev-node pilots.\par
\textbf{Architecture:} use ODE-based attention. &
Represent Doppler-driven dynamics beyond uniform pilot sampling. \\
\specialrule{0.2pt}{0.4pt}{0.4pt}
\cite{wang2026physics} &
Sim. (Out.) &
Node trajectories; Doppler shifts &
\textbf{Architecture:} combine motion extrapolation and Doppler-guided branches. &
Link channel forecasts to node motion and Doppler evolution. \\
\specialrule{0.2pt}{0.4pt}{0.4pt}
\cite{stephan2025channel} &
Meas. (In.) &
Spatial correlation; node trajectories &
\textbf{Loss:} encourage chart proximity.\par
\textbf{Inference:} extrapolate motion and interpolate CSI. &
Extend spatially correlated CSI along predicted motion trajectories. \\
\specialrule{0.2pt}{0.4pt}{0.4pt}
\cite{hameed2026deep} &
Sim. (Out., LEO) &
Doppler shifts &
\textbf{Architecture:} initialize dynamics with Doppler modes.\par
\textbf{Loss:} regularize frequencies. &
Align channel evolution with Doppler-induced oscillatory modes. \\
}} \\
\midrule[0.6pt]
\textbf{Spatial Prediction via Wave and Ray Physics} &
\multicolumn{5}{>{\raggedright\arraybackslash}m{\dimexpr0.900\CPRwidth+8\tabcolsep\relax}@{}}{%
\cprrows{%
\cite{xiao2023data} &
Sim. (Out.) &
Path-length--delay and phase relations; Doppler shifts &
\textbf{Architecture:} integrate spatial channel gradients.\par
\textbf{Inference:} compensate Doppler shifts. &
Infer static CSI at the target position from the nearest sampled CSI. \\
\specialrule{0.2pt}{0.4pt}{0.4pt}
\cite{xiao2022c} &
Sim. (Out.) &
FSPL; path-length--delay and phase relations &
\textbf{Architecture:} encode virtual-source amplitude and phase. &
Tie spatial amplitude and phase variations to propagation distance. \\
\specialrule{0.2pt}{0.4pt}{0.4pt}
\cite{lu2024newrf} &
Sim. (In.) &
FSPL; multipath combination &
\textbf{Architecture:} coherently sum attenuated ray responses. &
Preserve distance attenuation and coherent multipath interference. \\
\specialrule{0.2pt}{0.4pt}{0.4pt}
\cite{Shen_2026_CVPR} &
NeRF$^2$~\cite{Nerf2}; Meas. (In.) &
Rotation symmetry; multipath combination &
\textbf{Architecture:} combine equivariant attention and RF rendering. &
Preserve rotational structure in spatial multipath representations. \\
\specialrule{0.2pt}{0.4pt}{0.4pt}
\cite{murgai2025physics} &
DeepMIMO~\cite{DeepMIMO} (Out.) &
Helmholtz equations &
\textbf{Loss:} penalize Helmholtz residuals. &
Constrain spatial variation with wave-equation consistency. \\
}} \\
\midrule[0.6pt]
\textbf{Cross-Link, Cross-Band, and Sensing-Assisted Prediction} &
\multicolumn{5}{>{\raggedright\arraybackslash}m{\dimexpr0.900\CPRwidth+8\tabcolsep\relax}@{}}{%
\cprrows{%
\cite{cho2023scalable} &
Meas. (In.) &
Channel correlation; multipath combination &
\textbf{Architecture:} fuse path parameters for analytical synthesis. &
Transfer shared scatterer structure across correlated links. \\
\specialrule{0.2pt}{0.4pt}{0.4pt}
\cite{kong2026poster} &
Sim. \& Meas. (In.) &
Path-length--delay and phase relations &
\textbf{Architecture:} unfold path refinement with analytical steering. &
Separate shared path geometry from frequency-dependent channel phase. \\
\specialrule{0.2pt}{0.4pt}{0.4pt}
\cite{liu2025wifo} &
Sim. (In./Out.) &
Spatial, temporal, and frequency correlation &
\textbf{Data:} use masked CSI for pretraining. &
Learn channel dependencies across antennas, time, and frequency. \\
\specialrule{0.2pt}{0.4pt}{0.4pt}
\cite{he2025sensing} &
Sim. (Out.) &
Channel correlation &
\textbf{Data:} input sensing CSI.\par
\textbf{Architecture:} fuse CSI via cross-attention. &
Guide prediction with shared sensing--communication scatterers. \\
\specialrule{0.2pt}{0.4pt}{0.4pt}
\cite{wang2025physicsleo} &
-- (Out., LEO) &
Knife-edge models &
\textbf{Architecture:} embed diffraction priors and sensing constraints. &
Guide satellite-channel prediction with diffraction and sensing cues. \\
}} \\
\bottomrule[0.9pt]
\end{tabular}
\par\vspace{3pt}
\parbox{\textwidth}{\scriptsize\textit{Notes:} Sim.: simulated data; Meas.: measured data; In.: indoor; Out.: outdoor; --: unspecified data or scene.}
\vspace{-6mm}
\end{table*}
\endgroup

%% file: challenges.tex
\section{Challenges and Future Directions}
\label{sec:chall}

\subsection{Challenges in Data}
Reliable data foundations are essential for training and validating
physics-informed propagation models, yet existing datasets exhibit substantial
limitations in measurement realism, structural consistency, and evaluation
standardization.
\textbf{\textit{First}}, most studies rely on synthetic datasets
generated by ray tracing or statistical channel simulators, as
real-world measurements remain costly and difficult to collect.
Moreover, existing datasets primarily provide wireless observations
such as RSS or CSI, lacking synchronized camera, LiDAR,
and radar measurements for environment-aware propagation modeling.
\textbf{\textit{Second}}, practical field measurements often involve irregular
receiver trajectories, sparse time-frequency sampling, and varying
antenna configurations, whereas many neural architectures assume
uniform grids and fixed array geometries.
Naive spatial interpolation or zero padding on such non-uniform observations
distorts spatial field gradients and carrier phase continuity.
Compounding this issue, public datasets frequently omit critical
electromagnetic and hardware metadata, including building surface permittivity
and conductivity, antenna element radiation patterns, making it
difficult to separate physical wave propagation from hardware impairments.
In addition, datasets capturing macroscopic power distributions and microscopic
multipath responses lack unified multi-resolution structures for joint
cross-scale learning.
\textbf{\textit{Third}}, standardized benchmarks and evaluation
protocols covering diverse frequency bands, mobility conditions,
and propagation environments remain limited.
Differences in simulation settings and evaluation metrics make it
difficult to compare the generalization capability and physical
fidelity of different physics-informed methods.

\subsection{Challenges in Methods}
Selecting task-appropriate physical laws and translating them into
learnable representations remains a primary bottleneck in
physics-informed propagation modeling.
Reflection, diffraction, and diffuse scattering are tightly coupled,
making it difficult to extract physical parameters from sparse and
noisy measurements.
Idealized approximations, such as planar wavefronts, free-space
attenuation, or static scatterers, simplify parameter extraction but
introduce physical model mismatch in near-field and nonstationary
channels.
Furthermore, non-differentiable occlusion boundaries and rapidly
oscillating carrier phases can induce unstable gradients.
Effective physical representations must balance physical fidelity
against computational efficiency, particularly in large 3D environments
where wavelength-scale resolution increases computational complexity
while coarse approximations obscure diffraction and phase details.

Physical knowledge integration introduces architectural and optimization
challenges.
Existing frameworks largely combine different integration mechanisms
through empirical trial and error.
Physical equation residuals and data-fitting losses can produce
conflicting gradients when measurements deviate from idealized PDE
models, slowing convergence or destabilizing training.
Rigid physical constraints also limit flexibility across heterogeneous
propagation regimes.
Moving obstacles can abruptly create or remove propagation paths,
yet most architectures lack mechanisms to adapt constraint weights
or update internal physical states.
High-fidelity operators, such as neural ODE solvers, ray marching,
and iterative deep unfolding, increase computational costs,
hindering real-time execution within short channel coherence intervals.

\subsection{Future Directions}
\label{sec:future}

\subsubsection{Unified Multiscale Propagation Modeling}
Large-scale and small-scale variations reflect different facets of the
same propagation process, yet existing studies largely model them in
isolation.
While large-scale models focus on regional path loss and shadowing and
small-scale models track multipath interference and fast fading, emerging
6G deployments, such as cell-free distributed MIMO and ultra-dense
networks, tightly couple network-level resource allocation with
link-level coherent beamforming.
However, jointly modeling both scales in a unified framework is
computationally prohibitive, as resolving sub-wavelength multipath
variations over macroscopic coverage areas demands extreme spatial
resolution and heavy memory or data overhead.

To bridge this gap, future research can explore hierarchical
architectures with bidirectional information exchange.
In the macro-to-micro direction, macroscopic energy transport equations
or ray-bundle priors can constrain the spatial birth, death, and angular
support of local multipath clusters.
Conversely, in the micro-to-macro direction, sparse small-scale CSI
crowdsourced from distributed terminals can calibrate and refine coarse
regional radio maps, forming a closed-loop multiscale framework.
Recent wireless foundation models for radio map
estimation~\cite{yang2026fm} and channel prediction~\cite{liu2025wifo}
also enable unified multiscale modeling.
Physics-informed foundation models pretrained on heterogeneous datasets
across environments, frequency bands, and resolutions can learn shared
representations of environmental geometry and propagation mechanisms,
while scale-specific decoders reconstruct regional power distributions
and instantaneous CSI.
Pretraining can enforce cross-scale physical consistency by aligning
locally averaged channel power gains with corresponding large-scale
gains, though transferring knowledge across scales while preserving
fine-grained multipath phase under limited target-domain measurements
remains an open challenge.

\subsubsection{Multimodal Environment-Aware Modeling}
Current physics-informed propagation models rely heavily on static
offline computer-aided design maps or digital elevation models.
Such coarse geometric priors not only lack internal building layouts and
wall permittivity specifications, but also fail to capture transient
blockages and non-stationary fading induced by dynamic scatterers such as
moving vehicles, pedestrians, and swaying vegetation.

Visual imagery, point clouds, digital maps, radar returns, and wireless
observations offer complementary perspectives of the physical
environment.
Future frameworks can fuse multimodal sensory inputs, such as RGB
cameras, LiDAR point clouds, and semantic segmentation, to construct
dynamic three-dimensional (3D) electromagnetic scene representations
encoding both geometric topology and equivalent material properties,
including permittivity, conductivity, and surface roughness.
Grounding propagation models in such rich physical representations
enables proactive link blockage anticipation and real-time tracking of
dynamic multipath evolution.

\subsubsection{Generalizable Propagation Modeling}
Existing propagation models remain largely confined to site-specific
geometries, narrow bands, and far-field planar-wave assumptions.
Generalizable 6G modeling must bridge three physical regime gaps:
multi-band transitions from diffraction-dominated sub-6~GHz channels to
millimeter-wave and sub-terahertz regimes governed by diffuse scattering
and molecular absorption; multi-dimensional coupling across space, time,
frequency, angle, and polarization, including near-field spherical
wavefronts and spatial non-stationarity in extremely large-scale antenna
arrays; and multi-scenario diversity spanning indoor factories, urban
canyons, low-altitude corridors, and space--air--ground 3D topologies.

To achieve cross-regime generalization, future frameworks should decouple
universal electromagnetic invariants from site-specific boundary
conditions such as terrain, permittivity, and array geometry.
Continuous neural operators learn mesh-free mappings capturing universal
wave physics independent of grid resolution or wavelength, while scale-
and coordinate-invariant representations encode relative geometry, such as
wavelength-normalized electrical distances, to prevent layout overfitting.
This separation supports physical extrapolation and zero- or few-shot
adaptation across unseen cities, bands, and arrays.
Furthermore, models should treat physical priors according to their
target-domain reliability: embedding high-confidence fundamental laws into
architectures while imposing lower-confidence approximations and
statistical priors via adaptive regularization, such as preserving
coherent multipath superposition while relaxing planar-wave constraints
under near-field curvature.

\subsubsection{Real-Time Radio Digital Twins}
Radio digital twins continuously mirror electromagnetic environments to
support closed-loop 6G networks.
Generative AI has been explored in network twin architectures and
prototypes~\cite{chai2024generative,gong2023scalable}, while GenNet combines
generative simulation with reinforcement learning for network
optimization~\cite{su2025gennet}.
A key challenge is the gap between ray-tracing simulations and real
deployments caused by uncertain material properties, unmodeled clutter,
and hardware impairments.
Differentiable electromagnetic solvers and physics-guided calibration
can narrow this gap using sparse over-the-air measurements.
Digital twins can backpropagate measurement residuals through wave or
ray operators to estimate effective material parameters and separate
hardware effects from propagation.
Closed-loop sensing, channel prediction, and beamforming must operate
within millisecond coherence intervals, while multi-step neural ODE
solvers and volumetric ray marching increase edge computation.
Efficient inference and coordinated computation are also priorities for
edge intelligence~\cite{xu2021edge}.
Future work can explore physics-preserving distillation, reduced-order
models, and hybrid analytical-neural surrogates to accelerate inference
while respecting boundary conditions.

\subsubsection{Propagation Modeling for Physical AI}
Conventional wireless modeling treats terminals as passive receivers,
whereas Physical AI involves embodied agents, such as UAVs, autonomous
vehicles, and humanoid robots, actively navigating and interacting in
3D environments.
Related applications include air--ground perception and
offloading~\cite{jiang2025collaborative}, secure vehicular
offloading~\cite{xiao2026toward}, and joint UAV communication and
sensing~\cite{wang2026joint}.
Here, physics-informed propagation modeling bridges digital intelligence
and the electromagnetic world.
Integrating propagation models into agents' world models provides
beyond-line-of-sight spatial awareness, enabling inference of occluded
structures and dynamic objects from multipath reflection and diffraction
signatures.

Propagation-aware agents can also actively interact with the
electromagnetic environment rather than passively enduring fading.
For instance, UAVs and robots can use real-time 3D field predictions for
communication-aware motion planning to sustain link reliability and
sensing coverage, or collaborate to adjust reconfigurable intelligent
surfaces and relay swarm formations, closing the loop across sensing,
propagation, communication, and control.

\subsubsection{Data-Driven Propagation Law Discovery}
Classical empirical and semi-analytical propagation formulas, such as
log-distance path-loss models and canonical diffraction coefficients,
rely heavily on idealized geometric and asymptotic assumptions.
In complex 6G regimes characterized by near-field spatial
non-stationarity, sub-terahertz diffuse scattering, and RIS-reconfigured
wavefronts, accurate closed-form physical expressions are often
unavailable, while purely black-box neural networks lack interpretability
and out-of-distribution extrapolation capability.

Future research can bridge this gap through symbolic regression, sparse
identification of nonlinear dynamics, and physics-constrained program
synthesis.
These discovery frameworks enforce fundamental physical priors, such as
dimensional homogeneity and energy conservation, to distill concise
analytical expressions from high-fidelity electromagnetic
simulations or field measurements.
These interpretable formulas, including generalized path-loss exponents
and near-field power scaling laws, support automated physical law discovery.